\documentclass[pdflatex,iicol,sn-mathphys-num]{sn-jnl}
\usepackage[T1]{fontenc}
\usepackage[utf8]{inputenc}
\usepackage{lmodern}
\usepackage[english]{babel}
\usepackage{amsmath,amssymb,bm, mathrsfs, mathtools}
\usepackage{graphicx,booktabs}
\usepackage[title]{appendix}
\usepackage{microtype}
\usepackage{xurl}
\usepackage{xcolor}
\usepackage{verbatim}
\makeatletter
\def\toclevel@subparagraph{1}
\def\toclevel@paragraph{3}
\makeatother
\hypersetup{hidelinks,	pdftitle={Compact Objects Supported by Self-Interacting Mass-Dimension-One Spinor Fields}, pdfsubject={English-language scientific manuscript}}
\graphicspath{{figures/}}

\begin{document}
\title[Self-Interacting MDO Spinor Compact Objects]{Compact Objects Supported by Self-Interacting Mass-Dimension-One Spinor Fields}

\author*[1,2]{\fnm{T. M.} \sur{Guimarães}}
\email{thiago.moreira@ifpr.edu.br}

\author[3]{\fnm{R. de C.} \sur{Lima}}
\email{rodrigo.lima@ifsuldeminas.edu.br}

\author[2]{\fnm{S. H.} \sur{Pereira}}
\email{s.pereira@unesp.br}

\affil[1]{%
\orgname{Federal Institute of Education, Science and
Technology of Paraná (IFPR), Ivaiporã Campus},
\orgaddress{
\city{Ivaiporã},
\postcode{86870-000},
\state{PR},
\country{Brazil}
}
}

\affil[2]{%
\orgdiv{Department of Physics},
\orgname{School of Engineering and Sciences,
São Paulo State University (UNESP)},
\orgaddress{
\city{Guaratinguetá},
\postcode{12516-410},
\state{SP},
\country{Brazil}
}
}

\affil[3]{%
\orgname{Federal Institute of Education, Science and
Technology of Southern Minas Gerais (IFSULDEMINAS),
Inconfidentes Campus},
\orgaddress{
\city{Inconfidentes},
\postcode{37576-000},
\state{MG},
\country{Brazil}
}
}

\abstract{We investigate how the properties of self-gravitating spinor fields change when the fields obey second-order equations with a scalar self-interaction. The requirement that the fields satisfy the spinorial Klein--Gordon equation in curved spacetime fixes the nonminimal curvature coupling at $\xi=1/2$, for which the first-order factorized sector at vanishing self-interaction coupling ($\Lambda=0$) recovers the corresponding $\kappa$-Dirac stars. In the presence of self-interactions, the first-order radial relations are recovered in the weak-field limit, with the relative norm of their residuals decreasing as $(1-\nu)^{3/2}$, where $\nu$ is the frequency normalized by the mass scale of the spinor fields. By studying nodeless equilibrium families with different total angular momenta $j$, we find that the influence of the self-interaction on the matter distribution and geometry becomes less pronounced at larger $j$. The variational mass--charge relation shows the importance of the time component of the spin connection in the calculation of the Noether charge, and the stationary matter energy remains positive even in the presence of local violations of the energy conditions. For the shell solutions with $j=3/2$ and $5/2$, positive radial pressure allows pairs of light rings to appear at maximum compactness below $2/3$. For $j=1/2$, light rings are also found at $\Lambda=0$ when the solutions are continued beyond the point at which the coefficient of the Ricci scalar in the action vanishes at the center, with their formation suppressed along the extended families as $\Lambda$ increases beyond $\Lambda_c\simeq2.28$.}
\maketitle




\section{Introduction}\label{sec:introducao}

An interesting problem in General Relativity is to understand under which conditions fundamental fields can give rise to spatially localized self-gravitating objects. Following Wheeler's proposal of electromagnetic geons~\cite{Wheeler1955}, Kaup and, independently, Ruffini and Bonazzola obtained the first boson-star solutions~\cite{Kaup1968,RuffiniBonazzola1969}. Unlike ordinary relativistic stars, these objects have no surface defined by the vanishing of the pressure, since the matter extends to infinity with decaying density~\cite{LieblingPalenzuela2023}. Spatially localized solutions with static geometries are also found for Dirac and Proca fields~\cite{Finster1999,Brito2016,HerdeiroRadu2020}, and although the classical equations admit continuous families at fixed field masses, the Pauli principle and spinor normalization restrict the physically allowed solutions in the fermionic interpretation of Dirac stars~\cite{HerdeiroPomboRadu2017}.

The construction of spherically symmetric solutions for fields carrying angular momentum is possible because the individual fields need not share the symmetry of the energy--momentum tensor, as illustrated by the $\ell$-boson stars~\cite{Alcubierre2018}. In the case of Dirac fields, the angular momentum also plays an important role in the distribution of matter, which becomes concentrated in shells for higher angular momentum states~\cite{SunEtAl2024KappaDirac,LeithEtAl2020}.

Besides the dependence on angular momentum, the properties of Dirac stars are also modified by self-interactions~\cite{DzhunushalievFolomeev2019,ZhangHe2025}, which raises the question of which of these properties persist when the spinor fields obey second-order equations.

In the present paper we consider mass-dimension-one (MDO) spinor fields, introduced by Ahluwalia and Grumiller~\cite{AhluwaliaGrumiller2005,AhluwaliaEtAl2022}, whose equations of motion are of Klein--Gordon type. The spinor multiplets are constructed from singular spinors associated with the twofold Wigner degeneracy, without requiring the full fields to be eigenspinors of the charge-conjugation operator. Motivated by the construction of local Lorentz-covariant quantum fields of fermionic or bosonic type from both the $\lambda$ and $\rho$ sets~\cite{AhluwaliaHoffLee2023,BuenoRogerioVillalobos2024}, the classical model is formulated in terms of a Lorentz-invariant bilinear involving two independent commuting spinor fields.

The Einstein--MDO model developed in Section~\ref{sec:modelo_einstein_mdo} considers the potential $V(X)=\alpha X+\Lambda X^2/2$, where $X$ is the total scalar bilinear, while the nonminimal curvature coupling $-\xi RX/2$ is fixed by requiring the same spinorial Klein--Gordon operator employed in the quantum theory of mass-dimension-one fields in curved spacetime~\cite{LeeRaoYuZhou2025,GraciaRogerio2025}, which yields $\xi=1/2$. As a consequence, the factorized radial sector for $\Lambda=0$ recovers the positive-$\kappa$ Dirac stars of Ref.~\cite{SunEtAl2024KappaDirac}.

From the regularity and localization conditions established in Section~\ref{sec:contorno}, we follow one family of nodeless equilibrium solutions for each of the values $j=1/2$, $3/2$ and $5/2$ at $\Lambda=4$ from the weak-field to the relativistic regime, with comparisons at other couplings and additional solutions up to $j=19/2$. This allows us to investigate the influence of $j$ and $\Lambda$ on the equilibrium properties and distribution of matter in Section~\ref{sec:familias_equilibrio}, and on the formation of circular null orbits in Section~\ref{sec:ultracompacidade}.

Additional numerical results and details of the numerical methods are provided in Online Resource~1 (the separate supplementary PDF), where sections, figures, tables and equations are numbered with the prefix S.




\section{Einstein--MDO Model}
\label{sec:modelo_einstein_mdo}

\subsection{Singular Wigner Spinors and Their Dual}
\label{subsec:dual_bosonico}

Our interest is in the classical description of spin-$1/2$ fields of mass dimension one constructed from singular spinors associated with the twofold Wigner degeneracy, with the fields transforming in the $(1/2,0)\oplus(0,1/2)$ representation of the Lorentz group and obeying second-order equations of Klein--Gordon type.

One of the difficulties in dealing with singular spinors lies in the definition of the dual, since according to the Lounesto classification~\cite{Lounesto2001, Cavalcanti2014}, both the scalar and pseudoscalar bilinears vanish with the standard Dirac dual. In this regard, Bueno Rogerio and Coronado Villalobos~\cite{BuenoRogerioVillalobos2024} proposed a dual based on the parity operator, allowing for nondegenerate orthonormality relations, but if only the spinors of the $\lambda$ set are considered, the spin sums still depend on the direction of the momentum, giving rise to nonlocal contributions to the propagator and the equal--time canonical (anti)commutation relations. An interesting aspect of the inclusion of the $\rho$ spinors is that these terms cancel in the spin sums, which then become proportional to the identity, allowing for the construction of local Lorentz--covariant quantum fields of either fermionic or bosonic type~\cite{BuenoRogerioVillalobos2024,AhluwaliaHoffLee2023}.

Motivated by these works, we use both sets of spinors to construct our classical fields, $\lambda_{\epsilon m}$ and $\chi_{\epsilon m}$, associated with the $\lambda$ and $\rho$ sets, respectively. The index $\epsilon\in\{S,A\}$ distinguishes the two sign choices in the spinor basis, and $m=-j,\ldots,j$ denotes the magnetic projections for a given total angular momentum $j$ of the individual spinors, with the spherical multiplet having vanishing total angular momentum.

To define the dual in our model, let us first introduce the antisymmetric matrix
\begin{equation}
\mathsf C =
\begin{pmatrix}
-\Theta & 0\\
0 & \Theta
\end{pmatrix},
\qquad
\Theta=-i\sigma_2,
\end{equation}
where $\Theta$ is the Wigner time--reversal matrix in the spin--$1/2$ representation and the nondegenerate matrix $\mathsf C$ satisfies the following identity under Lorentz transformations $S$ in the spinor representation:
\begin{equation}\label{STS}
S^T\mathsf C S=\mathsf C.
\end{equation}
The dual associated with $\lambda_{\epsilon m}$ is then defined using the second spinor field,
\begin{equation}
\widetilde{\lambda}_{\epsilon m}
\equiv
\chi_{\epsilon m}^{T}\mathsf C,
\end{equation}
where $T$ denotes matrix transposition. Since $\lambda_{\epsilon m}$ and $\chi_{\epsilon m}$ are treated as independent commuting classical variables, the variation of the action with respect to one of the fields gives the equation of motion for the other, with the scalar bilinear in the action defined by summing over $\epsilon$ and $m$,
\begin{equation}\label{Xdef}
X =
\operatorname{Re}
\sum_{\epsilon,m}
\widetilde{\lambda}_{\epsilon m}
\lambda_{\epsilon m}
=
\operatorname{Re}
\sum_{\epsilon,m}
\chi_{\epsilon m}^{T}
\mathsf C\lambda_{\epsilon m}.
\end{equation}

In the tetrad formalism adopted in this paper, the fields transform as $\lambda'_{\epsilon m}=S\lambda_{\epsilon m}$ and $\chi'_{\epsilon m}=S\chi_{\epsilon m}$, so that $\widetilde{\lambda}'_{\epsilon m}=\widetilde{\lambda}_{\epsilon m}S^{-1}$ by Eq.~\eqref{STS}, preserving $X$. In this representation, $\mathsf C$ and the spin connection $\Gamma_\mu$ satisfy the relation
\begin{equation}\label{IdeGamma}
\Gamma_\mu^T\mathsf C
+\mathsf C\Gamma_\mu=0,
\end{equation}
which allows us to write the covariant derivative of the dual in terms of the covariant derivative of $\chi_{\epsilon m}$,
\begin{equation}
\nabla_\mu
\widetilde{\lambda}_{\epsilon m}
=
(\nabla_\mu\chi_{\epsilon m})^T
\mathsf C.
\end{equation}
\newline


\subsection{Action and Field Equations}
\label{subsec:acao_covariantes}

Throughout this work we use the metric signature $(-+++)$, natural units $c=\hbar=1$ and the Levi--Civita connection. Following the model studied by Chen et al.~\cite{ChenEtAl2025}, the action is constructed with a second-order kinetic term and a nonminimal coupling between the spinor fields and the scalar curvature,
\begin{align}
S
&=
\int \mathrm{d}^{4}x\,\sqrt{-g}
\left[
\frac{R}{2\kappa} -
\frac{\xi}{2}RX
-
V(X)    \right.\nonumber\\
&
\left. -
\operatorname{Re}
\sum_{\epsilon,m}
g^{\mu\nu}
\left(
\nabla_{\mu}\chi_{\epsilon m}
\right)^T
\mathsf C
\left(
\nabla_{\nu}\lambda_{\epsilon m}
\right)
\right],
\label{eq:acao_einstein_mdo}
\end{align}
where $\kappa=8\pi G$ is the gravitational coupling constant and $X$ is the scalar bilinear given by Eq.~\eqref{Xdef}, in terms of which the chosen potential has the form
\begin{align}
V(X)=\alpha X+\frac{\Lambda}{2}X^2,
\qquad
\alpha>0,
\label{eq:parametros_modelo}
\end{align}
Since $X$ has mass dimension two and $V$ has mass dimension four, $\alpha$ has mass dimension two and $\Lambda$ is a dimensionless self-interaction coupling, with $V_X=\mathrm{d}V/\mathrm{d}X=\alpha+\Lambda X$. The sum defining $X$ in Eq.~\eqref{Xdef} implies that fields with different values of $\epsilon$ or $m$ interact through the potential as well as through gravity when $\Lambda\neq0$.

Since both $\lambda_{\epsilon m}$ and $\chi_{\epsilon m}$ transform in the same representation of the Lorentz group, their covariant derivatives have the same form, whereas for the dual the spin connection acts from the right with a minus sign by Eq.~\eqref{IdeGamma}, giving
\begin{align}
\nabla_{\mu}\lambda_{\epsilon m}
&=
\partial_{\mu}\lambda_{\epsilon m}
+
\Gamma_{\mu}\lambda_{\epsilon m},
\nonumber\\
\nabla_{\mu}\chi_{\epsilon m}
&=
\partial_{\mu}\chi_{\epsilon m}
+
\Gamma_{\mu}\chi_{\epsilon m},
\nonumber\\
\nabla_{\mu}\widetilde{\lambda}_{\epsilon m}
&=
\partial_{\mu}\widetilde{\lambda}_{\epsilon m}
-
\widetilde{\lambda}_{\epsilon m}\Gamma_{\mu},
\label{eq:derivadas_covariantes}
\end{align}
where the spin connection and the anticommutation relation for the gamma matrices are given by
\begin{align}
\Gamma_{\mu}
&=
\frac{1}{8}
\omega_{\mu\hat a\hat b}
\left[
\gamma^{\hat a},
\gamma^{\hat b}
\right],
\nonumber\\
\left\{
\gamma^{\hat a},
\gamma^{\hat b}
\right\}
&=
2\eta^{\hat a\hat b}\mathbb{I},
\label{eq:conexao_spin}
\end{align}
here the hatted indices refer to the local orthonormal frame, $\omega_{\mu\hat a\hat b}$ are the connection coefficients in this frame and $\gamma^\mu=e_{\hat a}{}^\mu\gamma^{\hat a}$.

The conventions adopted for the curvature tensors are
\begin{align}
R^{\rho}{}_{\sigma\mu\nu}
&=
\partial_{\mu}\Gamma^{\rho}_{\nu\sigma}
-
\partial_{\nu}\Gamma^{\rho}_{\mu\sigma}
+
\Gamma^{\rho}_{\mu\beta}
\Gamma^{\beta}_{\nu\sigma}
-
\Gamma^{\rho}_{\nu\beta}
\Gamma^{\beta}_{\mu\sigma},
\nonumber\\
R_{\sigma\nu}
&=
R^{\rho}{}_{\sigma\rho\nu},
\label{eq:convencao_curvatura}
\end{align}
where $\Gamma^\rho_{\mu\nu}$ are the usual Christoffel symbols.

With $\lambda_{\epsilon m}$, $\chi_{\epsilon m}$ and their respective complex conjugates treated as independent variables, the variation of the action with respect to $\chi_{\epsilon m}$ gives
\begin{align}
\nabla_{\mu}\nabla^{\mu}\lambda_{\epsilon m}
-
\left(
\frac{\xi}{2}R+V_X
\right)
\lambda_{\epsilon m}
=
0,
\label{eq:eom_lambda}
\end{align}
while the variation with respect to $\lambda_{\epsilon m}$ gives the equation for the dual,
\begin{align}
\nabla_{\mu}\nabla^{\mu}
\widetilde{\lambda}_{\epsilon m}
-
\widetilde{\lambda}_{\epsilon m}
\left(
\frac{\xi}{2}R+V_X
\right)
=
0.
\label{eq:eom_dual}
\end{align}
Note that both the spin connection and the Christoffel symbols enter the calculation of the second covariant derivative.

In the quantum theory of mass-dimension-one fields, the generalization of the Dirac operator from flat to curved spacetime, $\not\partial\to\not\nabla$, leads to the spinorial Klein--Gordon operator $(\not\nabla)^2$, which was employed by Lee et al.~\cite{LeeRaoYuZhou2025} in the canonical quantization of these fields in de Sitter spacetime and obtained by de Gracia and Bueno Rogerio~\cite{GraciaRogerio2025} through functional integration of a first-order theory in a curved background. With the curvature conventions adopted here, the relation between this operator and the covariant Laplacian is given by the Lichnerowicz identity~\cite{LeeRaoYuZhou2025,ChenEtAl2025},
\begin{align}
(\not\nabla)^2
&=
\nabla_\mu\nabla^\mu
-
\frac{R}{4},
\qquad
\not\nabla\equiv\gamma^\mu\nabla_\mu,
\label{eq:lichnerowicz_modelo}
\end{align}
which allows us to rewrite Eq.~\eqref{eq:eom_lambda} as
\begin{align*}
\left[
(\not\nabla)^2-V_X+
\left(\frac{1}{4}-\frac{\xi}{2}\right)R
\right]\lambda_{\epsilon m}=0.
\end{align*}
Requiring our classical fields to satisfy the corresponding spinorial Klein--Gordon equation with the self-interaction potential, $[(\not\nabla)^2-V_X]\lambda_{\epsilon m}=0$, therefore fixes $\xi=1/2$ for arbitrary scalar curvature, in agreement with the action derived by Chen et al.~\cite{ChenEtAl2025}, so that the curvature coupling in Eq.~\eqref{eq:acao_einstein_mdo} becomes $-RX/4$ and, defining $m_\star=\sqrt{\alpha}$, the field equation can be written as
\begin{align}
(\not\nabla-m_\star)(\not\nabla+m_\star)\lambda_{\epsilon m}
&=\Lambda X\lambda_{\epsilon m},
\label{eq:mdo_fatorizacao_cov}
\end{align}
and, for $\Lambda=0$, any solution of $(\not\nabla\mp m_\star)\lambda_{\epsilon m}=0$ satisfies the second-order equation, although the converse requires additional conditions on the fields. For $\Lambda\neq0$, neither of these constant-mass first-order equations can hold in a region where $X\lambda_{\epsilon m}\neq0$, but the second-order equation can still be written as two coupled first-order equations by introducing $u_{\epsilon m}=\not\nabla\lambda_{\epsilon m}/m_\star$, so that
\begin{align*}
\not\nabla\lambda_{\epsilon m}&=m_\star u_{\epsilon m},\\
\not\nabla u_{\epsilon m}&=\frac{\alpha+\Lambda X}{m_\star}\lambda_{\epsilon m}.
\end{align*}

An interesting aspect of treating $\lambda$ and $\chi$ as independent fields is the possibility of imposing additional relations between them after varying the action, provided that these relations are compatible with the equations of motion. The bilinear form adopted here is motivated by the bosonic dual of Bueno Rogerio and Coronado Villalobos~\cite{BuenoRogerioVillalobos2024}, although in our action $\chi_{\epsilon m}$ is an independent classical field. For the linear potential, the dual constructed from the covariant Dirac operator coincides with the one obtained from our stationary ansatz when the auxiliary first-order radial equations are satisfied, and the corresponding localized solutions with positive frequency have positive stationary matter energy, as shown in Appendix~\ref{app:fatorizacao-radial}, while Appendix~\ref{app:alcance-fechamento-nao-linear} analyzes the stationary matter Hamiltonian.


\subsection{Spherical Geometry and Spinor Ansatz}
\label{subsec:ansatz_esferico}

We are interested in solutions with a static and spherically symmetric geometry, described by the line element
\begin{align}
\mathrm{d}s^{2}
&=
-e^{2\Phi(r)}\mathrm{d}t^{2}
+
\frac{\mathrm{d}r^{2}}{B(r)}
+
r^{2}\mathrm{d}\Omega^{2},
\label{eq:metrica_esferica}\\
\mathrm{d}\Omega^{2}
&=
\mathrm{d}\theta^{2}
+
\sin^{2}\theta\,\mathrm{d}\phi^{2}.
\nonumber
\end{align}
It is convenient to express the radial metric function in terms of the Misner--Sharp mass $M(r)$~\cite{MisnerSharp1964} by defining
\begin{align}
B(r)
=
1-\frac{2M(r)}{r},
\label{eq:def_B_M}
\end{align}
where $r$ is the areal radius and $M(r)$ is the Misner--Sharp mass in geometrized units (the enclosed mass multiplied by $G$). For the geometry considered here, the chosen orthonormal coframe is
\begin{align}
e^{\hat 0}&=e^{\Phi}\mathrm{d}t,
\qquad
e^{\hat 1}=\frac{\mathrm{d}r}{\sqrt{B}},
\label{eq:cotetrada1}\\
e^{\hat 2}&=r\,\mathrm{d}\theta,
\qquad
e^{\hat 3}=r\sin\theta\,\mathrm{d}\phi.
\label{eq:cotetrada2}
\end{align}
and the components of the spin connection for this choice of coframe can be found in Appendix~\ref{spinconn}.

Let us now turn our attention to the construction of the spinor fields. In the Weyl representation, the singular spinors of the twofold Wigner-degenerate basis can be written as
\begin{align}
\mathcal U^\epsilon(u)
&=
\begin{pmatrix}
\epsilon\Theta u^*\\[1mm]
u
\end{pmatrix},
\nonumber\\
\mathcal V^\epsilon(u)
&=
\begin{pmatrix}
\epsilon u\\[1mm]
\Theta u^*
\end{pmatrix},
\label{eq:spinor_SA}
\end{align}
where $u$ is a two-component spinor and $\epsilon\in\{S,A\}$, with $S=+1$ and $A=-1$. The angular dependence of these spinors is introduced through the spinor spherical harmonics $\Omega_{\kappa_D m}$, obtained by coupling the orbital angular momentum $\ell$ to spin $1/2$, with the parameters $\mu$ and $\kappa_D$ defined for a given $j$ by
\begin{align}
\mu&=j+\frac{1}{2},
\qquad
\kappa_D=\pm\mu.
\label{eq:parametros_angulares}
\end{align}
thus, for $\kappa_D=-\mu$, $\ell_F=j-1/2$, while for $\kappa_D=+\mu$, $\ell_G=j+1/2$.

For each magnetic projection $m$, one can introduce the two-component spinor
\begin{align}
\eta_m(r,\theta,\phi)
=
F(r)\Omega_{-\mu,m}(\theta,\phi)
+
iG(r)\Omega_{+\mu,m}(\theta,\phi),
\label{eq:eta_m}
\end{align}
which will constitute the lower two-component part of the spinor $\lambda_{\epsilon m}$, apart from its normalization and time dependence. The functions $F(r)$ and $G(r)$ are taken to be real, and the relative phase $i$ allows us to work with real radial equations.

An important property of the spinor spherical harmonics is
\begin{align}
\left(
\boldsymbol{\sigma}\cdot\hat{\boldsymbol r}
\right)
\Omega_{\pm\mu,m}
=
-\Omega_{\mp\mu,m},
\label{eq:sigma_r_omega}
\end{align}
which will be useful in obtaining the radial equations.
The angular bases for $\lambda_{\epsilon m}$ and $\chi_{\epsilon m}$ follow from Eq.~\eqref{eq:spinor_SA},
\begin{align}
\mathcal U^\epsilon_{\kappa_D,m}&=
\begin{pmatrix}
\epsilon\Theta\Omega_{\kappa_D,m}^{*}\\[1mm]
\Omega_{\kappa_D,m}
\end{pmatrix},
\label{eq:bases_angulares_quatro_componentes}\\
\mathcal V^\epsilon_{\kappa_D,m}&=
\begin{pmatrix}
\epsilon\Omega_{\kappa_D,m}\\[1mm]
\Theta\Omega_{\kappa_D,m}^{*}
\end{pmatrix},
\qquad \kappa_D=\pm\mu.
\label{eq:bases_angulares_parceiras}
\end{align}
With the phase convention of Eqs.~\eqref{eq:app-omega-minus} and \eqref{eq:app-omega-plus}, the spinor spherical harmonics satisfy
\[
\Theta\Omega_{\kappa_Dm}^{*}
=
-\operatorname{sgn}(\kappa_D)
(-1)^{j-1/2}(-1)^{j-m}\Omega_{\kappa_D,-m},
\]
and using the matrix $\mathsf C$ introduced earlier, one can verify that
\begin{align}
\left(
\mathcal V^\epsilon_{\kappa_Dm}
\right)^T
\mathsf C \,
\mathcal U^\epsilon_{\kappa_Dm}
=
2\Omega_{\kappa_Dm}^{\dagger}
\Omega_{\kappa_Dm}.
\label{eq:pareamento_angular}
\end{align}
The time component $\Gamma_t$ of the spin connection contains the matrix
\begin{align}\label{jgg}
\gamma^{\hat 0}\gamma^{\hat 1}
\equiv \mathcal J,
\end{align}
whose action on the spinors of both bases follows from the property \eqref{eq:sigma_r_omega},
\begin{align}
\mathcal J \mathcal U^\epsilon_{-\mu,m}
&=
\mathcal U^\epsilon_{+\mu,m},
\nonumber\\
\mathcal J \mathcal U^\epsilon_{+\mu,m}
&=
\mathcal U^\epsilon_{-\mu,m},
\label{eq:fechamento_J_parceiros}\\
\mathcal J \mathcal V^\epsilon_{-\mu,m}
&=
-\mathcal V^\epsilon_{+\mu,m},
\nonumber\\
\mathcal J \mathcal V^\epsilon_{+\mu,m}
&=
-\mathcal V^\epsilon_{-\mu,m},
\nonumber
\end{align}
where $\mathcal J$ interchanges the spinors with opposite angular eigenvalues in each basis, with a relative sign between the two bases. Since the spinor spherical harmonics are originally defined in a Cartesian frame, the derivation of these relations in the spherical coframe requires the transformation of the spinor components given in Appendix~\ref{app:angular}.

Our ansatz for $\lambda_{\epsilon m}$ can now be written as
\begin{align}
\lambda_{\epsilon m}
&=
\mathcal C_j e^{-i\omega t}
\left[
F(r)\mathcal U^\epsilon_{-\mu,m}
+
iG(r)\mathcal U^\epsilon_{+\mu,m}
\right],
\label{eq:ansatz_lambda}
\end{align}
so that the upper two-component block of $\lambda_{\epsilon m}$ is given by
\[
\mathcal C_j e^{-i\omega t}\epsilon\Theta
\left(
F(r)\Omega_{-\mu,m}^{*}
+iG(r)\Omega_{+\mu,m}^{*}
\right),
\]
where the relative phase in the term containing $G(r)$ differs from that in $\epsilon\Theta\eta_m^*$, since complex conjugation changes $i$ to $-i$.

For the second spinor field, $\chi_{\epsilon m}$, we introduce two other real radial functions, $\widehat F(r)$ and $\widehat G(r)$, independent of $F(r)$ and $G(r)$, and assume
\begin{align}
\chi_{\epsilon m}
&=
\mathcal C_j e^{+i\omega t}
\left[
\widehat F(r)\mathcal V^\epsilon_{-\mu,m}
-
i\widehat G(r)\mathcal V^\epsilon_{+\mu,m}
\right].
\label{eq:ansatz_chi}
\end{align}
Although the spinors used to construct these two fields are singular according to the Lounesto classification, this property does not necessarily hold for their complex linear combinations.

Using $\widetilde{\lambda}_{\epsilon m}=\chi_{\epsilon m}^{T}\mathsf C$ and defining
\[
\widetilde{\mathcal U}^\epsilon_{\kappa_Dm}
=
\left(\mathcal V^\epsilon_{\kappa_Dm}\right)^T
\mathsf C,
\]
the dual takes the form
\begin{align}
\widetilde{\lambda}_{\epsilon m}
&=
\mathcal C_j e^{+i\omega t}
\left[
\widehat F(r)
\widetilde{\mathcal U}^\epsilon_{-\mu,m}
-
i\widehat G(r)
\widetilde{\mathcal U}^\epsilon_{+\mu,m}
\right]
\label{eq:ansatz_dual}
\end{align}
and, with this choice of time dependence, the scalar bilinear and the products $(\nabla_\mu\chi_{\epsilon m})^T\mathsf C\nabla_\nu\lambda_{\epsilon m}$ in the kinetic term are time independent, since the spin connection is also time independent.

Although the individual contributions $T_{\mu\nu}^{(\epsilon m)}$ depend on the angular coordinates, spherical symmetry can be recovered by taking the same radial amplitudes and frequency for all magnetic projections $m=-j,\ldots,j$ at fixed $j$. Summing over the contributions of the field pairs $(\chi_{\epsilon m},\lambda_{\epsilon m})$ then gives the scalar bilinear and the energy--momentum tensor,
\begin{align}
X
&=
\operatorname{Re}
\sum_{\epsilon=S,A}
\sum_{m=-j}^{j}
\widetilde{\lambda}_{\epsilon m}
\lambda_{\epsilon m},
\nonumber\\
T_{\mu\nu}
&=
\sum_{\epsilon=S,A}
\sum_{m=-j}^{j}
T_{\mu\nu}^{(\epsilon m)}
-g_{\mu\nu}V(X),
\label{eq:fechamento_diagonal_multipleto}
\end{align}
where $T_{\mu\nu}^{(\epsilon m)}$ denotes the contribution of each field pair from the kinetic term and the coupling to curvature, with the potential evaluated on the total bilinear $X$. The sums are calculated using the addition identities for the spinor spherical harmonics, which for each $\kappa_D=\pm\mu$ give
\begin{align}
\sum_{m=-j}^{j}
\Omega_{\kappa_Dm}
\Omega_{\kappa_Dm}^{\dagger}
&=
\frac{2j+1}{8\pi}\mathbb{I}_2,
\nonumber\\
\sum_{m=-j}^{j}
\Omega_{\kappa_Dm}^{\dagger}
\Omega_{\kappa_Dm}
&=
\frac{2j+1}{4\pi},
\label{eq:identidades_adicao}
\end{align}
in turn, for the mixed terms involving the two orbital angular momenta, the corresponding identities are
\begin{align}
\sum_{m=-j}^{j}\Omega_{-\mu,m}^{\dagger}\Omega_{+\mu,m}&=0,
\label{eq:contracao_cruzada_zero}\\
\sum_{m=-j}^{j}\Omega_{-\mu,m}^{\dagger}
(\boldsymbol{\sigma}\cdot\hat{\boldsymbol r})\Omega_{+\mu,m}
&=-\frac{2j+1}{4\pi}.
\label{eq:contracao_cruzada_sigma}
\end{align}
Notice that these identities hold locally on the sphere, without any integration over the angular coordinates, as required for our model in which the gravitational source must be spherically symmetric at each point in spacetime.

For a static metric, the temporal--radial component must also vanish, $T_{tr}=0$, as shown in Appendix~\ref{cinetico} for our solutions.

Let us now fix the normalization of the fields. Using \eqref{eq:pareamento_angular}, the sum over $\epsilon$ and $m$ gives a factor $\mathcal N_j$, which becomes independent of $j$ by choosing $\mathcal C_j$ as follows,
\begin{align}
\mathcal N_j
=
4\mathcal C_j^2
\frac{2j+1}{4\pi}, \qquad&
\mathcal C_j
=
\sqrt{\frac{2\pi}{2j+1}},\nonumber\\
\therefore \mathcal{N}_{j} &= 2,
\label{eq:normalizacao_Nj}
\end{align}
and the scalar bilinear assumes the simple form
\begin{align}
X
&=
2\left(
\widehat F F+
\widehat G G
\right).
\label{eq:X_ansatz_normalizado}
\end{align}
With this choice of normalization, the same expression can be used for $X(r)$ in the potential and in the coupling to curvature, irrespective of the value of $j$.
\newline


\subsection{Radial Field Equations}
\label{subsec:perfis_radiais}

With the curvature coupling fixed by the spinorial Klein--Gordon equation, Eq.~\eqref{eq:eom_lambda} becomes
\begin{align}
0=
\Bigg\{
&B\left[
\partial_r^2
+\mathcal P_g\,\partial_r
+\mathcal Q_g
\right]
+\omega^2e^{-2\Phi}
-V_X
\nonumber\\
&-\frac{1}{r^2}
\left(
\mathcal K_\Omega^2
+\sqrt B\,\mathcal K_\Omega
\right)
-i\mathcal C_g\,\mathcal J
\Bigg\}\lambda_{\epsilon m},
\label{eq:operador_antes_projecao}
\end{align}
where
\begin{align}
\mathcal P_g
&\equiv
\Phi'+\frac{B'}{2B}+\frac{2}{r},
\label{eq:def_Pg}
\\[4pt]
\mathcal Q_g
&\equiv
\frac{\Phi''}{2}
+\frac{(\Phi')^2}{4}
+\frac{\Phi'}{r}
+\frac{B'\Phi'}{4B}
+\frac{B'}{2Br},
\label{eq:def_Qg}
\\[4pt]
\mathcal C_g
&\equiv
\omega e^{-\Phi}\sqrt B\,\Phi',
\label{eq:def_Cg}
\end{align}
notice that $\mathcal Q_g$ already takes into account the contribution $-R/4$ coming from the nonminimal coupling. Writing the Ricci scalar as
\begin{align}
R
&=R_{\mathrm{rad}}+\frac{2(1-B)}{r^2},
\nonumber\\[4pt]
R_{\mathrm{rad}}
&\equiv
B\left[
-2\Phi''
-2(\Phi')^2
-\frac{B'\Phi'}{B}
-\frac{4\Phi'}{r}
-\frac{2B'}{Br}
\right],
\label{eq:def_Rrad}
\end{align}
we can express $B\mathcal Q_g$ in a more compact form,
\begin{align}
B\mathcal Q_g
&=-\frac{B}{4}(\Phi')^2
-\frac{R_{\mathrm{rad}}}{4}.
\label{BQfinal}
\end{align}

In the Cartesian spinor frame, $\mathcal K_\Omega=\operatorname{diag}(\mathcal K_D,\mathcal K_D)$, where $\mathcal K_D=-(\bm\sigma\cdot\bm L+I_2)$ as in Appendix~\ref{app:angular}; in the spherical coframe it is transformed as described in the same appendix. The spinors $\mathcal U^\epsilon_{\kappa_Dm}$ and $\mathcal V^\epsilon_{\kappa_Dm}$ are eigenfunctions of the angular operator $\mathcal K_\Omega$, with
\begin{align}
\mathcal K_\Omega
\mathcal U^\epsilon_{\kappa_Dm}
&=\kappa_D
\mathcal U^\epsilon_{\kappa_Dm},
\nonumber\\
\mathcal K_\Omega
\mathcal V^\epsilon_{\kappa_Dm}
&=\kappa_D
\mathcal V^\epsilon_{\kappa_Dm},
\qquad \kappa_D=\pm\mu.
\label{eq:Komega_autovalor}
\end{align}
On the other hand, $\mathcal J$ maps each angular spinor to the one with opposite $\kappa_D$ within the same basis, and it is precisely this term in the field equation that couples $F$ and $G$. It is convenient to define
\begin{align}
\mathcal D_{\kappa_D}[u]
&=B\left(
u''+\mathcal P_g u'+\mathcal Q_g u
\right)
\nonumber\\
&\quad+
\left[
\omega^2e^{-2\Phi}
-V_X
-\frac{\kappa_D^2+\kappa_D\sqrt B}{r^2}
\right]u,
\label{eq:operador_Lkappa}
\end{align}
where $u$ stands for the radial amplitude associated with a given $\kappa_D$ and $V_X$ is evaluated on the same bilinear $X$ for all four radial amplitudes. In the case of $F(r)$, the angular contribution to the radial potential is
\begin{align}
\frac{\mu^2-\mu\sqrt B}{r^2},
\label{eq:barreira_F}
\end{align}
while for $G(r)$,
\begin{align}
\frac{\mu^2+\mu\sqrt B}{r^2}.
\label{eq:barreira_G}
\end{align}
In the flat-spacetime limit ($B\to1$ and $\Phi\to0$) the angular contributions reduce to the usual centrifugal terms,
\begin{align}
\frac{\mu(\mu-1)}{r^2}
&=\frac{\ell_F(\ell_F+1)}{r^2},
&
\frac{\mu(\mu+1)}{r^2}
&=\frac{\ell_G(\ell_G+1)}{r^2},
\label{eq:barreiras_limite_plano}
\end{align}
with $\ell_F=j-1/2$ and $\ell_G=j+1/2$.

With the ansatz for $\lambda_{\epsilon m}$, the term $-i\mathcal C_g\mathcal J$ mixes the two angular spinors with the relative signs given by Eq.~\eqref{eq:fechamento_J_parceiros}. Collecting the coefficients of each angular spinor, the radial equations for $F$ and $G$ become
\begin{align}
\mathcal D_{-\mu}[F]
+\mathcal C_g G
&=0,
\label{eq:radial_F}
\\
\mathcal D_{+\mu}[G]
-\mathcal C_g F
&=0.
\label{eq:radial_G}
\end{align}

For $\chi_{\epsilon m}$, Eq.~\eqref{eq:eom_dual} gives the same covariant equation as for $\lambda_{\epsilon m}$, but the time dependence $e^{+i\omega t}$ reverses the sign of the coupling term $-i\mathcal C_g\mathcal J$, while $\mathcal J$ acts with the opposite sign on the $\mathcal V^\epsilon_{\kappa_Dm}$ basis. Including the relative phase in Eq.~\eqref{eq:ansatz_chi}, we obtain the equations for the other two radial amplitudes,
\begin{align}
\mathcal D_{-\mu}[\widehat F]
-\mathcal C_g\widehat G
&=0,
\label{eq:radial_Fhat}
\\
\mathcal D_{+\mu}[\widehat G]
+\mathcal C_g\widehat F
&=0.
\label{eq:radial_Ghat}
\end{align}

Comparing the radial equations of the two fields, we can relate their amplitudes by
\begin{align}
\widehat F=F,
\qquad
\widehat G=-G.
\label{eq:subespaco_fisico}
\end{align}
This choice is compatible with the radial equations for nonzero $\Lambda$ as well, and will be imposed on the stationary solutions considered here. Appendix~\ref{app:fatorizacao-radial} discusses the more general constant amplitude relation and the auxiliary first-order system admitted by the linear potential. With Eq.~\eqref{eq:subespaco_fisico}, it is sufficient to solve the two second-order radial equations together with Einstein's equations.

Using the operators $P_\pm$ defined in Eq.~\eqref{eq:app-operadores-primeira-ordem}, with $\bar\omega\equiv\omega e^{-\Phi}$, let us introduce the residuals of the first-order radial equations,
\begin{align}
\mathcal E_F&\equiv P_-F-(\bar\omega+m_\star)G,\nonumber\\
\mathcal E_G&\equiv P_+G+(\bar\omega-m_\star)F.
\label{eq:residuos_fatorizacao}
\end{align}
Applying $P_+$ to $\mathcal E_F$ and $P_-$ to $\mathcal E_G$, and using Eqs.~\eqref{eq:radial_F} and \eqref{eq:radial_G}, one obtains
\begin{align}
P_+\mathcal E_F&=-(\bar\omega+m_\star)\mathcal E_G
+\Lambda X F,\nonumber\\
P_-\mathcal E_G&=(\bar\omega-m_\star)\mathcal E_F
+\Lambda XG,
\label{eq:eom_residuos_fatorizacao}
\end{align}
thus, while $\mathcal E_F=\mathcal E_G=0$ is compatible with the second-order radial equations for $\Lambda=0$, imposing both residuals to be zero in the presence of self-interactions would require $XF=XG=0$. Eqs.~\eqref{eq:residuos_fatorizacao} and \eqref{eq:eom_residuos_fatorizacao} can also be used to solve the second-order spinor field equations as a system of four first-order equations for $F$, $G$, $\mathcal E_F$ and $\mathcal E_G$, without imposing the vanishing of the residuals.


\subsection{Energy–Momentum Tensor and Einstein Equations}
\label{subsec:fontes_gravitacionais}

From the variation of our action with respect to the tetrad, with $\lambda_{\epsilon m}$ and $\chi_{\epsilon m}$ treated as independent fields, we obtain the energy--momentum tensor following the decomposition given by Chen et al.~\cite{ChenEtAl2025}. The curvature coupling contributes $\xi XG^{\mu\nu}+\xi(g^{\mu\nu}\Box-\nabla^\mu\nabla^\nu)X$, so it is convenient to write
\begin{align}
T^{\mu\nu}&=\xi XG^{\mu\nu}+\widetilde T^{\mu\nu}.
\label{eq:Tmat}
\end{align}
We denote the contraction of the covariant derivatives in the kinetic term by
\begin{align}
\mathcal K
\equiv
g^{\rho\sigma}
\operatorname{Re}\sum_{\epsilon,m}
\left(
\nabla_\rho\widetilde{\lambda}_{\epsilon m}
\right)
\left(
\nabla_\sigma\lambda_{\epsilon m}
\right),
\label{eq:def_K}
\end{align}
and $\Box X\equiv\nabla_\rho\nabla^\rho X$. 

Particular attention should be paid to the contribution coming from the variation of the spin connection, which gives
\begin{align}
T_{\mathrm{spin}}^{\mu\nu}
&=
\operatorname{Re}\Bigg\{
i\nabla_\sigma
\sum_{\epsilon,m}
\Big[
\widetilde{\lambda}_{\epsilon m}
\Sigma^{\sigma(\mu}
\nabla^{\nu)}\lambda_{\epsilon m}
\nonumber\\
&
+
\left(
\nabla^{(\mu}\widetilde{\lambda}_{\epsilon m}
\right)
\Sigma^{\nu)\sigma}
\lambda_{\epsilon m}
\Big]\Bigg\},
\label{eq:Tspin}
\end{align}
with
\begin{align}
\Sigma^{\mu\nu}
&=
-\frac{i}{4}
\left[
\gamma^\mu,
\gamma^\nu
\right],
\label{eq:Sigma_munu}
\end{align}
being the generators of Lorentz transformations in the spinor representation, written here with spacetime indices. Notice that in our definition of the dual, the matrix $\mathsf C$ itself does not depend on the tetrad, while the variation of $\Gamma_\mu$ enters through the covariant derivatives of both fields, and from \eqref{IdeGamma} the resulting contribution can be expressed in terms of $\widetilde{\lambda}_{\epsilon m}$. 

The tensor $\widetilde T^{\mu\nu}$ in Eq.~\eqref{eq:Tmat} is then
\begin{align}
\widetilde T^{\mu\nu}
={}&
2\operatorname{Re}\sum_{\epsilon,m}
\left(
\nabla^{(\mu}\widetilde{\lambda}_{\epsilon m}
\right)
\left(
\nabla^{\nu)}\lambda_{\epsilon m}
\right)\nonumber \\
&-
g^{\mu\nu}
\left[
\mathcal K
+
V(X)
\right]+
\xi
\left(
g^{\mu\nu}\Box
-
\nabla^\mu\nabla^\nu
\right)X
\nonumber\\
&
+
T_{\mathrm{spin}}^{\mu\nu}.
\label{eq:Ttilde}
\end{align}
In this way, part of the nonminimal coupling can be incorporated into the geometrical side of Einstein's equations,
\begin{align}
\label{eq:Fgrav_geral}
&\mathcal F
G^{\mu\nu}
=
\kappa\widetilde T^{\mu\nu},
\end{align}
with $\mathcal F\equiv1-\kappa\xi X$. In our case, with $\xi=1/2$,
\begin{align}
\mathcal F
=
1-\frac{\kappa X}{2}.
\label{eq:Fgrav}
\end{align}
Wherever $\mathcal F\neq0$, we can define an effective energy--momentum tensor
\begin{align}
T_{\mathrm{eff}}^{\mu\nu}
\equiv
\frac{\widetilde T^{\mu\nu}}
{\mathcal F},
\label{eq:Teff_def}
\end{align}
so that Einstein's equations take the form
\begin{align}
G^{\mu\nu}
=
\kappa T_{\mathrm{eff}}^{\mu\nu}.
\label{eq:einstein_efetiva}
\end{align}
It follows from Eqs.~\eqref{eq:Tmat} and \eqref{eq:einstein_efetiva} that $T_{\mathrm{eff}}^{\mu\nu}=T^{\mu\nu}$ on solutions of Einstein's equations wherever $\mathcal F\neq0$. For the main equilibrium families, we impose $\mathcal F>0$ throughout the radial domain, whereas extensions beyond this condition are examined in Section~\ref{sec:ultracompacidade} using the expressions for $T^{\mu\nu}$ derived below, which do not require division by $\mathcal F$.

Our ansatz for the spinor fields, with $\widehat F=F$ and $\widehat G=-G$ as in Eq.~\eqref{eq:subespaco_fisico}, gives, after summing over $\epsilon$ and $m$, a diagonal energy--momentum tensor with two equal angular components, as shown in Appendix~\ref{cinetico}, so that
\begin{align}
T^\mu{}_\nu
=
\operatorname{diag}
\left(
-\rho,
P_r,
P_\perp,
P_\perp
\right),
\label{eq:Tmat_diagonal}
\end{align}
where $\rho$, $P_r$ and $P_\perp$ represent the energy density, radial pressure and tangential pressure, respectively. For the components of $\widetilde T^\mu{}_\nu$, we use the notation
\begin{align}
\widetilde\rho
&\equiv-\widetilde T^t{}_t,
\nonumber\\
\widetilde P_r
&\equiv\widetilde T^r{}_r,
\nonumber\\
\widetilde P_\perp
&\equiv\widetilde T^\theta{}_\theta
=\widetilde T^\phi{}_\phi,
\label{eq:fontes_tilde}
\end{align}
which, on solutions of Einstein's equations, are related to the components of $T^\mu{}_\nu$ by
\begin{align}
\widetilde\rho
&=\mathcal F\rho,
\nonumber\\
\widetilde P_r
&=\mathcal F P_r,
\nonumber\\
\widetilde P_\perp
&=\mathcal F P_\perp.
\label{eq:fontes_efetivas}
\end{align}

In order to write the above quantities in a more compact form, it is useful to introduce the radial bilinears $X$, $Y$, $Z$ and $\mathcal A$, whose expressions in terms of the four radial amplitudes are given in Appendix~\ref{cinetico}. For our choice of $\widehat F$ and $\widehat G$,
\begin{align}
X
&=
2
\left(
F^2-G^2
\right),
&
Y
&=
2
\left[
(F')^2-(G')^2
\right],
\label{eq:X_Y}
\end{align}
and
\begin{align}
Z
&=
-2
\left(
F^2+G^2
\right),
&
\mathcal A
&=
-4FG,
\label{eq:Z_A}
\end{align}
In terms of these bilinears, the components of $\widetilde T^\mu{}_\nu$ in Eq.~\eqref{eq:Ttilde} take the form given in Eqs.~\eqref{eq:app-rho-source}--\eqref{eq:app-Pperp-source} of Appendix~\ref{app:variacao}.

The temporal component of Einstein's equations, with Eq.~\eqref{eq:def_B_M}, gives
\begin{align}
M'
=
\frac{\kappa}{2}r^2\rho,
\label{eq:einstein_M}
\end{align}
and from the radial component,
\begin{align}
\Phi'
=
\frac{
M+\frac{\kappa}{2}r^3P_r
}{
r^2B
}.
\label{eq:einstein_Phi}
\end{align}
The angular component of Einstein's equations, which relates the geometry to the tangential pressure $P_\perp$, can be written as
\begin{align}
B
\left[
\Phi''
+
(\Phi')^2
+
\frac{B'\Phi'}{2B}
+
\frac{\Phi'+B'/(2B)}{r}
\right]
=
\kappa P_\perp.
\label{eq:einstein_angular}
\end{align}
As a consequence of the Bianchi identity $\nabla_\mu G^{\mu\nu}=0$, these three equations are related once the spinor field equations are satisfied.

Substituting the components of $\widetilde T^\mu{}_\nu$ given in Eqs.~\eqref{eq:app-rho-source}--\eqref{eq:app-Pperp-source} into Eq.~\eqref{eq:Tmat}, the derivatives of $F$, $G$, $\mathcal E_F$ and $\mathcal E_G$ can be eliminated using the first-order system given by Eqs.~\eqref{eq:residuos_fatorizacao} and \eqref{eq:eom_residuos_fatorizacao}, without making use of Einstein's equations. The resulting expressions for $T^\mu{}_\nu$ can be written in terms of the radial functions
\begin{align}
F_-&=-\frac{\mathcal E_G}{2m_\star}, &
G_-&=-\frac{\mathcal E_F}{2m_\star},\nonumber\\
F_+&=F-F_-, & G_+&=G-G_-,
\label{eq:amplitudes_auxiliares_radiais}
\end{align}
and the corresponding combinations $S_\pm=F_\pm^2+G_\pm^2$, $D_\pm=F_\pm^2-G_\pm^2$ and $C_\pm=F_\pm G_\pm$, with $F_-$ and $G_-$ determined by the residuals of the first-order radial relations and therefore vanishing in the factorized solutions, for which $F_+=F$ and $G_+=G$. We refer to the auxiliary pairs $(F_+,G_+)$ and $(F_-,G_-)$ as the positive-sign and negative-sign sectors, respectively, according to the relative sign with which their quadratic combinations $S_\pm$ enter the energy density. In terms of these pairs, the energy density and pressures defined by Eq.~\eqref{eq:Tmat_diagonal} are given by
\begin{align}
\rho={}&4m_\star\bar\omega(S_+-S_-)
-\frac{\Lambda}{2}X^2,
\label{eq:rho_reduzida_nl}\\
P_r={}&4m_\star\left[\bar\omega(S_+-S_-)
-m_\star(D_++D_-)\right.\nonumber\\
&\left.\qquad+\frac{2\mu}{r}(C_+-C_-)\right]
-\frac{\Lambda}{2}X^2,
\label{eq:Pr_reduzida_nl}\\
P_\perp={}&-\frac{4m_\star\mu}{r}(C_+-C_-)
+\frac{\Lambda}{2}X^2.
\label{eq:Pperp_reduzida_nl}
\end{align}
The expressions for the components of $T^\mu{}_\nu$ are obtained without using Einstein's equations and satisfy $P_r'+(\rho+P_r)\Phi'+2(P_r-P_\perp)/r=0$ by virtue of the spinor field equations. Thus, Eqs.~\eqref{eq:einstein_M} and \eqref{eq:einstein_Phi}, together with Eqs.~\eqref{eq:residuos_fatorizacao} and \eqref{eq:eom_residuos_fatorizacao}, form a system of six first-order equations, with the angular component \eqref{eq:einstein_angular} retained as a numerical check.

For $\Lambda=0$ and $\mathcal E_F=\mathcal E_G=0$, the first-order equations~\eqref{eq:app-fatorizacao-primeira-ordem} and the energy density and pressures in Eqs.~\eqref{eq:rho_reduzida_nl}--\eqref{eq:Pperp_reduzida_nl} coincide with those of the positive-$\kappa$ Dirac stars of Sun et al.~\cite{SunEtAl2024KappaDirac}. This correspondence follows by expressing their Eqs.~(16) and (13) in the areal coordinate $r=se^{F_1(s)}$, with $\Phi(r)=F_0(s)$ and $\sqrt B=1+sF_1'(s)$ on the branch where $dr/ds>0$, and identifying their radial amplitudes as $a(s)=-\sqrt{m_\star}G(r)$ and $b(s)=\sqrt{m_\star}F(r)$, their spinor mass as $m_\star$ and their angular eigenvalue as $+\mu$.
\newline




\section{Regularity, Boundary Conditions, and Observables}
\label{sec:contorno}

We are looking for equilibrium solutions with a regular center, radial amplitudes that decay at infinity and an asymptotically flat geometry, which are the usual conditions in the study of boson stars~\cite{LieblingPalenzuela2023}. From now on, $G=1$ ($\kappa=8\pi$), in addition to $c=\hbar=1$, so that masses and lengths are expressed in Planck units, with the Planck mass $m_{\mathrm{Pl}}=G^{-1/2}$ set to unity.


\subsection{Central Regularity}
\label{subsec:regularidade_central}

The regularity of the geometry at the origin requires
\begin{align}
M(0)=0,
\qquad
B(0)=1,
\qquad
\Phi'(0)=0,
\label{eq:condicoes_geometricas_centrais}
\end{align}
and, assuming regular expansions of the energy density and pressures in even powers of \(r\), the metric functions near the origin can be written as
\begin{align}
M(r)
&=M_3r^3+\mathcal O(r^5),
\label{eq:serie_massa_central}
\\
\Phi(r)
&=\Phi_c+\Phi_2r^2+\mathcal O(r^4),
\label{eq:serie_lapso_central}
\\
B(r)
&=1-2M_3r^2+\mathcal O(r^4).
\label{eq:serie_B_central}
\end{align}
Substitution of these expressions into the temporal and radial components of Einstein's equations gives
\begin{align}
M_3
&=\frac{\kappa}{6}\rho_c,
&
\Phi_2
&=\frac{\kappa}{12}\left(\rho_c+3P_c\right),
\label{eq:coeficientes_metricos_centrais}
\end{align}
where
\begin{align}
\rho_c\equiv\rho(0),
\qquad
P_c\equiv P_r(0)=P_\perp(0).
\end{align}
The regularity also requires $P_r(0)=P_\perp(0)$ and the anisotropy
\begin{equation}
\Delta(r)\equiv P_\perp(r)-P_r(r)=\mathcal O(r^2),
\label{eq:def_anisotropia}
\end{equation}
for the assumed even expansions. The regular radial powers follow from the derivative and centrifugal terms in Eqs.~\eqref{eq:radial_F} and \eqref{eq:radial_G}, see Appendix~\ref{app:ramos_regulares}, so that with $p\equiv j-1/2=\mu-1$ the regular expansions are
\begin{align}
F(r)
&=F_pr^p+F_{p+2}r^{p+2}
+\mathcal O(r^{p+4}),
\label{eq:serie_F_central}
\\
G(r)
&=G_{p+1}r^{p+1}+G_{p+3}r^{p+3}
+\mathcal O(r^{p+5}).
\label{eq:serie_G_central}
\end{align}
Only for $j=1/2$ can $F(0)$ be nonzero. Although both amplitudes vanish at the origin for $j>1/2$, the derivative terms and inverse powers of $r$ in the sources can contribute at lower orders than $F^2$ and $G^2$.

Although $Y(0)=2F_1^2$ for $j=3/2$, substitution of the central expansions into the sources for every $p\geq1$ as described in Appendix~\ref{app:ramos_regulares} shows that the terms of order $r^{2p-2}$ cancel in $\widetilde\rho$, $\widetilde P_r$ and $\widetilde P_\perp$. Since $X=\mathcal O(r^{2p})$, the quartic term is of order $r^{4p}$ and does not affect these cancellations, and with $\mathcal F=1+\mathcal O(r^{2p})$ we obtain
\begin{align}
\rho(r),\quad P_r(r),\quad P_\perp(r)
&=\mathcal O(r^{2p}),
\qquad p\geq1.
\label{eq:ordem_fontes_centrais_excitadas}
\end{align}

Einstein's equations then give
\begin{align}
M(r)&=\mathcal O(r^{2p+3}),\nonumber\\
\Phi'(r)&=\mathcal O(r^{2p+1}).
\label{eq:ordem_geometria_central_excitada}
\end{align}
Thus, for $j>1/2$, $\rho_c=P_c=M_3=\Phi_2=0$. The implications of $\mathcal F(0)>0$ depend on $j$, since for $j=1/2$, with $F_c\equiv F_0=F(0)$ and $X(0)=2F_c^2$,
the central amplitude is restricted by
\begin{align}
\mathcal F(0)
&=1-\kappa F_c^2>0,
\nonumber\\
F_c^2
&<\frac{1}{\kappa},
\label{eq:limite_amplitude_central}
\end{align}
for $j>1/2$, $X(0)=0$ and hence $\mathcal F(0)=1$.


\subsection{Asymptotic Behavior}
\label{subsec:localizacao_assintotica}

At large radii, the spinor fields must vanish and the geometry must approach that of a flat spacetime, with a finite total mass,
\begin{align}
F(r)&\longrightarrow0,
&G(r)&\longrightarrow0,\nonumber\\
M(r)&\longrightarrow M_\infty<\infty,
&\Phi(r)&\longrightarrow\Phi_\infty.
\label{eq:condicoes_assintoticas}
\end{align}
Under these conditions, $B(r)\to1$ and $X(r)\to0$, and although a rescaling of the time coordinate and $\omega$ allows one to set $\Phi_\infty=0$, the quantity
\begin{align}
\bar{\omega}_{\infty}
=\omega e^{-\Phi_\infty}
\label{eq:frequencia_fisica}
\end{align}
is invariant under this transformation and gives the frequency measured by a static observer at infinity, reducing to $\bar{\omega}_\infty=\omega$ with our choice $\Phi_\infty=0$.

As $r\to\infty$, $\mathcal C_g\to0$ and $V_X\to\alpha$, so that in the Minkowski approximation Eqs.~\eqref{eq:radial_F} and \eqref{eq:radial_G} become
\begin{align}
u''
+\frac{2}{r}u'
-\left[
k_\infty^2
+\frac{\ell(\ell+1)}{r^2}
\right]u
\simeq0,
\label{eq:operador_assintotico_plano}
\end{align}
where
\begin{align}
k_\infty^2
&=\alpha-\bar{\omega}_{\infty}^2,
\label{eq:escala_decaimento}
\\
\ell
&=\ell_F=j-\frac12
\qquad\text{for }u=F,
\nonumber\\
\ell
&=\ell_G=j+\frac12
\qquad\text{for }u=G.
\end{align}
Assuming \(k_\infty^2>0\), the solution that vanishes at infinity is proportional to the modified spherical Bessel function of the second kind, \(k_\ell(k_\infty r)\), whose asymptotic behavior is given by
\begin{align}
u_{\mathrm{dec}}(r)
&=
C_\ell\frac{e^{-k_\infty r}}{r}
\left[
1+\mathcal O\left(\frac1r\right)
\right],
\label{eq:decaimento_assintotico}
\end{align}
where \(C_\ell\) is a constant, which in general is different for the two radial amplitudes.

From the definition of $B(r)$ in Eq.~\eqref{eq:def_B_M}, with $M(r)\to M_\infty$, and from Einstein's equation for $\Phi'(r)$, Eq.~\eqref{eq:einstein_Phi}, assuming $r^3P_r(r)\to0$ and $\Phi_\infty=0$, one obtains\footnote{Throughout this work, we use the standard Landau notation, in which $f(x)=O(g(x))$ means that $|f(x)/g(x)|$ remains bounded in the corresponding limit, whereas $f(x)=o(g(x))$ means that $f(x)/g(x)\to0$.}
\begin{align}
B(r)&=1-\frac{2M_\infty}{r}
+o\left(\frac1r\right),\\
\Phi(r)&=-\frac{M_\infty}{r}
+o\left(\frac1r\right).
\end{align}
The asymptotic expansion in Appendix~\ref{app:expansoes} shows that the gravitational correction changes the power of $r$ multiplying the exponential without changing the decay rate $k_\infty$. The exponential decay of the sources in Eqs.~\eqref{eq:rho_reduzida_nl}--\eqref{eq:Pperp_reduzida_nl} ensures convergence of the mass integral, with exponential localization requiring
\begin{align}
\bar{\omega}_{\infty}^2<\alpha.
\label{eq:condicao_localizacao}
\end{align}
It is convenient to work with a dimensionless frequency, which for positive values of \(\bar{\omega}_\infty\) is defined as
\begin{align}
\nu
\equiv
\frac{\bar{\omega}_{\infty}}{m_\star},
\qquad 0<\nu<1.
\label{eq:frequencia_adimensional}
\end{align}
Notice that, unlike the behavior of the fields near the origin, the condition for exponential localization does not depend on $j$, since for fixed $j$ the centrifugal terms decay as $r^{-2}$.

The numerical Robin conditions and the gravitational correction to $u'/u$ are given in Eqs.~\eqref{eq:app-robin-tail} and \eqref{eq:app-gravitational-tail}.
\newline


\subsection{Global Quantities and Radial Diagnostics}
\label{subsec:massa_carga_global}

Integrating Eq.~\eqref{eq:einstein_M} from the origin, where $M(0)=0$, gives the Misner--Sharp mass and its asymptotic limit, the Arnowitt--Deser--Misner (ADM) mass,
\begin{align}
M(r)
&=\frac{\kappa}{2}
\int_0^r \bar r^{\,2}\rho(\bar r)\,
\mathrm d\bar r,
\label{eq:massa_integrada}\\
M_\infty
&=\frac{\kappa}{2}
\int_0^\infty r^2\rho(r)\,\mathrm dr.
\label{eq:massa_total_integrada}
\end{align}
The static geometry also allows us to calculate the mass using Komar's definition~\cite{Komar1959}, which for the timelike Killing vector $\partial_t$ normalized by $\Phi_\infty=0$ gives
\begin{align}
M_{\mathrm K}(r)
=
r^2e^{\Phi(r)}\sqrt{B(r)}\,\Phi'(r).
\label{eq:massa_komar_superficie}
\end{align}
For regular, horizonless and asymptotically flat solutions, one can use Einstein's equations to express the total Komar mass in terms of the energy density and pressures,
\begin{align}
M_{\mathrm K}(\infty)
&=
\frac{\kappa}{2}
\int_0^\infty
\frac{e^\Phi}{\sqrt B}\,
r^2
\left(\rho+P_r+2P_\perp\right)
\mathrm dr\nonumber\\
&=M_\infty,
\label{eq:massa_komar_volume}
\end{align}
providing an additional numerical check of $M_\infty$ through a distinct integral of the sources. At finite radii $M_{\mathrm K}(r)$ and $M(r)$ need not coincide, and the corresponding integral identities on the numerical domain are given in Eqs.~\textup{(S14)} and \textup{(S15)}.

Another quantity of interest is the conserved charge associated with the global phase symmetry of the spinor fields, under which the fields transform as
\begin{align}
\lambda_{\epsilon m}
&\longrightarrow
e^{-i\vartheta}\lambda_{\epsilon m},
&
\chi_{\epsilon m}
&\longrightarrow
e^{+i\vartheta}\chi_{\epsilon m},
\label{eq:simetria_global_fase}
\end{align}
where $\vartheta$ is a real constant, with the opposite phases canceling in $X$ and in the kinetic term. From the invariance of the action under this transformation, Noether's theorem gives the current
\begin{align}
j_{\mathrm N}^{\mu}
=\operatorname{Re}\!\left\{
i\sum_{\epsilon,m}
\left[
\left(\nabla^\mu\chi_{\epsilon m}\right)^T
\mathsf C\lambda_{\epsilon m}
-
\chi_{\epsilon m}^{T}\mathsf C
\nabla^\mu\lambda_{\epsilon m}
\right]\right\},
\label{eq:corrente_noether_cov}
\end{align}
which satisfies $\nabla_\mu j_{\mathrm N}^{\mu}=0$ by virtue of the equations of motion for the two fields.

With our ansatz, and \eqref{eq:subespaco_fisico}, the sum over $\epsilon$ and $m$ gives the temporal component of the current,
\begin{align}
j_{\mathrm N}^{t}
=
2\omega e^{-2\Phi}X
-
e^{-\Phi}\sqrt B\,\Phi'\mathcal A.
\label{eq:corrente_noether_temporal}
\end{align}
Notice that the first contribution comes from the harmonic time dependence of the spinor fields, while the second arises from $\Gamma_t$.

As derived in Appendix~\ref{app:fases_variacional}, for real radial amplitudes the radial component of the Noether current vanishes even before imposing the relation in Eq.~\eqref{eq:subespaco_fisico}, while the angular components vanish upon summing over the multiplet, so that $j_{\mathrm N}^{\mu}=(j_{\mathrm N}^{t},0,0,0)$.

On a hypersurface $\Sigma_t$ of constant $t$, with future-directed unit normal covector $n_\mu=(-e^\Phi,0,0,0)$ and spatial volume element $\sqrt h\,\mathrm d^3x=r^2\sin\theta\,\mathrm dr\,\mathrm d\theta\,\mathrm d\phi/\sqrt B$, the conserved charge is given by
\begin{align}
Q
&=
-\int_{\Sigma_t}
\sqrt h\,n_\mu j_{\mathrm N}^{\mu}\,
\mathrm d^3x
\nonumber\\
&=
4\pi
\int_0^\infty
r^2
\left[
\frac{2\omega e^{-\Phi}}{\sqrt B}X
-
\Phi'\mathcal A
\right]
\mathrm dr.
\label{eq:carga_noether_fase}
\end{align}
The regularity of the fields and geometry at the origin, together with the exponential decay of the amplitudes at infinity, ensures the convergence of this integral.

Using the radial amplitudes introduced in Eq.~\eqref{eq:amplitudes_auxiliares_radiais}, the integrand in Eq.~\eqref{eq:carga_noether_fase} can also be expressed in terms of $S_+$ and $S_-$, apart from a total radial derivative proportional to $(r^2FG)'$, whose contribution vanishes at both integration limits, see Eq.~\eqref{eq:app-charge-integrand-identity}, giving
\begin{align}
Q
&=
16\pi m_\star
\int_0^\infty
\frac{r^2}{\sqrt B}
\left(S_+-S_-\right)
\mathrm dr,
\label{eq:carga_auxiliar}
\end{align}
which provides an equivalent expression for the conserved charge. In the factorized sector, $S_-=0$ and $S_+=F^2+G^2$, so that Eq.~\eqref{eq:carga_auxiliar} agrees with the integrated Dirac charge obtained from Eq.~(14) of Ref.~\cite{SunEtAl2024KappaDirac} using the amplitude correspondence of Section~\ref{subsec:fontes_gravitacionais}. The radial integrands of the two charges differ by the total derivative in Eq.~\eqref{eq:app-charge-integrand-identity}.

To investigate how much the spin connection contributes to the total charge along a family of solutions, it is convenient to write
\begin{align}
Q
&=
I_\omega+I_\Gamma,
\label{eq:decomposicao_carga}
\\
I_\omega
&=
8\pi\omega
\int_0^\infty
\frac{r^2e^{-\Phi}}{\sqrt B}\,
X\,\mathrm dr,
\label{eq:carga_temporal}
\\
I_\Gamma
&=
-4\pi
\int_0^\infty
r^2\Phi'\mathcal A\,
\mathrm dr.
\label{eq:carga_conexao}
\end{align}
Since the spinor fields considered here are classical, the conserved charge $Q$ is not interpreted as the number of particles in the object.

Given that $m_\star$ has dimensions of mass in natural units, it is interesting to compare the total mass of the object with the quantity $m_\star|Q|$ by introducing
\begin{align}
\mathcal B
=
M_\infty
-
m_\star|Q|,
\label{eq:diagnostico_ligacao_fase}
\end{align}
which resembles the binding energy of boson stars and is used here only as a diagnostic for comparing mass and charge.

As in boson stars, there is no stellar surface at a finite radius, so that for solutions with positive total mass and nonnegative energy density, for which $M(r)$ is nondecreasing, the size of the object can be characterized by the radius containing a fraction $f$ of its total mass,
\begin{align}
M(R_f)
=
fM_\infty,
\qquad 0<f<1,
\label{eq:raio_fracao_massa}
\end{align}
with $f=0.90$ in most of our analysis, i.e., $M(R_{90})=0.90M_\infty$. The energy density remains nonnegative in the numerical solutions of the three main families with $\Lambda=4$ and in the additional angular sectors studied in Section~\ref{subsec:large-angular-momentum}.

Another way of characterizing the matter distribution is to look at the compactness as a function of the radial coordinate and its maximum value,
\begin{align}
C(r)
&\equiv\frac{2M(r)}{r}=1-B(r),
\label{eq:compactacao_local}\\
C_{\max}
&\equiv\max_{r>0}C(r).
\label{eq:compactacao_maxima}
\end{align}
A compactness can also be associated with each of the radii $R_f$ defined above,
\begin{align}
C_f
&\equiv\frac{2M(R_f)}{R_f}
=\frac{2fM_\infty}{R_f},
\label{eq:compactacao_fracao_massa}
\end{align}
which, for $f=0.90$, yields $C_{90}=1.8M_\infty/R_{90}$.

In order to quantify the departure of our solutions from the factorized radial equations~\eqref{eq:app-fatorizacao-primeira-ordem}, it is convenient to introduce a dimensionless measure of the factorization residuals defined in Eq.~\eqref{eq:residuos_fatorizacao},
\begin{align}
\eta_{\mathrm{f}}
&\equiv
\frac{1}{2m_\star}
\left[
\frac{
\displaystyle\int_0^\infty
\frac{r^2}{\sqrt B}
\left(\mathcal E_F^2+\mathcal E_G^2\right)
\mathrm dr
}{
\displaystyle\int_0^\infty
\frac{r^2}{\sqrt B}
\left(F^2+G^2\right)
\mathrm dr
}
\right]^{1/2},
\label{eq:diagnostico_fatorizacao}
\end{align}
whose behavior along the families of equilibrium solutions allows us to investigate how the first-order relations are recovered in this norm in the weak-field limit and how their residuals change with the self-interaction coupling.


\subsection{Curvature Invariants and Energy Conditions}
\label{subsec:admissibilidade_global}

Besides the conditions established at the origin and at infinity, the main equilibrium families are required to satisfy two other conditions throughout the radial domain,
\begin{align}
B(r)&>0,
&
\mathcal F(r)&>0,
\qquad r\geq0.
\label{eq:condicoes_admissibilidade_global}
\end{align}
The first condition is related to the compactness of the object, since $B(r)=1-C(r)$, so that for $r>0$
\begin{align}
B(r)>0
\quad\Longleftrightarrow\quad
C(r)<1,
\label{eq:compactacao_sem_horizonte}
\end{align}
which excludes zeros of $B(r)$ in the static region, while the second condition ensures that $T_{\mathrm{eff}}^{\mu\nu}$ in Eq.~\eqref{eq:Teff_def} is well defined.

In terms of the components of $T^\mu{}_\nu$ defined in Eq.~\eqref{eq:Tmat_diagonal}, the null (NEC), weak (WEC), strong (SEC) and dominant (DEC) energy conditions~\cite{MartinMorunoVisser2017} are given by
\begin{align}
\text{NEC:}\quad&\rho+P_r\geq0,\quad\rho+P_\perp\geq0,
\label{eq:nec}\\
\text{WEC:}\quad&\rho\geq0\quad\text{(and NEC)},
\label{eq:wec}\\
\text{SEC:}\quad&\rho+P_r+2P_\perp\geq0\quad\text{(and NEC)},
\label{eq:sec}\\
\text{DEC:}\quad&\rho\geq0,\quad\rho-|P_r|\geq0,\nonumber\\
&\rho-|P_\perp|\geq0.
\label{eq:dec}
\end{align}
The energy conditions are checked using the resulting energy density and pressures, without imposing the inequalities in the numerical calculation.

From Einstein's equations, the Ricci scalar and the quadratic Ricci invariant can be written in terms of the energy density and pressures,
\begin{align}
R
&=\kappa\left(\rho-P_r-2P_\perp\right),
\label{eq:ricci_escalar_materia}\\
R_{\mu\nu}R^{\mu\nu}
&=\kappa^2\left(\rho^2+P_r^2+2P_\perp^2\right).
\label{eq:ricci_quadrado_materia}
\end{align}
The Ricci invariants can also be calculated from derivatives of the metric, with the Kretschmann scalar $K\equiv R_{\mu\nu\rho\sigma}R^{\mu\nu\rho\sigma}$ given in Appendix~\ref{app:central-curvature} and the quadratic Weyl invariant $W\equiv C_{\mu\nu\rho\sigma}C^{\mu\nu\rho\sigma}$ following from
\begin{align}
W=K-2R_{\mu\nu}R^{\mu\nu}
+\frac{R^2}{3}.
\label{eq:weyl_decomposicao}
\end{align}
From the central expansions derived in Appendix~\ref{app:central-curvature}, we find that the curvature invariants are finite for $j=1/2$, with $W(0)=0$, whereas for $j>1/2$,
\begin{align}
R&=\mathcal O(r^{2p}),\nonumber\\
R_{\mu\nu}R^{\mu\nu},\quad K,\quad W
&=\mathcal O(r^{4p}),
\qquad p\geq1,
\end{align}
so all four invariants vanish at the origin.
\newline




\section{Equilibrium Families}
\label{sec:familias_equilibrio}

For the main numerical analysis, we select one family of nodeless equilibrium solutions in each of the angular momentum sectors $j=1/2$, $3/2$ and $5/2$, with $\alpha=0.075\,m_{\mathrm{Pl}}^2$, $\xi=1/2$ and $\Lambda=4$, while solutions with other values of $\Lambda$, including $\Lambda=0$, are used to investigate the influence of self-interactions, extending the analysis to $j=7/2$, $9/2$, $11/2$ and $19/2$ in Section~\ref{subsec:large-angular-momentum}. These equilibrium solutions are obtained by solving the six first-order equations of Section~\ref{subsec:fontes_gravitacionais} subject to the regularity and localization conditions established in Section~\ref{sec:contorno}, following the numerical procedures described in Appendix~\ref{app:numerica}.


\subsection{Weak-Field Regime}
\label{subsec:weak_field_regime}

Let us first examine the solutions in the weak-field regime, where the length associated with the exponential decay of the fields increases as $\nu\to1^-$, and introduce $\delta\equiv1-\nu$ to expand the squared inverse decay length in Eq.~\eqref{eq:escala_decaimento} as
\begin{align}
k_\infty^2
&=\alpha(1-\nu^2)\nonumber\\
&=2\alpha\delta+\mathcal O(\delta^2),
\label{eq:weak_field_decay_scale}
\end{align}
which motivates the dimensionless coordinate
\begin{align}
x=\sqrt{2\alpha\delta}\,r.
\label{eq:weak_field_radial_coordinate}
\end{align}
The numerical solutions near $\nu=1$ suggest the rescalings
\begin{align}
F(r)&=\delta f(x),\nonumber\\
G(r)&=\delta^{3/2}g(x),\nonumber\\
\Phi(r)&=\delta\varphi(x),\nonumber\\
M(r)&=\sqrt{\frac{\delta}{2\alpha}}\,m(x),
\label{eq:weak_field_rescalings}
\end{align}
where $f$, $g$, $\varphi$ and $m$ denote the leading terms of the assumed regular expansions in $\delta$ at fixed $x$, with primes denoting derivatives with respect to $x$. With the two radial amplitudes scaling with different powers of $\delta$, the contribution of $G^2$ to $X$ is of higher order than that of $F^2$, and Eqs.~\eqref{eq:def_B_M} and \eqref{eq:Fgrav} give
\begin{align}
B(r)
&=
1-2\delta\frac{m(x)}{x}
+\mathcal O(\delta^2),\nonumber\\
\mathcal F(r)
&=
1-\kappa\delta^2f^2(x)
+\mathcal O(\delta^3).
\label{eq:weak_field_metric_coefficient}
\end{align}
Since $X=2\delta^2 f^2+O(\delta^3)$, the quartic term in $V(X)$ is of order $\delta^4$ and therefore does not contribute to the leading terms of $\widetilde\rho$, $\widetilde P_r$ and $\widetilde P_\perp$ in Eqs.~\eqref{eq:app-rho-source}--\eqref{eq:app-Pperp-source}. At order $\delta^2$, the contributions $\bar\omega^2 X$ from $K_t$ and $\alpha X$ from $V(X)$ add in $\widetilde\rho$ and cancel in both pressures, so that Eq.~\eqref{eq:fontes_efetivas} gives
\begin{align}
\rho
&=
4\alpha\delta^2 f^2
+\mathcal O(\delta^3),\nonumber\\
P_r,\ P_\perp
&=
\mathcal O(\delta^3).
\label{eq:weak_field_matter_sources}
\end{align}
The lowest-order terms of Eqs.~\eqref{eq:einstein_M} and \eqref{eq:einstein_Phi} then yield
\begin{align}
m'
&=
\kappa x^2f^2,
\label{eq:weak_field_mass}
\\
\varphi'
&=
\frac{m}{x^2}.
\label{eq:weak_field_gravitational_potential}
\end{align}
To see how the self-interaction enters the second-order radial equations~\eqref{eq:radial_F} and \eqref{eq:radial_G} in the weak-field regime, let us also expand the coefficients $\omega^2e^{-2\Phi}-V_X$ and $\mathcal C_g$,
\begin{align}
\omega^2e^{-2\Phi}-V_X
&=-2\alpha\delta(1+\varphi)
+\mathcal O(\delta^2),
\label{eq:weak_field_frequency_expansion}\\
\mathcal C_g
&=\sqrt{2}\alpha\delta^{3/2}\varphi'
+\mathcal O(\delta^{5/2}).
\end{align}
For fixed $\Lambda$, the term $\Lambda X$ is of order $\delta^2$ and the coupling $\mathcal C_gG$ in Eq.~\eqref{eq:radial_F} is of order $\delta^3$, so that the leading equation for $F$ is independent of the self-interaction and, together with the Poisson equation obtained from Eqs.~\eqref{eq:weak_field_mass} and \eqref{eq:weak_field_gravitational_potential}, gives the Schr\"odinger--Poisson system
\begin{align}
f''+\frac{2}{x}f'
-\frac{p(p+1)}{x^2}f
&=
(1+\varphi)f,
\label{eq:weak_field_schrodinger}
\\
\varphi''+\frac{2}{x}\varphi'
&=
\kappa f^2,
\label{eq:weak_field_poisson}
\end{align}
with $p=j-1/2$. In contrast, the coupling $\mathcal C_gF$ in Eq.~\eqref{eq:radial_G} contributes at the same order ($\delta^{5/2}$) as the remaining terms and must therefore be retained in the leading equation for $g$,
\begin{align}
g''+\frac{2}{x}g'
&-\frac{(p+1)(p+2)}{x^2}g	
-(1+\varphi)g=
\frac{\varphi'f}{\sqrt{2}}.
\label{eq:weak_field_equation_G}
\end{align}
By differentiating Eq.~\eqref{eq:weak_field_schrodinger}, one can verify that a particular solution of Eq.~\eqref{eq:weak_field_equation_G} is
\begin{align}
g
=
\frac{1}{\sqrt{2}}
\left(
f'-\frac{p}{x}f
\right),
\label{eq:weak_field_relation_FG}
\end{align}
which is precisely the relation obtained from the first-order equations~\eqref{eq:app-fatorizacao-primeira-ordem} for $\Lambda=0$ at this order in $\delta$. For the nodeless solutions, $f$ is the ground-state eigenfunction of the Schr\"odinger operator with potential $\varphi$ in the orbital sector $p$, and the centrifugal term in Eq.~\eqref{eq:weak_field_equation_G} exceeds that in Eq.~\eqref{eq:weak_field_schrodinger} by $2(p+1)/x^2$, excluding regular and localized homogeneous solutions at the same eigenvalue and ensuring that the relation~\eqref{eq:weak_field_relation_FG} is recovered even in the presence of self-interactions.

To examine the behavior of the global quantities introduced in Section~\ref{subsec:massa_carga_global}, let $m_\infty=m(\infty)$, so that the asymptotic mass follows by integrating Eq.~\eqref{eq:weak_field_mass}, while the Noether charge is obtained by substituting the rescalings into Eq.~\eqref{eq:carga_noether_fase} and taking into account that $I_\Gamma$ is of higher order than $I_\omega$, giving
\begin{align}
M_\infty
&\simeq
\frac{m_\infty}{\sqrt{2\alpha}}\,
\delta^{1/2}\nonumber\\
&=
\frac{\kappa}{\sqrt{2\alpha}}\,
\delta^{1/2}
\int_0^\infty x^2f^2(x)\,\mathrm dx.
\label{eq:weak_field_ADM_mass}\\[2pt]
Q
&\simeq
\frac{4\sqrt{2}\pi}{\alpha}
\delta^{1/2}
\int_0^\infty x^2f^2(x)\,\mathrm dx
\nonumber\\
&=
\frac{m_\infty}{\sqrt{2}\alpha}
\delta^{1/2}.
\label{eq:weak_field_noether_charge}
\end{align}
Although both the mass and the charge tend to zero as $\nu\to1^-$, the ratio between them approaches the mass scale $m_\star=\sqrt{\alpha}$, i.e.,
\begin{align}
\lim_{\nu\to1^-}
\frac{M_\infty}{m_\star Q}
=1.
\label{eq:weak_field_mass_charge_ratio}
\end{align}
Similarly, denoting by $x_{90}$ the value for which $m(x_{90})=0.90m_\infty$, one obtains the radius containing $90\%$ of the total mass and the maximum compactness of the object,
\begin{align}
R_{90}
&\simeq
\frac{x_{90}}{\sqrt{2\alpha}}\,
\delta^{-1/2},
\label{eq:weak_field_radius}\\[2pt]
C_{\max}
&\simeq
2\delta\max_{x>0}
\left[\frac{m(x)}{x}\right].
\label{eq:weak_field_compactness}
\end{align}
Consequently, as $\nu$ approaches unity in the weak-field regime, the objects become less massive and less compact, while the region occupied by the matter extends to larger radii. Although the solutions of the Schr\"odinger--Poisson system depend on $j$ through the centrifugal term, the exponents in the relations
\begin{align}
M_\infty,\ Q
&\propto(1-\nu)^{1/2},
\nonumber\\
R_{90}
&\propto(1-\nu)^{-1/2},
\nonumber\\
C_{\max}
&\propto1-\nu
\label{eq:weak_field_scaling_laws}
\end{align}
are independent of $j$. The coefficients multiplying these powers of $1-\nu$ can be obtained independently of the relativistic solutions by solving the Schr\"odinger--Poisson system with regularity at the origin and $f,\varphi\to0$ at infinity. As shown in Figure~S1 and Table~S1, the relativistic solutions approach both the predicted power laws and their coefficients as $\nu\to1^-$, with the agreement extending to the rescaled radial amplitudes $F/\delta$ and $G/\delta^{3/2}$, as verified numerically in Sections~S1.2 and S1.3.

Although the first-order relation~\eqref{eq:weak_field_relation_FG} is recovered at leading order even for $\Lambda\neq0$, it remains to determine how rapidly the departure from the first-order equations decreases as $\nu\to1^-$. Expanding Eqs.~\eqref{eq:eom_residuos_fatorizacao} in powers of $\delta$ and substituting the resulting residuals into Eq.~\eqref{eq:diagnostico_fatorizacao}, as derived in Appendix~\ref{app:weak_field_numerics}, gives
\begin{equation}
\eta_{\mathrm{f}}
\simeq K_j(1-\nu)^{3/2},
\label{eq:weak_field_residual_scaling}
\end{equation}
where, for fixed nonzero $\Lambda$, the exponent is independent of $j$, while the coefficient $K_j$ depends on the total angular momentum and is proportional to $|\Lambda|$. For $\Lambda=4$, the reduced equations give $K_j\simeq0.6366,0.1971,0.1056$ for $j=1/2,3/2,5/2$, respectively, in agreement with the values of $\eta_{\mathrm{f}}/(1-\nu)^{3/2}$ at the most dilute solution of each relativistic family within a relative difference of $2\times10^{-4}$, while the fitted exponents of $1.5003,1.5000,1.5003$ also confirm the predicted power law. The decrease in $K_j$ among these three angular momentum sectors motivates the investigation in Section~\ref{subsec:large-angular-momentum} of whether the influence of the self-interaction also decreases with increasing $j$ beyond the weak-field regime.


\subsection{Matter Distribution and Pressure Anisotropy}
\label{subsec:estrutura_radial_resultados}
\label{subsec:pressoes_anisotropia}

\begin{figure*}[!t]
\centering
\includegraphics[width=0.96\textwidth]{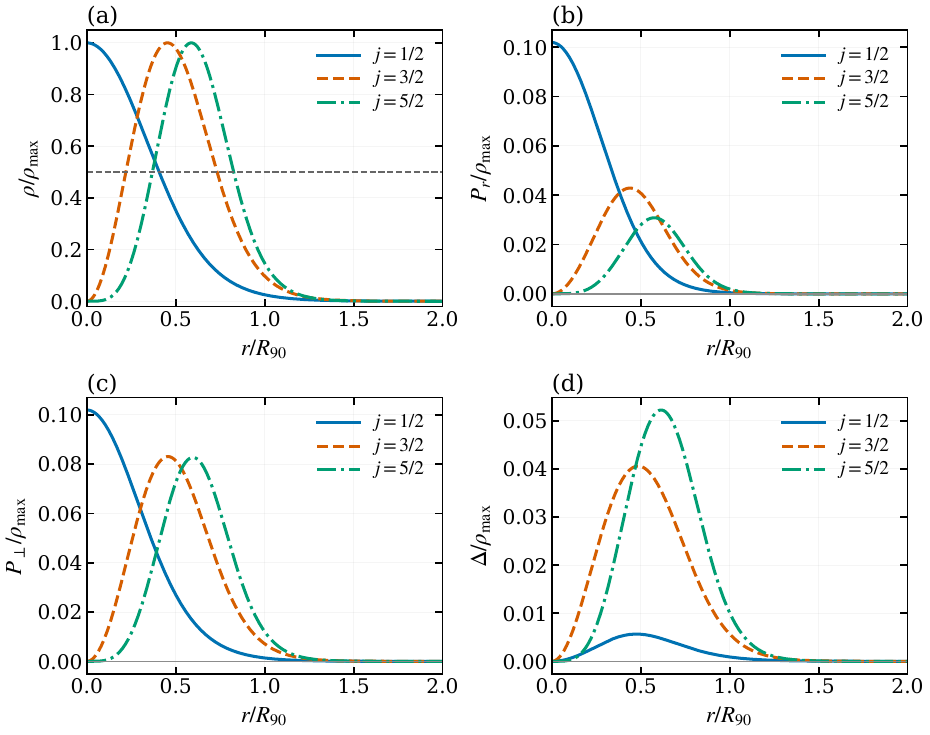}
\caption{Energy density (a), radial pressure (b), tangential pressure (c) and anisotropy (d) at the first local mass maxima for $\Lambda=4$, normalized by the density maximum of each solution and plotted against $r/R_{90}$. The horizontal dashed line in (a) marks $\rho/\rho_{\max}=1/2$}
\label{fig:densidade_primeiros_maximos}\label{fig:pressoes_anisotropia_primeiros_maximos}
\end{figure*}

Fig.~S2 shows the radial amplitudes at the first local mass maxima for $\Lambda=4$, where $F(r)$ decreases from a nonzero central value for $j=1/2$, whereas for $j>1/2$ it reaches its maximum away from the center, with the maximum of $|G|$ occurring at a larger radius than that of $|F|$ for each of the three solutions. The different radial behavior of the fields is reflected in the matter distribution in Fig.~\ref{fig:densidade_primeiros_maximos}(a), where for $j=1/2$ the density decreases monotonically from the center, whereas for $j=3/2$ and $5/2$ matter is distributed in shells with vanishing central density, with the density maximum occurring at larger $r/R_{90}$ as $j$ increases.

Shell-like distributions also occur in $\ell$-boson stars and Einstein--Dirac solitons~\cite{Alcubierre2018,LeithEtAl2020}, and the Komar energy density of the $\kappa$-Dirac stars in Ref.~\cite{SunEtAl2024KappaDirac} exhibits a similar displacement of its maximum away from the center for $|\kappa_D|>1$.. The behavior of the components of the energy--momentum tensor $T^\mu{}_\nu$ near the origin differs from that of minimally coupled $\ell$-boson stars, for which the gradient contributions to $\rho$ at $\ell\geq1$ are $O(r^{2\ell-2})$, whereas in our model the corresponding terms cancel independently of $\Lambda$, leaving $\rho,P_r,P_\perp=O(r^{2p})$, with $p=j-1/2$, as derived in Appendix~\ref{app:ramos_regulares}. Thus, even for $j=3/2$, for which the radial derivative of $F$ is nonzero at the origin, both the density and the pressures vanish there.

In order to characterize the thickness of the shells, let $R_{\rho,\pm}$ denote the radii on either side of the density maximum where $\rho=\rho_{\max}/2$, so that the width of the shell at half maximum is given by
\begin{equation}
\Delta R_\rho=R_{\rho,+}-R_{\rho,-}.
\label{eq:largura_cascas0}
\end{equation}
In Fig.~\ref{fig:densidade_primeiros_maximos}(a), the region between these two radii extends over roughly half of $R_{90}$ for both $j=3/2$ and $5/2$, which is why we refer to these solutions as \emph{thick shells}. From the values in Table~\ref{tab:matter-anisotropy-first-maxima}, we see that as $j$ increases, the density maximum moves outward relative to $R_{90}$ while the relative width $\Delta R_\rho/R_{90}$ decreases, and comparison with the first mass maxima for $\Lambda=0$ shows that the self-interaction changes this ratio by less than $0.005$. For $j=1/2$, on the other hand, the matter occupies the central region and there is only one positive radius at which the density is half its maximum value.

For the solution with $j=1/2$, both pressures reach their maxima at the center, whereas for the shells they increase from zero at the origin, as shown in Fig.~\ref{fig:pressoes_anisotropia_primeiros_maximos}(b) and (c). The radial variation of $P_r$ is related to the difference between the two pressures, $\Delta=P_\perp-P_r$, through the radial component of the conservation equation $\nabla_\mu T^{\mu\nu}=0$,
\begin{align}
P_r'(r)
&=
-\left[\rho(r)+P_r(r)\right]\Phi'(r)
+\frac{2\Delta(r)}{r}.
\label{eq:equilibrio_radial_anisotropico}
\end{align}
In the inner regions of the thick shells, where $\rho+P_r\geq0$ and $\Phi'>0$, the first term on the right-hand side tends to decrease the radial pressure as $r$ increases, so the increase in $P_r$ observed in Fig.~\ref{fig:pressoes_anisotropia_primeiros_maximos}(b) requires $2\Delta/r>(\rho+P_r)\Phi'$, i.e., in these regions the tangential pressure must be sufficiently larger than the radial pressure for the matter distribution to be in equilibrium.

While the maximum tangential pressures relative to $\rho_{\max}$ are nearly equal for the two thick shells, the maximum radial pressure relative to $\rho_{\max}$ decreases considerably as $j$ increases, as shown in Fig.~\ref{fig:pressoes_anisotropia_primeiros_maximos}(b) and (c). The anisotropy is much less pronounced for $j=1/2$ than for the shell solutions, with its maximum relative to the density maximum increasing with $j$, as shown in Fig.~\ref{fig:pressoes_anisotropia_primeiros_maximos}(d) and Table~\ref{tab:matter-anisotropy-first-maxima}. The influence of the self-interaction on the maximum anisotropy differs between the two types of matter distribution, since, relative to $\Lambda=0$, it reduces $\Delta_{\max}/\rho_{\max}$ for $j=1/2$ and slightly increases it for the shell solutions.

\begin{table}[!t]
\caption{Position of the energy-density maximum, shell width at half maximum and maximum anisotropy at the first local mass maxima for $\Lambda=4$. The shell width is defined only for $j>1/2$.}
\label{tab:matter-anisotropy-first-maxima}
\centering
\small
\begin{tabular}{cccc}
\toprule
$j$ & $r_{\rho,\max}/R_{90}$ & $\Delta R_\rho/R_{90}$ & $\Delta_{\max}/\rho_{\max}$ \\
\midrule
$1/2$ & $0$ & -- & $0.0057$ \\
$3/2$ & $0.453$ & $0.512$ & $0.0406$ \\
$5/2$ & $0.587$ & $0.457$ & $0.0523$ \\
\bottomrule
\end{tabular}
\end{table}

\begin{table*}[tp]
\caption{Normalized frequency, asymptotic mass, Noether charge, radius $R_{90}$, and compactness measures for solutions corresponding to the first local mass maxima of the $j=1/2$, $3/2$, and $5/2$ families with $\Lambda=4$.}
\label{tab:observaveis_solucoes_comparadas}
\centering
\begin{tabular}{ccccccc}
\toprule
$j$ &
$\nu$ &
$M_\infty$ &
$Q$ &
$R_{90}$ &
$C_{90}$ &
$C_{\max}$ \\
\midrule
$1/2$ & $0.812797$ & $2.89824$ &
$11.07136$ & $17.1045$ & $0.30500$ & $0.32811$ \\
$3/2$ & $0.809489$ & $4.81064$ &
$18.34822$ & $25.4319$ & $0.34048$ & $0.34674$ \\
$5/2$ & $0.807664$ & $6.75139$ &
$25.74717$ & $33.7866$ & $0.35968$ & $0.36107$ \\
\bottomrule
\end{tabular}
\end{table*}

\begin{figure*}[tp]
\centering
\includegraphics[width=0.96\textwidth]
{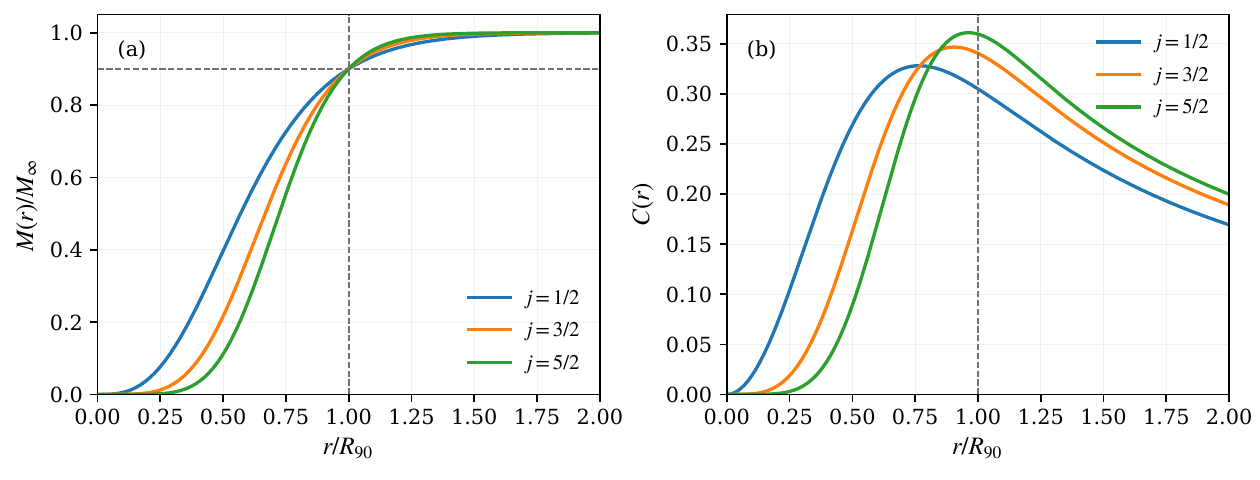}
\caption{%
Enclosed mass $M(r)/M_\infty$ (a) and compactness $C(r)$ (b) versus $r/R_{90}$ at the first local mass maxima for $\Lambda=4$. The dashed lines indicate $r/R_{90}=1$ and $M(r)/M_\infty=0.90$.
}
\label{fig:massa_compactacao_solucoes_selecionadas}
\end{figure*}


\subsection{Mass, Charge, and Compactness}
\label{subsec:massa_carga_compactacao_familias}

The outward shift of the density maximum with $j$ is also reflected in the distribution of enclosed mass, since at fixed $r/R_{90}$ in the inner region the fraction $M(r)/M_\infty$ decreases with increasing $j$, as shown in Fig.~\ref{fig:massa_compactacao_solucoes_selecionadas}(a). At the first local mass maxima for $\Lambda=4$, both the mass and the size of the objects increase with $j$, although the values in Table~\ref{tab:observaveis_solucoes_comparadas} indicate a larger relative increase in mass than in $R_{90}$, resulting in more compact objects. For the two shell solutions, especially for $j=5/2$, the maximum of $C(r)$ occurs close to $R_{90}$, as shown in Fig.~\ref{fig:massa_compactacao_solucoes_selecionadas}(b), accounting for the proximity of $C_{90}$ and $C_{\max}$. The increase in both mass and charge with $j$ is also found for the $\kappa$-Dirac stars of Ref.~\cite{SunEtAl2024KappaDirac}.

The dependence of the mass at the first local maximum on the self-interaction coupling is shown in Fig.~S3 for both positive and negative values of $\Lambda$. The mass increases with $\Lambda$ over the sampled range, while its relative variation becomes less pronounced as $j$ increases. The dependence of the maximum mass on the self-interaction coupling has also been studied for nonlinear Dirac fields~\cite{DzhunushalievFolomeev2019,ZhangHe2025}. In our model, the smaller relative mass differences at larger $j$ motivate the investigation of the relation between the matter distribution and the influence of self-interactions in Section~\ref{subsec:large-angular-momentum}.

\begin{figure*}[tp]
\centering
\includegraphics[width=0.96\textwidth]
{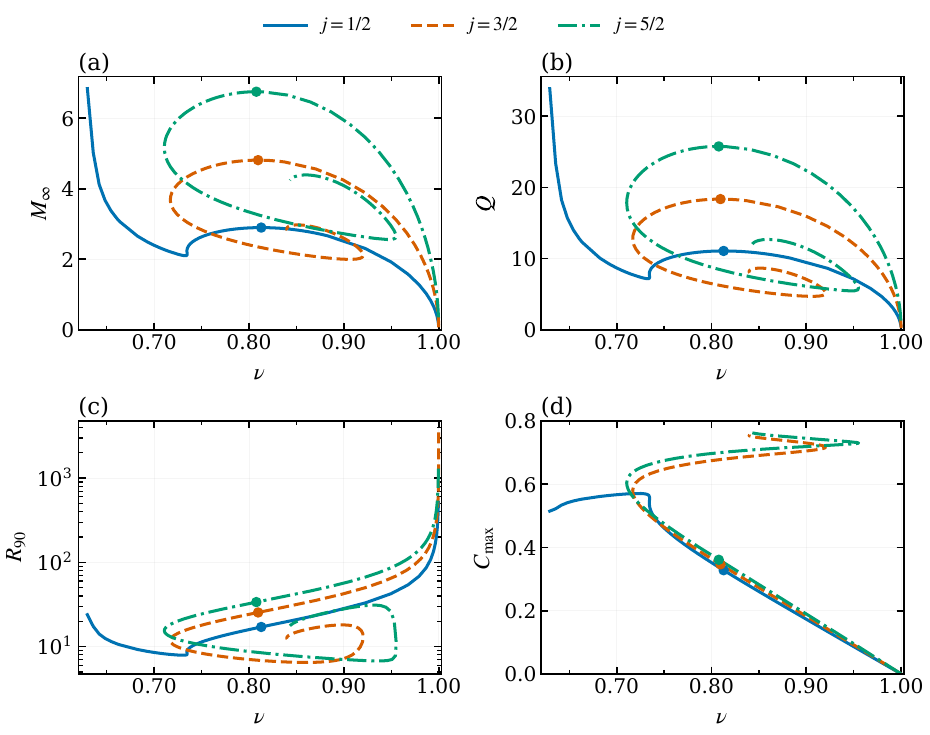}
\caption{ADM mass (a), Noether charge (b), radius $R_{90}$ (c) and maximum compactness (d) versus $\nu$ for $\Lambda=4$. Filled circles mark the first local mass maxima. The vertical axis in (c) is logarithmic. The curves follow the continuation order, so distinct equilibrium solutions may have the same frequency}
\label{fig:observaveis_globais_multicanal}
\end{figure*}

The comparison at the first local mass maxima gives only part of the variation in compactness along the families, since the largest compactness in each numerical sequence occurs at much smaller radii $R_{90}$, as shown in Fig.~\ref{fig:observaveis_globais_multicanal}. Beyond the first mass maxima, both $C_{90}$ and $C_{\max}$ initially increase despite the decrease in mass and charge, with the increase in $C_{90}$ resulting from the larger relative decrease in $R_{90}$ than in $M_\infty$. For $j=3/2$ and $5/2$, the frequency reaches a local minimum, beyond which the variation of mass and charge gives rise to spiral-like curves, as in the corresponding $\kappa$-Dirac families~\cite{SunEtAl2024KappaDirac}.

For $j=1/2$, however, the self-interaction considerably reduces the extent of the spiral-like behavior found for $\Lambda=0$, since at $\Lambda=4$ the local minimum and the subsequent local maximum of the frequency are so close that the reversal is barely distinguishable in Fig.~\ref{fig:observaveis_globais_multicanal}. Beyond the local mass minimum, the mass increases again and eventually exceeds its first local maximum in the sampled sequence, although the continuity of this sequence beyond the first fold in $F_c$ remains to be verified.

The increase in compactness is accompanied by a considerable change in the matter distribution of the two shell solutions for $\Lambda=4$, as shown in Table~\ref{tab:compact_solutions_radial}. While the shell width at half maximum is approximately half of $R_{90}$ at the first mass maxima, it decreases to less than a tenth of $R_{90}$ in the most compact solutions, with the density maximum also moving closer to the center relative to $R_{90}$. Thus, as the objects become more compact, matter is concentrated in a narrower region relative to their size, while the density at the origin still vanishes. Both shell families reach maximum compactness values above $0.75$, considerably larger than that obtained for $j=1/2$ in the main sequence. The larger compactness of the shells is also observed for $\Lambda=0$, and the differences in their matter distributions and pressures will be important in the study of circular null orbits in Section~\ref{sec:ultracompacidade}.

\begin{table}[tp]
\caption{Radius, maximum compactness, position of the density maximum and shell width for the refined solutions with the largest compactness sampled in the three main families at $\Lambda=4$. The position of the density maximum and the shell width are given relative to $R_{90}$ for the two shells.}
\label{tab:compact_solutions_radial}
\centering
\small
\setlength{\tabcolsep}{3pt}
\begin{tabular}{ccccc}
\toprule
$j$ & $R_{90}$ & $C_{\max}$ & $r_{\rho,\max}/R_{90}$ & $\Delta R_\rho/R_{90}$ \\
\midrule
$1/2$ & $7.93$ & $0.571$ & -- & -- \\
$3/2$ & $12.31$ & $0.755$ & $0.050$ & $0.059$ \\
$5/2$ & $17.66$ & $0.763$ & $0.108$ & $0.079$ \\
\bottomrule
\end{tabular}
\end{table}

\begin{figure*}[tp]
\centering
\includegraphics[width=0.96\textwidth]{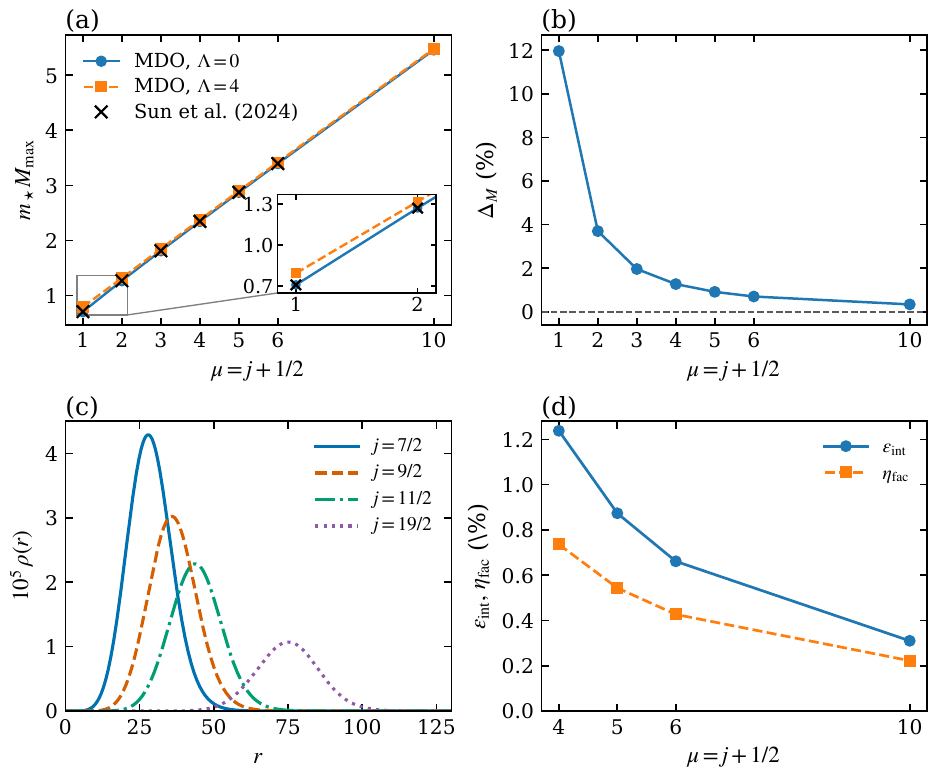}
\caption{(a) Masses $m_\star M_{\max}$ at the local maxima for $\Lambda=0$ and $4$, together with the positive-$\kappa$ Dirac-star masses of Ref.~\cite{SunEtAl2024KappaDirac}. The inset enlarges the region around $\mu=1$ and $2$. (b) Relative mass difference $\Delta_M$ between $\Lambda=4$ and $0$, expressed in percent, with the horizontal dashed line marking zero. (c) Energy density $10^5\rho(r)$ at the local mass maxima for $\Lambda=4$ and $j=7/2,9/2,11/2,19/2$. (d) Relative magnitude of the self-interaction term in $V_X$, $\varepsilon_{\mathrm{int}}$, and relative norm of the first-order radial residuals, $\eta_{\mathrm{f}}$, both in percent for the same solutions as in (c). In (a) and (b), the values at $\mu=1,2,3$ correspond to the first local mass maxima. Lines joining the numerical results in (a), (b) and (d) guide the eye}
\label{fig:large-angular-momentum}\label{fig:large-angular-matter}
\end{figure*}


\subsection{Large Angular Momentum Behavior}
\label{subsec:large-angular-momentum}

To investigate the relation between the smaller mass differences at larger $j$ and the matter distribution and geometry of the objects, we extend the comparison between $\Lambda=0$ and $\Lambda=4$ to $j=7/2$, $9/2$, $11/2$ and $19/2$, keeping $\alpha=0.075$, $\xi=1/2$ and the normalization in Eq.~\eqref{eq:normalizacao_Nj} fixed. The comparison is made at the local mass maxima and at a common normalized frequency $\nu=0.81$, following the numerical procedures described in Appendix~\ref{app:large-angular-momentum}.

Since the radial equations and the components of the energy--momentum tensor of the factorized solutions for $\Lambda=0$ coincide with those of the positive-$\kappa$ Dirac stars of Ref.~\cite{SunEtAl2024KappaDirac}, the numerical results provide an additional verification of this correspondence. In the units of that reference, our results with $G=1$ give the mass $m_\star M_\infty$, the frequency $\nu$ and the charge $\alpha Q$, whose agreement at the corresponding local mass maxima can be seen in Table~S2, with the masses also plotted in Fig.~\ref{fig:large-angular-momentum}(a), as expected from the correspondence established in Sections~\ref{subsec:fontes_gravitacionais} and \ref{subsec:massa_carga_global}.

\begin{table}[!htbp]
\caption{Masses at local maxima for $\Lambda=0$ and $4$ and their relative difference $\Delta_M=100(M_{\max}(4)-M_{\max}(0))/M_{\max}(0)$, expressed in percent. The first three rows correspond to the first local maxima of the families studied in Section~\ref{subsec:massa_carga_compactacao_familias}; the remaining rows refer to the local maxima located in the additional angular sectors.}
\label{tab:large-angular-mass}
\centering
\begin{tabular}{cccc}
\toprule
$j$ & $M_{\max}(0)$ & $M_{\max}(4)$ & $\Delta_M$ (\%) \\
\midrule
$1/2$ & $2.588589$ & $2.898244$ & $11.962$ \\
$3/2$ & $4.639013$ & $4.810637$ & $3.700$ \\
$5/2$ & $6.621590$ & $6.751394$ & $1.960$ \\
\midrule
$7/2$ & $8.568417$ & $8.677118$ & $1.269$ \\
$9/2$ & $10.492575$ & $10.588221$ & $0.912$ \\
$11/2$ & $12.400843$ & $12.487465$ & $0.699$ \\
$19/2$ & $19.937542$ & $20.004591$ & $0.336$ \\
\bottomrule
\end{tabular}
\end{table}

Fig.~\ref{fig:large-angular-momentum}(a) shows an almost linear increase in the masses at the local maxima with $\mu=j+1/2$ for both values of $\Lambda$, while Fig.~\ref{fig:large-angular-momentum}(b) and Table~\ref{tab:large-angular-mass} give the relative increase in mass due to the self-interaction, which decreases from approximately $12\%$ for $j=1/2$ to less than $1\%$ for the sampled sectors with $j\geq9/2$. A similar decrease with $j$ is found for the differences between the corresponding radii $R_{90}$ and maximum compactness values reported in Table~S3.

The shell-like distributions discussed in Section~\ref{subsec:estrutura_radial_resultados} persist at higher angular momenta, with the density maximum moving to larger radii and decreasing in value even as the mass increases, as shown in Fig.~\ref{fig:large-angular-momentum}(c). Between $j=7/2$ and $19/2$, the density maximum decreases by a factor of about four, while the shell width at half maximum occupies a progressively smaller fraction of $R_{90}$. Thus, although the objects become more massive and larger, their matter is distributed in shells with lower maximum densities and smaller relative widths.

In the radial field equations, these changes can be investigated by comparing the magnitude of the nonlinear term $\Lambda X$ in $V_X$ with the constant $\alpha$, by defining
\[
\varepsilon_{\mathrm{int}}\equiv\frac{\max_r|\Lambda X(r)|}{\alpha}.
\]
As shown in Fig.~S4, the maximum of $|\Lambda X|/\alpha$, like that of the energy density, moves to larger radii and decreases as $j$ increases. This reduction in the relative contribution of the nonlinear term to $V_X$ is accompanied by a decrease in $\eta_{\mathrm{f}}$, defined in Eq.~\eqref{eq:diagnostico_fatorizacao}, as shown in Fig.~\ref{fig:large-angular-momentum}(d).

The relation between these two quantities can be understood from Eq.~\eqref{eq:eom_residuos_fatorizacao}, in which $\Lambda XF$ and $\Lambda XG$ act as inhomogeneous sources for $\mathcal E_F$ and $\mathcal E_G$. Although both $\eta_{\mathrm{f}}$ and $\varepsilon_{\mathrm{int}}$ decrease with $j$, their ratio increases over the additional angular sectors studied here, reflecting the dependence of the residuals on the radial amplitudes and the metric functions entering these equations. The smaller departure from the first-order radial relations at larger $j$ is also consistent with the weak-field results of Section~\ref{subsec:weak_field_regime}, where $K_j$ was found to decrease with increasing angular momentum.

To compare the changes in the metric functions due to the self-interaction, the solutions at the common normalized frequency are considered with the same normalization $\Phi(\infty)=0$, and the differences are quantified by
\begin{align*}
\Delta_B&=\max_r|B_4(r)-B_0(r)|,\\
\Delta_{tt}&=\max_r|e^{2\Phi_4(r)}-e^{2\Phi_0(r)}|,
\end{align*}
where the subscripts denote the values of $\Lambda$ and the maxima are evaluated over the common numerical domain. The signed differences in Fig.~S5(c,d) show that $B_4-B_0$ changes sign across the matter distribution, and since $B_4-B_0=-2(M_4-M_0)/r$ by Eq.~\eqref{eq:def_B_M}, the mass enclosed within a given radius is smaller for $\Lambda=4$ in the inner part of the matter distribution but larger at greater radii. On the other hand, the difference $e^{2\Phi_4}-e^{2\Phi_0}$ is negative throughout the radial interval shown, so the lapse is smaller for the solution with $\Lambda=4$ at the same areal radius.

Both $\Delta_B$ and $\Delta_{tt}$ in Table~S3 decrease with increasing $j$, so that the changes in the geometry due to the self-interaction become less pronounced at larger angular momenta, as was found for the contribution of $\Lambda X$ to the radial equations and for the masses at the local maxima. A comparison of geometries at large angular momentum was also made in a different context by Andr\'easson and Blomqvist~\cite{AndreassonBlomquist2025}, who found similarities between static solutions of the Einstein--Dirac and Einstein--Vlasov systems as the number of fermions increases.


\subsection{Mass--Charge Relation}
\label{subsec:relacao_massa_carga_familias}

As in the $\kappa$-Dirac families of Ref.~\cite{SunEtAl2024KappaDirac}, the first maxima of mass and charge in Fig.~\ref{fig:observaveis_globais_multicanal} coincide, as follows from the variational relation obtained in Appendix~\ref{app:fases_variacional} under the hypotheses established there, with the model parameters held fixed,
\begin{align}
\frac{dM_\infty}{ds}
=
\omega(s)\frac{dQ}{ds},
\label{eq:relacao_diferencial_massa_carga}
\end{align}
where $s$ is a smooth parameter along the family. The numerical test of this relation described in Appendix~\ref{app:numerica} also illustrates the importance of the time component of the spin connection in the Noether charge, since, as can be seen from Table~S4, retaining only $I_\omega$ in Eq.~\eqref{eq:decomposicao_carga} considerably worsens the agreement between the variations of mass and charge in the three families, particularly for $j=1/2$.

Since $\omega>0$ for our solutions, Eq.~\eqref{eq:relacao_diferencial_massa_carga} gives
\begin{align}
\frac{dM_\infty}{ds}=0
\quad\Longleftrightarrow\quad
\frac{dQ}{ds}=0;
\label{eq:coincidencia_extremos_massa_carga}
\end{align}
moreover, differentiating Eq.~\eqref{eq:relacao_diferencial_massa_carga} once more gives $M_\infty''(s_\star)=\omega(s_\star)Q''(s_\star)$ at a stationary point $s_\star$, so that a nondegenerate maximum or minimum of the mass corresponds to an extremum of the same type for the charge, whereas away from these stationary points, wherever $dQ/ds\neq0$, the slope of the mass as a function of charge is $dM_\infty/dQ=\omega$. The mass--charge relation also determines the variation of $\mathcal B$, defined in Eq.~\eqref{eq:diagnostico_ligacao_fase}, along the families with $Q>0$, since
\begin{align}
\frac{d\mathcal B}{ds}
&=
(\omega-m_\star)
\frac{dQ}{ds}\nonumber\\
&=
m_\star(\nu-1)
\frac{dQ}{ds}.
\label{eq:mass_charge_binding_derivative}
\end{align}
Using the dependence of $Q$ on $1-\nu$ obtained in Section~\ref{subsec:weak_field_regime} and integrating the mass--charge relation from the weak-field endpoint, where both the mass and charge vanish, one obtains the result derived in Appendix~\ref{app:weak_field_numerics},
\begin{align}
\frac{\mathcal B}{m_\star Q}
&=-\frac{1-\nu}{3}+o(1-\nu),
\label{eq:weak_field_binding_ratio}
\end{align}
independently of $j$ and at fixed $\Lambda$. Consequently, in the weak-field regime the mass of the object is smaller than $m_\star Q$, and as the charge increases from zero, $\mathcal B$ decreases until the first maximum of charge, since $\nu-1<0$ in Eq.~\eqref{eq:mass_charge_binding_derivative}. The first maxima of mass and charge thus correspond to a local minimum of $\mathcal B$, as also observed for the binding energy of $\ell$-boson stars~\cite{Alcubierre2019}, and the values in Table~\ref{tab:diagnostico_ligacao_fase} indicate that this minimum becomes more negative as $j$ increases, a behavior also found for the $\kappa$-Dirac stars~\cite{SunEtAl2024KappaDirac}.

\begin{table}[t]
\centering
\caption{Values of $\mathcal B$ at the first local mass maxima and normalized frequencies at which $\mathcal B$ first changes sign after these maxima for $\Lambda=4$.}
\label{tab:diagnostico_ligacao_fase}
\begin{tabular}{ccc}
\toprule
$j$ & $\mathcal B$ at mass maximum & $\nu$ at $\mathcal B=0$ \\
\midrule
$1/2$ & $-0.134$ & $0.740$ \\
$3/2$ & $-0.214$ & $0.726$ \\
$5/2$ & $-0.300$ & $0.721$ \\
\bottomrule
\end{tabular}
\end{table}

Beyond the first mass maximum, $\mathcal B$ increases and changes sign, with the corresponding frequencies listed in Table~\ref{tab:diagnostico_ligacao_fase} decreasing as $j$ increases, while further extrema of mass and charge are accompanied by changes in the monotonicity of $\mathcal B$, as follows from Eq.~\eqref{eq:mass_charge_binding_derivative}. For $j=1/2$, a second sign change occurs in the numerical sequence of Section~\ref{subsec:massa_carga_compactacao_familias}, after which $\mathcal B$ is again negative. All the ultracompact solutions obtained for $j=3/2$ and $5/2$ in the main families have $\mathcal B>0$, which is also found for some of the solutions without light rings. In order to relate the extrema of the mass and charge or the sign of $\mathcal B$ to the dynamical stability of our solutions, a study of their perturbations is necessary~\cite{SchiffrinWald2014,DakaPhanKain2019}.
\newline


\subsection{Regularity and Energy Conditions of the Equilibrium Solutions}
\label{regu}

From the weak-field regime to the most relativistic solutions of the equilibrium families for $j=1/2$, $3/2$ and $5/2$ with $\Lambda=4$, the conditions established in Section~\ref{subsec:admissibilidade_global} on the metric and nonminimal coupling are satisfied, with both $B$ and $\mathcal F$ positive and all four curvature invariants finite on the numerical domains. The smallest values of $B$ and $\mathcal F$ in Table~\ref{tab:regularity_main_families} show that the largest compactness is found for $j=5/2$, while the smallest value of $\mathcal F$ occurs for $j=3/2$, reflecting the different dependence of $B$ on the enclosed mass and of $\mathcal F$ on the local bilinear $X=2(F^2-G^2)$ in Eqs.~\eqref{eq:def_B_M} and \eqref{eq:Fgrav}, respectively.

The central value $\mathcal F_c\equiv\mathcal F(0)$ is unity for $j>1/2$, since both radial amplitudes vanish at the origin, whereas for $j=1/2$ it decreases with increasing $F_c$, with the condition $\mathcal F_c>0$ restricting the central amplitude to $F_c<1/\sqrt{\kappa}$. Since the central density and pressure in Eq.~\eqref{eq:central_sources_j05} contain no denominator proportional to $\mathcal F_c$, the central Kretschmann scalar in Eq.~\eqref{eq:kretschmann_central_sources} can remain finite as $F_c$ approaches $1/\sqrt{\kappa}$, provided that $\bar\omega_c$ and $G_1$ remain finite, a possibility that motivates the extension of the $j=1/2$ family beyond $\mathcal F_c=0$ in Section~\ref{sec:ultracompacidade}.

Although the four curvature invariants vanish at the center of the shell solutions, as established in Section~\ref{subsec:admissibilidade_global}, the largest value of the Kretschmann scalar for $j=3/2$ is more than an order of magnitude larger than those for $j=1/2$ and $5/2$, even though the largest compactness is reached for $j=5/2$. As indicated by the shell widths in Table~\ref{tab:compact_solutions_radial}, in the more compact shell solutions with $j=3/2$ the high-density region occupies a particularly small fraction of $R_{90}$, suggesting that the concentration of matter may contribute to the large curvatures found in this family.

\begin{table}[!t]
\caption{Smallest values of $B$ and $\mathcal F$ and largest values of the Kretschmann scalar $K$ in the three main families for $\Lambda=4$. The extrema of the different quantities are taken independently over the solutions of each family and their numerical radial domains.}
\label{tab:regularity_main_families}
\centering
\small
\begin{tabular}{cccc}
\toprule
$j$ & $\min B$ & $\min\mathcal F$ & $\max K$ \\
\midrule
$1/2$ & $0.42929$ & $0.21805$ & $0.369$ \\
$3/2$ & $0.24468$ & $0.21069$ & $18.66$ \\
$5/2$ & $0.23744$ & $0.84638$ & $0.547$ \\
\bottomrule
\end{tabular}
\end{table}

With regard to the energy conditions in Eqs.~\eqref{eq:nec}--\eqref{eq:dec}, the shell solutions satisfy all the inequalities, whereas violations occur in the more relativistic part of the $j=1/2$ sequence. The radial DEC is the first inequality to be violated, followed by the tangential NEC and DEC when the tangential pressure becomes more negative than $-\rho$, thereby also violating the WEC and SEC even though both $\rho$ and the sum $\rho+P_r+2P_\perp$ remain nonnegative. The numerical determination of these thresholds is described in Appendix~\ref{app:numerica}. At the last point of this sequence, $\eta_{\mathrm{f}}$ reaches a particularly large value, indicating a substantial departure from the first-order radial equations~\eqref{eq:app-fatorizacao-primeira-ordem}, even though $C_{\max}$ is below the largest value reached in the $j=1/2$ family.

Although some of the local energy conditions are violated for $j=1/2$, the stationary matter Hamiltonian derived in Appendix~\ref{app:alcance-fechamento-nao-linear}, $\mathcal H=\omega Q-\Lambda\mathcal I_4/2$, remains positive for these solutions, since all the equilibrium solutions examined at $\Lambda=4$ satisfy the sufficient condition in Eq.~\eqref{eq:app-condicao-positividade-nao-linear}, with the numerical lower bound given in Eq.~\eqref{eq:app-verificacao-energia-nao-linear}.




\section{Ultracompactness and Light Rings}
\label{sec:ultracompacidade}

\subsection{Conditions and Thresholds for Light-Ring Formation}
\label{subsec:criterio_optico}\label{subsec:limiar_degenerado}

The differences in the distribution of matter and in the compactness reached along the equilibrium families raise the question of whether these objects can become ultracompact and how the formation of circular null orbits depends on the self-interaction. Since, as in the case of boson stars, there is no stellar surface at a finite radius, we characterize the horizonless solutions as ultracompact when they admit circular null orbits~\cite{CunhaBertiHerdeiro2017}. To establish the conditions under which such orbits can exist, consider null geodesics in the equatorial plane, with conserved energy $E=e^{2\Phi}\dot t$ and angular momentum $L=r^2\dot\phi$, where the dots denote derivatives with respect to the affine parameter, so that the radial equation takes the form
\begin{equation}
\dot r^{\,2}=B(r)e^{-2\Phi(r)}
\left[E^2-L^2U(r)\right],
\label{eq:lr-equacao-radial}
\end{equation}
where
\begin{equation}
U(r)=\frac{e^{2\Phi(r)}}{r^2}
\label{Unull}
\end{equation}
is the optical potential, with the circumferential radius in the optical geometry given by $re^{-\Phi}=U^{-1/2}$. Since $B(r)>0$ in the static region, the conditions for a circular null orbit with $L\neq0$ are
\begin{equation}
E^2=L^2U(r_{\mathrm{LR}}),
\qquad U'(r_{\mathrm{LR}})=0,
\label{eq:lr-orbita}
\end{equation}
and the second condition, together with Eq.~\eqref{Unull}, reduces the determination of the orbital radii to finding the positive roots of the function
\begin{equation}
\mathcal Z(r)\equiv r\Phi'(r)-1.
\label{eq:lr-diagnostico}
\end{equation}
An important aspect of this condition is that it can be expressed directly in terms of the compactness and the radial pressure by substituting Einstein's equation~\eqref{eq:einstein_Phi} for $\Phi'(r)$ and using the definition of $C(r)$ in Eq.~\eqref{eq:compactacao_local}, giving
\begin{equation}
1=\frac32 C(r_{\mathrm{LR}})
+4\pi r_{\mathrm{LR}}^2P_r(r_{\mathrm{LR}}).
\label{relcp}
\end{equation}
In Schwarzschild spacetime, the vanishing of the radial pressure gives $C(r_{\mathrm{LR}})=2/3$ and hence $r_{\mathrm{LR}}=3M_\infty$, whereas in the presence of matter the compactness at the orbit can be smaller or larger than $2/3$, depending on whether the radial pressure is positive or negative. Thus, in addition to the differences in compactness between the equilibrium families, the radial behavior of the pressure discussed in Section~\ref{subsec:pressoes_anisotropia} must also be taken into account when examining the formation of light rings.

To understand how these orbits appear along the equilibrium families, it is also necessary to examine their radial stability, which follows from the second derivative of the optical potential at $r_{\mathrm{LR}}$,
\begin{align}
U''(r_{\mathrm{LR}})=
\frac{2e^{2\Phi(r_{\mathrm{LR}})}}{r_{\mathrm{LR}}^4}
S(r_{\mathrm{LR}}),\nonumber\\
S(r)\equiv1+r^2\Phi''(r),
\label{eq:lr-estabilidade}
\end{align}
where a positive (negative) value of $S(r_{\mathrm{LR}})$ corresponds to a minimum (maximum) of the potential and hence to a radially stable (unstable) circular null orbit, or equivalently to a maximum (minimum) of $re^{-\Phi}$ in the optical geometry. At a circular null orbit, the condition $r_{\mathrm{LR}}\Phi'(r_{\mathrm{LR}})=1$ allows us to relate the stability of the orbit to the radial variation of $\mathcal Z$ through
\begin{equation}
S(r_{\mathrm{LR}})=
r_{\mathrm{LR}}\mathcal Z'(r_{\mathrm{LR}}).
\label{eq:lr-estabilidade-derivada}
\end{equation}
Since the behavior of the metric functions established in Sections~\ref{subsec:regularidade_central} and \ref{subsec:localizacao_assintotica} gives $r\Phi'(r)\to0$ both at the origin and at infinity, the function $\mathcal Z$ is negative at both ends of the radial domain, and the existence of its roots can therefore be investigated by introducing
\begin{equation}
\Xi\equiv\max_{r>0}\left[r\Phi'(r)\right].
\label{eq:lr-Xi}
\end{equation}
For $\Xi<1$, the function $\mathcal Z$ remains negative throughout the radial domain, whereas for $\Xi>1$ it has at least two positive roots, with the intermediate case $\Xi=1$ corresponding to a degenerate circular null orbit at a maximum of $r\Phi'(r)$. In the weak-field regime, the radial dependence of $\Phi$ obtained in Eq.~\eqref{eq:weak_field_gravitational_potential}, together with the definition of compactness in Eq.~\eqref{eq:compactacao_local}, gives
\begin{align}
r\Phi'(r)
&=
\delta\frac{m(x)}{x}
+\mathcal O(\delta^2)
\nonumber\\
&=
\frac{C(r)}{2}
+\mathcal O(\delta^2),
\label{eq:weak_field_optical_relation}
\end{align}
so that $\Xi$ tends to zero together with $C_{\max}$ as $\nu\to1^-$, and none of the equilibrium families admits circular null orbits sufficiently close to the weak-field limit. The formation of these orbits can thus be investigated by following the variation of $\Xi$ as the solutions become more relativistic.

Beyond the first mass maxima, Fig.~\ref{fig:observaveis_globais_multicanal} shows a much more pronounced increase in compactness for the shell solutions with $j=3/2$ and $5/2$. The corresponding numerical sequences reach values of $\Xi$ larger than unity, both for $\Lambda=0$ and $\Lambda=4$, whereas the results in Table~\ref{tab:panorama_optico_canais} indicate that for $j=1/2$ the main sequence with $\Lambda=4$ ends before this condition is reached. In order to investigate whether circular null orbits can also appear for $j=1/2$ and how their formation depends on the self-interaction, it is necessary to extend the numerical continuation beyond the range considered in Section~\ref{regu}.

\begin{table}[!ht]
\centering
\setlength{\tabcolsep}{3pt}
\caption{Largest values of $\Xi$ and $C_{\max}$, maximized separately along the numerical sequences of the three main families with $\Lambda=4$, together with the occurrence of circular null orbits. For $j=3/2$ and $5/2$, a degenerate orbit and pairs of simple roots are found along the sequences.}
\label{tab:panorama_optico_canais}
\begin{tabular}{cccc}
\hline
$j$ & $\max\Xi$ & $\max C_{\max}$ &
Light rings \\
\hline
$1/2$ & $0.737822$ & $0.570711$ & None \\
$3/2$ & $1.545892$ & $0.755320$ & $2$ \\
$5/2$ & $1.634238$ & $0.762557$ & $2$ \\
\hline
\end{tabular}
\end{table}

\begin{figure*}[htbp]
\centering
\includegraphics[width=0.96\textwidth]{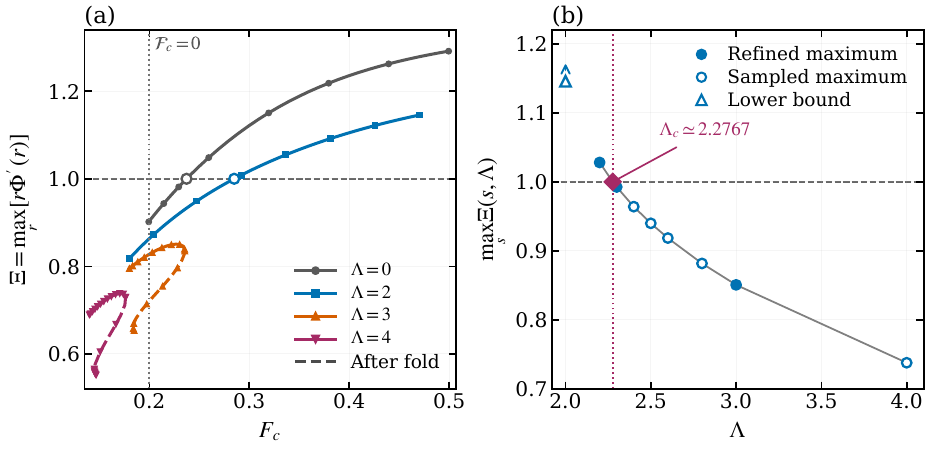}
\caption{(a) Maximum of $r\Phi'(r)$ versus $F_c$ for $j=1/2$ and $\Lambda=0,2,3,4$. The symbols distinguish the values of $\Lambda$, and dashed curves correspond to solutions beyond the folds in $F_c$; open circles mark the optical thresholds for $\Lambda=0$ and $2$. The vertical dotted line marks $\mathcal F_c=0$. (b) Maximum of $\Xi$ along the continued segments versus $\Lambda$. Filled and open circles denote refined and sampled maxima, respectively; the triangle denotes a lower bound, and the diamond marks the threshold at $\Lambda_c\simeq2.2767$. The horizontal dashed lines in (a) and (b) mark $\Xi=1$}
\label{fig:j05_light_ring_threshold}
\end{figure*}

As discussed in Section~\ref{regu}, the vanishing of $\mathcal F_c$ at $F_c=1/\sqrt{\kappa}$ does not necessarily imply a divergence of the curvature invariants, and since the reduced radial equations contain no division by $\mathcal F$, the numerical continuation can be extended through this value of the central amplitude. For $\Lambda=0$ and $2$, the resulting geometries reach $\Xi=1$ at $F_c\simeq0.23718$ and $0.28490$, respectively, while the maximum value of $\Xi$ for $\Lambda=3$ before the fold in $F_c$ is about $0.85$, and neither of the curves for $\Lambda=3$ and $4$ shown in Fig.~\ref{fig:j05_light_ring_threshold}(a) reaches unity, even when the continuation is extended through the folds. These results suggest that there is a limiting value of the self-interaction coupling above which the formation of light rings is suppressed along the extended families.

To locate this limiting coupling, consider the maximum of $\Xi$ along the continued segments, with $s$ parametrizing the continuation, whose dependence on $\Lambda$ is shown in Fig.~\ref{fig:j05_light_ring_threshold}(b). This maximum decreases with increasing $\Lambda$ in the investigated region, and the numerical analysis in Appendix~\ref{app:light-ring-numerical-data} gives $\Lambda_c\simeq2.2767$ as the coupling at which it reaches unity, with the corresponding degenerate orbit occurring at $F_c\simeq0.3262$. Thus, in the vicinity of $\Lambda_c$, pairs of light rings are found for smaller values of the coupling, whereas for larger values the maximum of $\Xi$ remains below unity. Note, however, that for all the light-ring solutions obtained for $j=1/2$, the central amplitude exceeds $1/\sqrt{\kappa}$, with $\mathcal F_c\simeq-1.67$ at $\Lambda_c$, and hence the coefficient $\mathcal F/(2\kappa)$ of $R$ in the action changes sign between the central and asymptotic regions. The analysis here concerns the geometries obtained from the reduced field equations, leaving the question of the physical admissibility of these extended solutions, including the behavior of metric perturbations, for further investigation.

To understand the suppression of light rings with increasing $\Lambda$, let us return to Eq.~\eqref{relcp} and examine how the self-interaction contributes to the density and radial pressure in Eqs.~\eqref{eq:rho_reduzida_nl} and \eqref{eq:Pr_reduzida_nl}. For positive $\Lambda$, the quartic term $-\Lambda X^2/2$ reduces both the enclosed mass and the radial pressure, while additional negative contributions arise from the amplitudes $(F_-,G_-)$ defined in Eq.~\eqref{eq:amplitudes_auxiliares_radiais}. At $\Lambda=\Lambda_c$, the quartic contribution is larger in magnitude than that of the negative-sign sector, whereas the opposite is found for the solutions with $\Lambda=3$ and $4$ in Table~S5, indicating that the relative importance of these two contributions changes along the extended families.

For the shell solutions, on the other hand, the formation of light rings takes place within the main families, allowing us to investigate how the degenerate orbit appears as the matter becomes concentrated in a narrower region relative to $R_{90}$. Near the optical thresholds, $F_p$ can be used as a local parameter along these families, so that the amplitude $F_{p,c}$ at which $\Xi$ reaches unity can be determined from the zero of the function
\begin{equation}
g(F_p)\equiv\max_{r>0}\mathcal Z(r;F_p)
=\Xi(F_p)-1,
\label{eq:lr-onset-g}
\end{equation}
and since the maximum of $\mathcal Z$ vanishes at $F_p=F_{p,c}$, the radius $r_c$ of the degenerate orbit satisfies
\begin{equation}
\mathcal Z(r_c)=0,
\qquad
\mathcal Z'(r_c)=0,
\label{LLlinha}
\end{equation}
so that $r_c$ is a double root of $\mathcal Z$ if $\mathcal Z''(r_c)<0$, while Eq.~\eqref{eq:lr-estabilidade-derivada} gives $S(r_c)=0$. For $\Lambda=4$, the degenerate orbits in both shell families appear after the first mass maximum and the first frequency minimum, at remarkably similar values of the maximum compactness, $C_{\max}\simeq0.654$ and $0.657$ for $j=3/2$ and $5/2$, respectively. Comparison with the thresholds for $\Lambda=0$ given in Appendix~\ref{app:light-ring-numerical-data} shows that the self-interaction increases the threshold amplitudes $F_{p,c}$ while slightly reducing the maximum compactness at which the orbits appear.

The fact that both objects reach the optical threshold at maximum compactness values below $2/3$ can be understood from the position of the degenerate orbit relative to the matter distribution discussed in Section~\ref{subsec:estrutura_radial_resultados}. In both families, the orbit lies beyond the outer radius of the shell at half maximum, where the density is about a quarter of its maximum value but the radial pressure is still positive, and its contribution to Eq.~\eqref{relcp} allows the light-ring condition to be satisfied at a local compactness smaller than $2/3$, even though the maximum compactness of the object is also below this value. As the objects become more compact, the degenerate orbit determined by Eq.~\eqref{LLlinha} gives rise to two circular null orbits, allowing us to investigate how their properties change with the redistribution of matter along the equilibrium families.


\subsection{Evolution of the Light--Ring Pair}
\label{subsec:light-ring-pair-evolution}

Beyond the optical thresholds of the $j=3/2$ and $5/2$ families, the radii of the inner and outer circular null orbits are denoted by $r_-$ and $r_+$, respectively, with $r_-<r_+$, $S(r_-)>0$ and $S(r_+)<0$. Near the threshold, the conditions in Eq.~\eqref{LLlinha} allow us to expand $\mathcal Z$ in $r-r_c$ and $F_p-F_{p,c}$, and with the positive coefficients $\gamma$ and $\beta$ defined in Appendix~\ref{app:light-ring-numerical-data}, the radial separation between the two orbits is given by
\begin{align}
\Delta r
&\equiv
r_+-r_-\nonumber\\
&=
2\sqrt{
\frac{2\gamma}{\beta}
(F_p-F_{p,c})
}
+O(F_p-F_{p,c}),
\label{eq:lr-pair-sqrt-separation}
\end{align}
with $\gamma=g'(F_{p,c})$ at the threshold. The square-root dependence on $F_p-F_{p,c}$ follows from the balance between the term linear in $F_p-F_{p,c}$ and the term quadratic in $r-r_c$ in the expansion of $\mathcal Z$ given by Eq.~\eqref{eq:lr-pair-taylor}, and the numerical results in Appendix~\ref{app:light-ring-numerical-data} reproduce this dependence for both families.

Although the radial separation between the orbits increases as we move away from the threshold, it remains to examine how their other properties change. In particular, Eq.~\eqref{eq:lr-orbita} gives the impact parameters and orbital frequencies of the two circular null orbits, with the time coordinate normalized at infinity,
\begin{align}
b_\pm
&\equiv
\frac{|L|}{E}
=
r_\pm e^{-\Phi(r_\pm)},
\\
\Omega_\pm
&\equiv
\left|\frac{d\phi}{dt}\right|
=
\frac{e^{\Phi(r_\pm)}}{r_\pm},
\qquad
b_\pm\Omega_\pm=1.
\label{eq:lr-pair-impact-frequency}
\end{align}
Near the threshold, the impact parameters remain very close to each other despite the separation of the orbital radii, since the radial derivative of the optical radius, $(re^{-\Phi})'=-e^{-\Phi}\mathcal Z$, vanishes at both orbits and is small between them. For the pairs considered here, $\mathcal Z>0$ between the orbits, so that the optical radius decreases from the inner to the outer orbit, giving $b_->b_+$ and consequently $\Omega_-<\Omega_+$.

\begin{figure*}[!t]
\centering
\includegraphics[width=0.96\textwidth]
{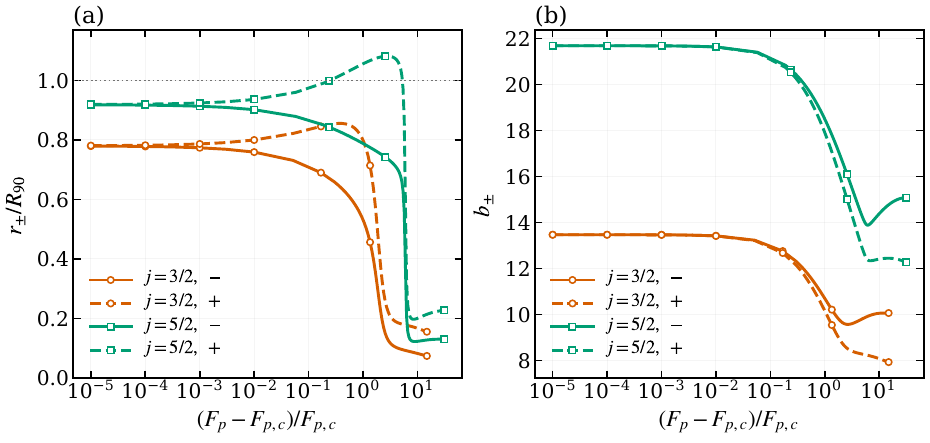}
\caption{Light-ring radii normalized by $R_{90}$ (a) and impact parameters (b) for $j=3/2$ and $5/2$ with $\Lambda=4$, plotted against $(F_p-F_{p,c})/F_{p,c}$ on a logarithmic horizontal scale. Solid and dashed curves denote the inner radially stable ($-$) and outer radially unstable ($+$) orbits, respectively. Circles and squares distinguish $j=3/2$ and $5/2$. The horizontal dotted line in (a) marks $r_\pm/R_{90}=1$}
\label{fig:lr_pair_en}
\end{figure*}

Fig.~\ref{fig:lr_pair_en}(a) shows that as we move away from the threshold, the radius of the inner orbit decreases considerably relative to $R_{90}$, while the ratio $r_+/R_{90}$ initially increases, exceeding unity for $j=5/2$. Further along the two families, the outer orbit also moves to smaller values of $r/R_{90}$, so that by the end of the sequences both orbits lie well inside the region containing $90\%$ of the total mass. This change in the position of the orbits relative to the matter distribution is accompanied by a considerable decrease in the relative shell width, defined in Section~\ref{subsec:estrutura_radial_resultados} and reported in Table~\ref{tab:compact_solutions_radial}.

Since the impact parameters depend on both the areal radius and the metric function $\Phi$ at the orbit, their behavior differs from that of the normalized orbital radii, as can be seen by comparing figures (a) and (b) of Fig.~\ref{fig:lr_pair_en}. Although both impact parameters initially decrease as we move away from the threshold, $b_-$ reaches a minimum and then increases again, with this minimum also corresponding to a maximum of $\Omega_-$ by Eq.~\eqref{eq:lr-pair-impact-frequency}, while the difference between the two impact parameters increases along both sequences.

In Section~\ref{subsec:criterio_optico}, the formation of light rings at maximum compactness values below $2/3$ was related to the positive radial pressure at the degenerate orbit. As the two orbits separate, however, the pressure at their respective radii changes, and at the last solutions of both sequences it remains positive at the inner orbit but becomes negative at the outer one. The local compactness at the outer orbit is then approximately $0.682$ and $0.678$ for $j=3/2$ and $5/2$, respectively, exceeding $2/3$ as a consequence of the negative contribution of the pressure to Eq.~\eqref{relcp}, whereas the positive pressure at the inner orbit allows a smaller compactness. The results for $\Lambda=0$ reported in Section~S6.10 also exhibit negative radial pressure at the outer orbit.

Besides the changes in the position and orbital frequency of the outer light ring, it is also interesting to examine how its radial instability changes along the families. Expressing Eq.~\eqref{eq:lr-equacao-radial} in terms of the coordinate time and expanding around the outer circular null orbit, we obtain the Lyapunov exponent governing the growth of small radial perturbations~\cite{Cardoso2009},
\begin{equation}
\varsigma
=
\Omega_+
\sqrt{-B(r_+)S(r_+)}.
\label{eq:lr-lyapunov-exponent}
\end{equation}
Since $S(r_c)=0$ at the degenerate orbit determined by Eq.~\eqref{LLlinha}, the Lyapunov exponent vanishes at the light-ring formation threshold, and the numerical results in Section~S6.11 show that the ratio $\varsigma/\Omega_+$ initially increases from zero along both families before becoming nonmonotonic. To compare the growth of radial perturbations with that at the Schwarzschild photon sphere, consider the orbital period $T_+=2\pi/\Omega_+$, in terms of which the ratio between the instability timescale and the orbital period is $1/(\varsigma T_+)\simeq0.25$ and $0.20$ at the last solutions of the $j=3/2$ and $5/2$ sequences with $\Lambda=4$, respectively. For the Schwarzschild photon sphere, $B=1/3$ and $S(r_{\mathrm{LR}})=-3$, so that the corresponding ratio is $1/(2\pi)\simeq0.16$, showing that small radial perturbations of the outer MDO orbits at the last solutions grow more slowly per orbital period than those of the Schwarzschild photon sphere.

While the radial instability of the outer orbit is associated with a maximum of the optical potential, its minimum at the inner orbit allows photons to remain trapped in a finite radial interval. In fact, since the potential in Eq.~\eqref{Unull} diverges as $e^{2\Phi_c}/r^2$ at the regular center and tends to zero at infinity, the presence of the two light rings gives rise to a potential well in which photons with $L\neq0$ and $U(r_-)<E^2/L^2<U(r_+)$ in the inner allowed region are trapped between two radial turning points. This property of the optical geometry was also examined for the Einstein--Dirac solitons in Ref.~\cite{LeithEtAl2020}, where maxima of $rn_f(r)$, with $n_f$ the fermion number density, occur near stable circular null orbits at large central redshift.




\section{Conclusions}
\label{sec:conclusoes}

In this work we have studied self-gravitating objects supported by mass-dimension-one spinor fields with scalar self-interactions in static and spherically symmetric geometries, examining how their equilibrium configurations depend on the angular momentum and the self-interaction coupling. For $\xi=1/2$ and $\Lambda=0$, the first-order factorized sector recovers the radial equations, energy--momentum tensor and integrated charge of the corresponding $\kappa$-Dirac stars. Although the quartic term in the potential generally prevents this factorization, the first-order radial relations are recovered at leading order in the weak-field limit, where the system reduces to a Schr\"odinger--Poisson system. The resulting scaling laws, $M_\infty,Q\propto(1-\nu)^{1/2}$, $R_{90}\propto(1-\nu)^{-1/2}$ and $C_{\max}\propto1-\nu$, are independent of $j$, while the departure from the first-order radial relations vanishes as $(1-\nu)^{3/2}$.

The dependence on the angular momentum becomes more pronounced in the relativistic regime, where the distribution of matter changes from centrally peaked configurations for $j=1/2$ to shells for $j=3/2$ and $5/2$, with the relative shell widths decreasing towards the more compact solutions. As $j$ increases, the displacement of the matter distribution towards larger radii and the reduction in its maximum density are accompanied by a decrease in the influence of the self-interaction on the equilibrium configurations. Despite the departure from the first-order radial relations, the variational relation $\mathrm{d}M_\infty=\omega\,\mathrm{d}Q$ accounts for the coincidence of the mass and charge extrema and, together with the weak-field scaling of $Q$, gives the binding relation $\mathcal B/(m_\star Q)\simeq-(1-\nu)/3$.

The shell configurations also reach compactness values that allow the formation of pairs of circular null orbits, whose radial separation near the threshold grows as the square root of $F_p-F_{p,c}$. Of particular interest is the contribution of the radial pressure to the formation of these orbits, since the positive pressure at the degenerate orbit allows light rings to appear even when $C_{\max}<2/3$. For $j=1/2$, light rings are also found along the extended families, although their formation is suppressed by increasing the self-interaction coupling, with a limiting value of $\Lambda_c\simeq2.2767$ along the investigated continuations. Since these light-ring solutions for $j=1/2$ exhibit a change of sign of $\mathcal F$, their physical admissibility requires further investigation.

The recovery of several properties of Dirac stars in the second-order model, together with their modification by the scalar self-interaction, provides a basis for investigating the extent to which MDO and Dirac configurations remain physically equivalent. Two complementary investigations are already at an advanced stage: the development of a curved-spacetime formulation incorporating the spinorial dual adopted here, and a systematic analysis of the conditions under which the equilibrium properties of MDO and Dirac objects begin to differ. The dynamical stability of the equilibrium families is also under investigation.

\bmhead{Acknowledgments}

The authors thank the São Paulo State University (UNESP), the Federal Institute of Paraná (IFPR), and the Federal Institute of Southern Minas Gerais (IFSULDEMINAS) for their institutional support. 

\bmhead{Funding}
The authors received no specific funding for this research.

\bmhead{Data Availability Statement}
The numerical data generated during this study are
available from the corresponding author upon reasonable request.

\bmhead{Code Availability Statement}
The numerical codes used in this study are available
from the corresponding author upon reasonable request.

\begin{appendices}
\renewcommand{\theHequation}{appendix.\thesection.\arabic{equation}}
\renewcommand{\theHtable}{appendix.\thesection.\arabic{table}}
\renewcommand{\theHfigure}{appendix.\thesection.\arabic{figure}}




\section{Angular Basis and Radial Factorization}
\label{app:angular}

\subsection{Spinor Harmonics and Angular Identities}

With our phase conventions, the two-component spinor harmonics satisfying $\mathcal K_D\Omega_{\kappa_D,m}=\kappa_D\Omega_{\kappa_D,m}$, where $\mathcal K_D=-(\bm\sigma\cdot\bm L+I_2)$, are
\begin{align}
\Omega_{-\mu,m}&=
\begin{pmatrix}
\sqrt{\dfrac{j+m}{2j}}\,Y_{j-1/2,m-1/2}\\[2pt]
\sqrt{\dfrac{j-m}{2j}}\,Y_{j-1/2,m+1/2}
\end{pmatrix},
\label{eq:app-omega-minus}\\[4pt]
\Omega_{+\mu,m}&=
\begin{pmatrix}
-\sqrt{\dfrac{j-m+1}{2j+2}}\,Y_{j+1/2,m-1/2}\\[2pt]
\sqrt{\dfrac{j+m+1}{2j+2}}\,Y_{j+1/2,m+1/2}
\end{pmatrix}.
\label{eq:app-omega-plus}
\end{align}
Using $Y_{\ell m_\ell}^{*}=(-1)^{m_\ell}Y_{\ell,-m_\ell}$ in Eqs.~\eqref{eq:app-omega-minus} and \eqref{eq:app-omega-plus}, one obtains the phase relation in Section~\ref{subsec:ansatz_esferico}. For orthonormal spherical harmonics $Y_{\ell m_\ell}$, the spinor harmonics satisfy $\int_{S^2}\!d\Omega\,\Omega_{\kappa_D,m}^{\dagger}\Omega_{\kappa_D',m'}=\delta_{\kappa_D\kappa_D'}\delta_{mm'}$, while Eqs.~\eqref{eq:identidades_adicao} and \eqref{eq:sigma_r_omega} give
\begin{align}
\sum_{m=-j}^{j}\Omega_{-\mu,m}\Omega_{+\mu,m}^{\dagger}
&=-\frac{2j+1}{8\pi}\,\bm\sigma\cdot\hat{\bm r},
\nonumber\\
\sum_{m=-j}^{j}\Omega_{-\mu,m}^{\dagger}\Omega_{+\mu,m}
&=0,
\nonumber\\
\sum_{m=-j}^{j}\Omega_{-\mu,m}^{\dagger}
(\bm\sigma\cdot\hat{\bm r})\Omega_{+\mu,m}
&=-\frac{2j+1}{4\pi}.
\label{eq:app-mixed-addition}
\end{align}
The last of these pointwise identities gives the angular factor in the terms proportional to $\mathcal A$ in the energy density, tangential pressure and Noether current.

\subsection{Spinor Bases and Reference Frames}

Using $\mathcal V^\epsilon_{\kappa_Dm}=\mathsf C(\mathcal U^\epsilon_{\kappa_Dm})^*$, with $\mathsf C$ real and $\mathsf C^T\mathsf C=I_4$, one obtains $(\mathcal V^\epsilon_{\kappa_Dm})^T\mathsf C=(\mathcal U^\epsilon_{\kappa_Dm})^\dagger$, which gives Eq.~\eqref{eq:pareamento_angular}. For the signature $(-+++)$, our Weyl matrices are
\begin{align*}
\gamma^{\hat 0}&=i\begin{pmatrix}0&I_2\\ I_2&0\end{pmatrix},\\
\gamma^{\hat k}&=i\begin{pmatrix}0&\sigma_k\\ -\sigma_k&0\end{pmatrix},
\qquad k=1,2,3.
\end{align*}
Let us denote by $\mathrm{cart}$ and $\mathrm{sph}$ the quantities expressed in the Cartesian spinor frame and in the spherical orthonormal frame, respectively. The transformation between these frames, with spatial ordering $(r,\theta,\varphi)$ in the latter, is given by
\begin{align}
S(\theta,\varphi)&=\operatorname{diag}(U,U),\nonumber\\
U&=e^{-i\varphi\sigma_3/2}e^{-i\theta\sigma_2/2}\mathsf Q,\nonumber\\
\mathsf Q&=\frac12(I_2+i\sigma_1+i\sigma_2+i\sigma_3).
\end{align}
The choice of $\mathsf Q$ ensures that $U^\dagger(\bm\sigma\cdot\hat{\bm r})U=\sigma_1$, $U^\dagger(\bm\sigma\cdot\hat{\bm\theta})U=\sigma_2$ and $U^\dagger(\bm\sigma\cdot\hat{\bm\varphi})U=\sigma_3$, and with $\Psi_{\mathrm{sph}}=S^{-1}\Psi_{\mathrm{cart}}$, the spin connections are related by
\begin{equation}
\Gamma_\mu^{\mathrm{sph}}
=S^{-1}\Gamma_\mu^{\mathrm{cart}}S+S^{-1}\partial_\mu S,
\label{eq:app-transformacao-conexao}
\end{equation}
so that $\nabla_\mu^{\mathrm{sph}}\Psi_{\mathrm{sph}}=S^{-1}\nabla_\mu^{\mathrm{cart}}\Psi_{\mathrm{cart}}$.


\subsection{Factorization of the Radial Equations}
\label{app:fatorizacao-radial}

Substituting $\widehat F=aF$ and $\widehat G=bG$, with real constants $a,b$, into Eqs.~\eqref{eq:radial_Fhat} and \eqref{eq:radial_Ghat} and using Eqs.~\eqref{eq:radial_F} and \eqref{eq:radial_G}, we obtain
\begin{equation}
(a+b)\mathcal C_gG=0,\qquad
(a+b)\mathcal C_gF=0.
\label{eq:app-condicao-sinais}
\end{equation}
Since the same $V_X$ enters all four radial equations, nontrivial solutions with $\mathcal C_g\not\equiv0$ require $b=-a$ even for $\Lambda\neq0$. For $a>0$, the action is invariant under a constant reciprocal rescaling of $\lambda_{\epsilon m}$ and $\chi_{\epsilon m}$, allowing us to choose $a=1$ and obtain Eq.~\eqref{eq:subespaco_fisico}. The potential introduces neither additional angular operators nor nondiagonal sources, and Appendix~\ref{app:numerica} describes the numerical test of this restriction for $\Lambda=0$.

With $m_\star=\sqrt\alpha$ and $\bar\omega=\omega e^{-\Phi}$, let us introduce
\begin{equation}
P_\pm=\sqrt B\left(\frac{d}{dr}+\frac{\Phi'}2+\frac1r\right)
\pm\frac\mu r,
\label{eq:app-operadores-primeira-ordem}
\end{equation}
and consider now the auxiliary system for the linear potential
\begin{align}
P_-F&=(\bar\omega+m_\star)G,\nonumber\\
P_+G&=-(\bar\omega-m_\star)F.
\label{eq:app-fatorizacao-primeira-ordem}
\end{align}
Applying $P_+$ and $P_-$, respectively, and using $\bar\omega'=-\bar\omega\Phi'$ and $P_\pm(au)=aP_\pm u+\sqrt B\,a' u$, one obtains
\begin{align}
(P_+P_-+\bar\omega^2-m_\star^2)F+\mathcal C_gG&=0,\nonumber\\
(P_-P_++\bar\omega^2-m_\star^2)G-\mathcal C_gF&=0,
\label{eq:app-fatorizacao-segunda-ordem}
\end{align}
where
\begin{align}
P_\pm P_\mp u
&=B(u''+\mathcal P_g u'+\mathcal Q_g u)
\nonumber\\
&\quad-\frac{\mu^2\mp\mu\sqrt B}{r^2}u.
\label{eq:app-produtos-operadores}
\end{align}
Thus Eq.~\eqref{eq:app-fatorizacao-primeira-ordem} implies Eqs.~\eqref{eq:radial_F} and \eqref{eq:radial_G} for $\Lambda=0$, but the converse requires additional conditions on the radial amplitudes. For $\Lambda\neq0$, the terms $-\Lambda XF$ and $-\Lambda XG$ in the second-order equations give rise to the sources in Eq.~\eqref{eq:eom_residuos_fatorizacao} upon applying the same product rule to Eq.~\eqref{eq:residuos_fatorizacao}.

One might try to recover Eq.~\eqref{eq:app-fatorizacao-primeira-ordem} by replacing $m_\star$ with a real differentiable function $\mathfrak m(r)$. Composing the resulting equations and comparing with Eqs.~\eqref{eq:radial_F} and \eqref{eq:radial_G}, one obtains
\begin{align}
(\mathfrak m^2-V_X)F+\sqrt B\,\mathfrak m'G&=0,\nonumber\\
(\mathfrak m^2-V_X)G+\sqrt B\,\mathfrak m'F&=0.
\label{eq:app-massa-radial-variavel}
\end{align}
Notice that the determinant for the two unknowns $\mathfrak m^2-V_X$ and $\sqrt B\,\mathfrak m'$ is $X/2$, so wherever $X=2(F^2-G^2)\neq0$ and $B>0$, it follows that $\mathfrak m^2=V_X$ and $\mathfrak m'=0$. This requires $\Lambda X'=0$, precluding the replacement $m_\star\mapsto\sqrt{V_X(r)}$ where $V_X>0$ and $\Lambda XX'\neq0$.

\paragraph{Relation to the covariant Dirac dual.}
To relate our dual to the Dirac dual $\overline{\psi}=\psi^\dagger\beta_D$, with $\beta_D=-i\gamma^{\hat 0}$, notice that in the spherical coframe $\gamma^{\hat 0}\mathcal U^\epsilon_{\kappa_Dm}=i\epsilon\mathcal V^\epsilon_{\kappa_Dm}$ and $\gamma^{\hat 1}\mathcal U^\epsilon_{\kappa_Dm}=-i\epsilon\mathcal V^\epsilon_{-\kappa_D,m}$, while the spin connection in Appendix~\ref{spinconn} gives the Dirac operator
\begin{align*}
\not\nabla={}&e^{-\Phi}\gamma^{\hat 0}\partial_t
+\gamma^{\hat 1}\left[\sqrt B\left(\partial_r+\frac{\Phi'}2+\frac1r\right)
+\frac{\mathcal K_\Omega}{r}\right],
\end{align*}
whose action on the spinor in Eq.~\eqref{eq:ansatz_lambda} yields
\begin{align}
\not\nabla\lambda_{\epsilon m}
&=\epsilon\mathcal C_j e^{-i\omega t}
\Big[(\bar\omega F+P_+G)\mathcal V^\epsilon_{-\mu,m}
\nonumber\\
&\qquad+i(\bar\omega G-P_-F)\mathcal V^\epsilon_{+\mu,m}\Big].
\label{eq:dual-dirac-radial}
\end{align}
Since $\overline{\mathcal V^\epsilon_{\kappa_Dm}}=\epsilon(\mathcal U^\epsilon_{\kappa_Dm})^\dagger$, the difference between the two duals for $\widehat F=F$ and $\widehat G=-G$ can be expressed in terms of the residuals defined in Eq.~\eqref{eq:residuos_fatorizacao} as
\begin{align}
&\frac{1}{m_\star}\overline{\not\nabla\lambda_{\epsilon m}}
-\chi_{\epsilon m}^T\mathsf C=\nonumber\\
&=\frac{\mathcal C_j e^{i\omega t}}{m_\star}
\Big[\mathcal E_G(\mathcal U^\epsilon_{-\mu,m})^\dagger+i\mathcal E_F(\mathcal U^\epsilon_{+\mu,m})^\dagger\Big].
\label{eq:dual-compatibilidade}
\end{align}
Thus Eq.~\eqref{eq:app-fatorizacao-primeira-ordem} implies
\begin{equation}
\widetilde\lambda_{\epsilon m}=\chi_{\epsilon m}^T\mathsf C
=\frac{1}{m_\star}\overline{\not\nabla\lambda_{\epsilon m}}.
\label{eq:dual-equivalencia-fatorizada}
\end{equation}
The residuals in Eq.~\eqref{eq:dual-compatibilidade} allow us to use $\eta_{\mathrm{f}}$ in Eq.~\eqref{eq:diagnostico_fatorizacao} to measure departures from the relation~\eqref{eq:dual-equivalencia-fatorizada}, which generally cannot hold for $\Lambda\neq0$ by Eq.~\eqref{eq:eom_residuos_fatorizacao}. For nontrivial regular and localized solutions with $\Lambda=0$, $\omega>0$ and $\mathcal E_F=\mathcal E_G=0$, Eq.~\eqref{eq:carga_auxiliar} gives $Q>0$, so the stationary matter energy in Eq.~\eqref{eq:app-energia-estacionaria-nao-linear} is $\mathcal H=\omega Q>0$.

\subsection{Stationary Matter Energy for the Nonlinear Potential}
\label{app:alcance-fechamento-nao-linear}

To examine the stationary matter energy for $\Lambda\neq0$, let $N=e^\Phi$ and denote the matter Lagrangian density by $\mathcal L_m=-\mathcal K-\xi RX/2-V(X)$, with $\mathcal K$ given by Eq.~\eqref{eq:def_K}. For a fixed static metric and with $\lambda_{\epsilon m}$ and $\chi_{\epsilon m}$ independent, the time-derivative terms in the Legendre transform evaluated on our ansatz give $\omega Q$, including the time component of the spin connection, so that
\begin{equation}
\mathcal H=\omega Q
-\int_{\Sigma_t}N\sqrt h\,\mathcal L_m\,\mathrm d^3x.
\end{equation}
Using the field equation~\eqref{eq:eom_lambda}, we can write the matter Lagrangian density in Eq.~\eqref{eq:acao_einstein_mdo} on shell as
\begin{align}
\mathcal L_m&=-\nabla_\mu J^\mu+XV_X-V(X),\nonumber\\
J^\mu&=\operatorname{Re}\sum_{\epsilon,m}
\widetilde\lambda_{\epsilon m}\nabla^\mu\lambda_{\epsilon m}.
\label{eq:app-matter-lagrangian-onshell}
\end{align}
With $\widehat F=F$, $\widehat G=-G$ and $\Gamma_r=0$, the ansatz gives $J^r=BX'/2$, and integrating $\nabla_\mu J^\mu$ with measure $N\sqrt h\,\mathrm d^3x$ leaves only $2\pi[Nr^2\sqrt B\,X']_0^\infty$ after angular integration. This term vanishes for regular and exponentially localized fields, and using $XV_X-V=\Lambda X^2/2$ from Eq.~\eqref{eq:parametros_modelo} we obtain
\begin{align}
\mathcal H
&=\omega Q-\frac{\Lambda}{2}\mathcal I_4,
\label{eq:app-energia-estacionaria-nao-linear}\\
\mathcal I_4&=4\pi\int_0^\infty\frac{r^2N}{\sqrt B}X^2\,\mathrm dr.
\label{eq:app-integral-quartica}
\end{align}
For $\omega>0$, $\Lambda>0$, $N>0$ and $B>0$, let us introduce
\begin{align*}
\mathrm d\mathcal V&=\frac{4\pi r^2}{N\sqrt B}\,\mathrm dr,\\
Y_\Gamma&=N\sqrt B\,\Phi'\mathcal A,
\end{align*}
so that Eq.~\eqref{eq:carga_noether_fase} reads
\begin{equation}
Q=\int_0^\infty(2\omega X-Y_\Gamma)\,\mathrm d\mathcal V.
\label{eq:app-carga-estacionaria-nao-linear}
\end{equation}
To bound the quartic integral in terms of $Q$, note that $\int_0^\infty Y_\Gamma\,\mathrm d\mathcal V=-I_\Gamma$ with $I_\Gamma$ defined in Section~\ref{subsec:massa_carga_global}, and let us introduce
\begin{align}
I_{|X|}&=\int_0^\infty |X|\,\mathrm d\mathcal V,\nonumber\\
I_-&=\int_0^\infty\max(-X,0)\,\mathrm d\mathcal V,\nonumber\\
\zeta&=\frac{I_-}{I_{|X|}},\qquad
K_{|X|}=\sup_{r\geq0}N^2|X|,\nonumber\\
\zeta_\Gamma&=
\frac{\max(0,-I_\Gamma)}
{2\omega I_{|X|}},\nonumber\\
D&=1-2\zeta-\zeta_\Gamma.
\label{eq:app-integrated-energy-quantities}
\end{align}
For $0<I_{|X|}<\infty$, $K_{|X|}<\infty$, $D>0$ and a convergent charge integral, we obtain $Q\geq2\omega D I_{|X|}>0$ from Eq.~\eqref{eq:app-carga-estacionaria-nao-linear}, since $\int_0^\infty X\,\mathrm d\mathcal V=(1-2\zeta)I_{|X|}$. For the quartic integral, one has
\begin{equation}
0\leq\mathcal I_4=\int_0^\infty N^2X^2\,\mathrm d\mathcal V
\leq K_{|X|}I_{|X|}\leq\frac{K_{|X|}Q}{2\omega D}.
\end{equation}
With this bound, Eq.~\eqref{eq:app-energia-estacionaria-nao-linear} gives
\begin{align}
\mathcal H&\geq(1-\eta_{\mathrm{int}})\omega Q,\nonumber\\
\eta_{\mathrm{int}}&=\frac{\Lambda K_{|X|}}{4\omega^2D}.
\label{eq:app-limite-inferior-nao-linear}
\end{align}
Consequently, $\mathcal H>0$ if
\begin{equation}
\Lambda K_{|X|}<4\omega^2D.
\label{eq:app-condicao-positividade-nao-linear}
\end{equation}
Notice that this sufficient condition allows $X$ and the local charge density to change sign and requires no expansion in $\Lambda$.

For the 358 equilibrium solutions examined at $\Lambda=4$, including refinements of the main sequences, we obtain $\max\eta_{\mathrm{int}}\simeq0.345861$ and $\min D\simeq0.389285$, satisfying Eq.~\eqref{eq:app-condicao-positividade-nao-linear}, so that Eq.~\eqref{eq:app-limite-inferior-nao-linear} gives
\begin{equation}
\mathcal H\gtrsim0.6541\,\omega Q>0,
\label{eq:app-verificacao-energia-nao-linear}
\end{equation}
even for the $j=1/2$ solutions that violate some energy conditions. Direct evaluation of Eq.~\eqref{eq:app-energia-estacionaria-nao-linear} gives $\mathcal H/(\omega Q)\gtrsim0.8567$ for the 335 main solutions, with the details of both calculations given in Section~S6.9.

The bound applies to the stationary matter Hamiltonian on a fixed geometry, whereas the unrestricted commuting-field kinetic form is indefinite. On a flat background, for example, initial data with vanishing fields and $\partial_t\widetilde\lambda_{\epsilon m}=-(\partial_t\lambda_{\epsilon m})^\dagger$ lie outside our stationary sector and give a negative kinetic energy, unbounded below under velocity rescaling.




\section{Variation of the Energy--Momentum Tensor}
\label{app:variacao}

We vary $\lambda_{\epsilon m}$ and $\chi_{\epsilon m}$ independently, imposing $\widehat F=F$ and $\widehat G=-G$ only afterwards.

\subsection{Spin Connection and Curvature Coupling}
\label{spinconn}

To obtain Eqs.~\eqref{eq:Tspin} and \eqref{eq:Ttilde}, let us consider a metric variation $h_{\mu\nu}\equiv\delta g_{\mu\nu}$ with compact support, keeping the spinor components in the local Lorentz frame fixed. Since the antisymmetric part generates an infinitesimal local Lorentz transformation, we can use the symmetric tetrad variation $\delta e^{\hat a}{}_{\mu}=e^{\hat a\nu}h_{\mu\nu}/2$, for which varying the tetrad compatibility condition for the Levi--Civita connection gives
\begin{align*}
\delta\omega_{\mu\hat a\hat b}
&=\frac12 e_{\hat a}{}^\rho e_{\hat b}{}^\sigma
\left(\nabla_\sigma h_{\mu\rho}-\nabla_\rho h_{\mu\sigma}\right),\\
\delta\Gamma_\mu
&=\frac{i}{2}\Sigma^{\rho\sigma}\nabla_\sigma h_{\mu\rho}.
\end{align*}
Since $\mathsf C$ is independent of the tetrad, the variations of the covariant derivatives due to $\delta\Gamma_\mu$ are $\delta_\Gamma(\nabla_\mu\lambda_{\epsilon m})=\delta\Gamma_\mu\lambda_{\epsilon m}$ and $\delta_\Gamma(\nabla_\mu\widetilde\lambda_{\epsilon m})=-\widetilde\lambda_{\epsilon m}\delta\Gamma_\mu$. Thus the kinetic term in Eq.~\eqref{eq:acao_einstein_mdo} contributes
\begin{align*}
\delta_\Gamma S
={}&\int d^4x\sqrt{-g}\,\operatorname{Re}\sum_{\epsilon,m}
\Big[\widetilde\lambda_{\epsilon m}\delta\Gamma_\mu
\nabla^\mu\lambda_{\epsilon m}\\
&\hspace{10mm}-(\nabla^\mu\widetilde\lambda_{\epsilon m})
\delta\Gamma_\mu\lambda_{\epsilon m}\Big].
\end{align*}
Substituting $\delta\Gamma_\mu$, integrating by parts and symmetrizing in the indices of $h_{\mu\nu}$, we obtain $\delta_\Gamma S=\frac12\int d^4x\sqrt{-g}\,T_{\mathrm{spin}}^{\mu\nu}h_{\mu\nu}$ with $T_{\mathrm{spin}}^{\mu\nu}$ as in Eq.~\eqref{eq:Tspin}, in agreement with the derivation of Chen et al.~\cite{ChenEtAl2025}. For the curvature coupling, notice that $\delta X=0$ at fixed local spinor components and that
\begin{align*}
\delta(\sqrt{-g}R)={}&\sqrt{-g}\big[-G^{\mu\nu}h_{\mu\nu}\\
&+(\nabla^\mu\nabla^\nu-g^{\mu\nu}\Box)h_{\mu\nu}\big].
\end{align*}
Integrating the derivatives of $h_{\mu\nu}$ by parts in the variation of $-\xi RX/2$ gives the contribution $\xi XG^{\mu\nu}+\xi(g^{\mu\nu}\Box-\nabla^\mu\nabla^\nu)X$ to $T^{\mu\nu}$.

For the coframe in Eqs.~\eqref{eq:cotetrada1} and \eqref{eq:cotetrada2}, the spin connection reads
\begin{align}
\Gamma_t&=-\frac{e^\Phi\sqrt B\,\Phi'}2
\gamma^{\hat 0}\gamma^{\hat 1},
\label{eq:app-spin-connection-components0}\\
\Gamma_r&=0,\nonumber\\
\Gamma_\theta&=-\frac{\sqrt B}{2}
\gamma^{\hat 1}\gamma^{\hat 2},\nonumber\\
\Gamma_\varphi&=-\frac12\left(
\sqrt B\sin\theta\,\gamma^{\hat 1}\gamma^{\hat 3}
+\cos\theta\,\gamma^{\hat 2}\gamma^{\hat 3}\right).
\label{eq:app-spin-connection-components}
\end{align}
Notice that for $\xi=1/2$, the angular curvature term cancels a term of the spinor Laplacian,
\begin{equation}
\frac{1-B}{2r^2}-\frac14\frac{2(1-B)}{r^2}=0.
\label{eq:app-cancelamento-curvatura}
\end{equation}
The remaining terms from $-R/4$ enter $\mathcal Q_g$ in Eq.~\eqref{BQfinal}.

\subsection{Kinetic and Spin-Connection Contributions}
\label{cinetico}

In evaluating Eq.~\eqref{eq:Tspin}, notice that the covariant derivatives act on all three tensor indices inside the divergence, including those of $\Sigma^{\mu\nu}$ and the spinor derivatives.

Besides $X$ in Eq.~\eqref{eq:X_ansatz_normalizado}, the radial bilinears before imposing Eq.~\eqref{eq:subespaco_fisico} are
\begin{align}
Y&=2\left(\widehat F'F'+\widehat G'G'\right),
\label{eq:Y_antes_reducao}\\
Z&=2\left(G\widehat G-\widehat F F\right),
\label{eq:Z_antes_reducao}\\
\mathcal A&=2\left(F\widehat G-G\widehat F\right).
\label{eq:A_antes_reducao}
\end{align}
Choosing $\widehat F=F$ and $\widehat G=-G$ gives the bilinears in Eqs.~\eqref{eq:X_Y} and \eqref{eq:Z_A}.

With $\bar\omega=\omega e^{-\Phi}$ and $c_j=\mu^2-1/2$, the scalar $\mathcal K$ in Eq.~\eqref{eq:def_K} becomes
\begin{align}
\mathcal K&=-K_t+K_r+K_\Omega,
\label{eq:app-K-decomposition}\\
K_t&=\left[\omega^2e^{-2\Phi}-\frac B4(\Phi')^2\right]X
-\bar\omega\sqrt{B}\Phi'\mathcal A,\nonumber\\
K_r&=BY,\nonumber\\
K_\Omega&=\frac1{r^2}\left[\left(c_j+\frac B2\right)X
+\mu\sqrt B\,Z\right].
\label{eq:app-kinetic-blocks}
\end{align}
As in Section~\ref{subsec:fontes_gravitacionais}, the angular sums are evaluated pointwise on the sphere, with each angular direction contributing $K_\Omega/2$ to $\mathcal K$.

Imposing Eq.~\eqref{eq:subespaco_fisico} and summing over $\epsilon$ and $m$ in $\mathcal D^{\mu\nu}\equiv T_{\mathrm{spin}}^{\mu\nu}$ gives $\mathcal D^\mu{}_\nu=\operatorname{diag}(D_t,D_r,D_\perp,D_\perp)$, where
\begin{align}
D_t={}&\frac B2\left[
\Phi''X+\Phi'X'
+\left(\frac2r+\frac{B'}{2B}\right)\Phi'X\right]
\nonumber\\
&+\bar\omega \sqrt{B}\left[\mathcal A'
+\left(\frac2r-\Phi'\right)\mathcal A\right],
\label{eq:app-Dt}\\[1pt]
D_r={}&\frac B2(\Phi')^2X+\frac B{r^2}X
+\frac{\mu\sqrt B}{r^2}Z
+\bar\omega \sqrt{B}\Phi'\mathcal A,
\label{eq:app-Dr}\\[1pt]
D_\perp={}&\frac B{2r}\left[X'
+\left(\Phi'+\frac{B'}{2B}\right)X\right]
\nonumber\\
&+\frac{\mu\sqrt B}{2r}\left(Z'+\Phi'Z\right).
\label{eq:app-Dperp}
\end{align}

Upon summing over the multiplet, the off-diagonal angular components vanish and the tangential components become equal. Although spherical symmetry permits a time--radial component, it vanishes separately in the kinetic and spin-connection contributions for real radial amplitudes satisfying Eq.~\eqref{eq:subespaco_fisico},
\begin{equation}
(T_{\mathrm{cin}})^t{}_{r}=0,
\qquad \mathcal D^t{}_{r}=0,
\label{eq:app-fluxos-nulos}
\end{equation}
where $T_{\mathrm{cin}}^{\mu\nu}$ denotes the kinetic contribution to $\widetilde T^{\mu\nu}$ in Eq.~\eqref{eq:Ttilde}.

\subsection{Radial Sources}

For a radial scalar $X(r)$, the mixed components of $(\delta^\mu{}_{\nu}\Box-\nabla^\mu\nabla_\nu)X$ follow from
\begin{align*}
\Box X&=BX''+\left[B\left(\Phi'+\frac2r\right)+\frac{B'}2\right]X',\\
\nabla^t\nabla_t X&=B\Phi'X',\\
\nabla^r\nabla_r X&=BX''+\frac{B'}2X',\\
\nabla^	\theta\nabla_	\theta X&=\nabla^\varphi\nabla_\varphi X=\frac Br X'.
\end{align*}
For $\xi=1/2$, evaluating $V(X)$ on the total bilinear as in Eq.~\eqref{eq:fechamento_diagonal_multipleto}, we obtain from $\widetilde T^\mu{}_{\nu}$
\begin{align}
\widetilde\rho={}&K_t+K_r+K_\Omega+V(X)-D_t
\nonumber\\
&-\frac B2\left[X''+
\left(\frac2r+\frac{B'}{2B}\right)X'\right],
\label{eq:app-rho-source}\\[1pt]
\widetilde P_r={}&K_t+K_r-K_\Omega-V(X)+D_r
\nonumber\\
&+\frac B2\left(\Phi'+\frac2r\right)X',
\label{eq:app-Pr-source}\\[1pt]
\widetilde P_\perp={}&K_t-K_r-V(X)+D_\perp
\nonumber\\
&+\frac B2\left[X''+
\left(\Phi'+\frac{B'}{2B}+\frac1r\right)X'\right].
\label{eq:app-Pperp-source}
\end{align}
On solutions of Einstein's equations, the energy density and pressures can be recovered from these expressions through Eq.~\eqref{eq:fontes_efetivas} wherever $\mathcal F\neq0$.

Notice that the terms proportional to $\mathcal A$ in $K_t$ and $D_r$ cancel in $\widetilde P_r$, so the mixed contributions are
\begin{align}
\widetilde\rho_{\mathrm{mix}}
&=-\bar\omega \sqrt{B}\left(\mathcal A'+\frac{2\mathcal A}{r}\right),
\nonumber\\
\widetilde P_{r,\mathrm{mix}}&=0,\nonumber\\
\widetilde P_{\perp,\mathrm{mix}}&=-\bar\omega \sqrt{B}\Phi'\mathcal A.
\label{eq:app-mixed-sources}
\end{align}

Adding $XG^\mu{}_\nu/2$ to $\widetilde T^\mu{}_\nu$ and eliminating the derivatives of the spinor amplitudes and their factorization residuals through Eqs.~\eqref{eq:residuos_fatorizacao} and \eqref{eq:eom_residuos_fatorizacao}, we obtain the expressions for the energy density and pressures given in Eqs.~\eqref{eq:rho_reduzida_nl}--\eqref{eq:Pperp_reduzida_nl}, without making use of Einstein's equations or dividing by $\mathcal F$. Appendix~\ref{app:numerica} compares these expressions numerically with those obtained from Eq.~\eqref{eq:fontes_efetivas} where $\mathcal F\neq0$.




\section{Central and Asymptotic Expansions}
\label{app:expansoes}

\subsection{Regular Central Expansions}
\label{app:ramos_regulares}

To see why regularity requires $\Delta(r)=\mathcal O(r^2)$ for our even expansions, let us write the spatial components of the energy--momentum tensor in a local orthonormal Cartesian frame,
\begin{equation}
(T)_{ij}
=P_\perp(r)\delta_{ij}
-\Delta(r)\frac{x_i x_j}{r^2},
\end{equation}
where $r^2=x_i x_i$ and the anisotropic term must vanish at the origin.

Substituting $F\sim r^{s_F}$ and $G\sim r^{s_G}$ into Eqs.~\eqref{eq:radial_F} and \eqref{eq:radial_G}, with $B=1+O(r^2)$ and $\Phi'=O(r)$, we obtain the indicial equations
\begin{align}
s_F(s_F+1)-\mu(\mu-1)&=0,
\nonumber\\
s_G(s_G+1)-\mu(\mu+1)&=0.
\end{align}

Taking the regular roots $s_F=\mu-1$ and $s_G=\mu$ instead of the divergent ones $-\mu$ and $-\mu-1$, and defining $p=j-1/2=\mu-1$, we obtain
\begin{align}
F(r)&=r^p[F_p+F_{p+2}r^2+O(r^4)],\\
G(r)&=r^{p+1}[G_{p+1}+G_{p+3}r^2+O(r^4)].
\label{eq:app-central-fields}
\end{align}
From Eqs.~\eqref{eq:residuos_fatorizacao} and \eqref{eq:eom_residuos_fatorizacao}, with $\bar\omega_c=\omega e^{-\Phi_c}$ and $X_c=X(0)$, which equals $2F_c^2$ for $p=0$ ($F_c=F_0$) and vanishes for $p\geq1$, we obtain
\begin{align}
\mathcal E_F&=E_{F,p+1}r^{p+1}+O(r^{p+3}),\\
\mathcal E_G&=E_{G,p}r^p+O(r^{p+2}),\\
E_{G,p}&=(2p+3)G_{p+1}+(\bar\omega_c-m_\star)F_p,
\label{eq:app-central-residual-expansions}\\
(2p+3)E_{F,p+1}&=-(\bar\omega_c+m_\star)E_{G,p}
+\Lambda X_cF_p.
\label{eq:app-central-residual-coefficients}
\end{align}
Equation~\eqref{eq:amplitudes_auxiliares_radiais} gives $F_\pm=O(r^p)$ and $G_\pm=O(r^{p+1})$, hence $S_\pm,D_\pm,C_\pm/r=O(r^{2p})$ and $X^2=O(r^{4p})$, so the reduced sources satisfy
\begin{equation}
\rho(r),\;P_r(r),\;P_\perp(r)=O(r^{2p}),
\qquad p\geq0.
\label{eq:app-central-source-orders}
\end{equation}
The cancellation of the lower-order terms can be seen in Eqs.~\eqref{eq:app-rho-source}--\eqref{eq:app-Pperp-source}, where for $p\geq1$ the coefficients of $F_p^2r^{2p-2}$ in $\widetilde\rho$, $\widetilde P_r$ and $\widetilde P_\perp$ are, respectively,
\begin{align*}
2p^2+2p(p+1)-2p(2p+1)&=0,\\
2p^2-2p(p+1)-2p+4p&=0,\\
-2p^2-2p^2+4p^2&=0,
\end{align*}
and the quartic term, of order $O(r^{4p})$, does not affect these cancellations.

Writing $\rho=\rho_{2p}r^{2p}+O(r^{2p+2})$ and $P_a=P_{a,2p}r^{2p}+O(r^{2p+2})$, with $a\in\{r,\perp\}$, we obtain from Eqs.~\eqref{eq:einstein_M} and \eqref{eq:einstein_Phi}
\begin{align}
M(r)&=\frac{\kappa\rho_{2p}}{2(2p+3)}r^{2p+3}+O(r^{2p+5}),\\
\Phi(r)&=\Phi_c+\frac{\kappa r^{2p+2}}{4(p+1)}
\left(P_{r,2p}+\frac{\rho_{2p}}{2p+3}\right)
\nonumber\\
&\quad+O(r^{2p+4}),
\label{eq:app-central-metric}
\end{align}
from which it follows that $B=1+O(r^{2p+2})$, while the central behavior of $X$ gives $\mathcal F=1+O(r^{2p})$ for $p\geq1$ and $\mathcal F_c=1-\kappa F_c^2$ for $p=0$.

Since $V_X=\alpha+O(r^{2p})$ for $p\geq1$, Eq.~\eqref{eq:radial_F} gives
\begin{equation}
F_{p+2}=\frac{\alpha-\bar\omega_c^2}{2(2p+3)}F_p,
\label{eq:app-central-Fsub}
\end{equation}
and substituting the leading residual coefficients into the reduced sources, we obtain
\begin{align}
\rho_{2p}&=4[\bar\omega_c^2 F_p^2
+(2p+3)\bar\omega_c F_pG_{p+1}],
\label{eq:app-central-rho-highj}\\
P_{r,2p}&=-2\left[\frac{\alpha-\bar\omega_c^2}{2p+3}F_p^2
+(2p+3)G_{p+1}^2\right],
\label{eq:app-central-Pr-highj}\\
P_{\perp,2p}&=(p+1)P_{r,2p}.
\label{eq:app-central-Pt-highj}
\end{align}
Equation~\eqref{eq:app-central-Pt-highj} also follows from Eq.~\eqref{eq:equilibrio_radial_anisotropico} at order $r^{2p-1}$, with $\Delta=O(r^{2p})$, while for $p\geq1$ the dependence of the coefficients on $\Lambda$ arises only through the global solution.

For $j=1/2$, the central sources are
\begin{align}
\rho_c&=4\bar\omega_c^2F_c^2+12\bar\omega_cF_cG_1
-2\Lambda F_c^4,\nonumber\\
P_c&=\frac23(\bar\omega_c^2-\alpha)F_c^2-6G_1^2
+\frac23\Lambda F_c^4,
\label{eq:central_sources_j05}
\end{align}
where $P_c=P_r(0)=P_\perp(0)$, and with $M_3,\Phi_2$ given by Eq.~\eqref{eq:coeficientes_metricos_centrais} and $V_{X,c}=\alpha+\Lambda X_c$, the radial equations~\eqref{eq:radial_F} and \eqref{eq:radial_G} at orders $r^0$ and $r^1$, respectively, give
\begin{align}
6F_2&=-3F_c(\Phi_2-M_3)\nonumber\\
&\quad-(\bar\omega_c^2-V_{X,c})F_c,
\label{eq:app-central-F2}\\
10G_3&=-(\bar\omega_c^2-V_{X,c}+5\Phi_2-7M_3)G_1
\nonumber\\
&\quad+2\bar\omega_c\Phi_2F_c.
\label{eq:app-central-G3}
\end{align}
For $\Lambda=0$, factorization ($E_{G,p}=0$) requires
\begin{equation}
(2p+3)G_{p+1}=(m_\star-\bar\omega_c)F_p,
\label{eq:app-central-firstorder-test}
\end{equation}
which for $p=0$ gives $\rho_c=4m_\star\bar\omega_c F_c^2$ and $P_c=4m_\star(\bar\omega_c-m_\star)F_c^2/3$, although Eq.~\eqref{eq:app-central-firstorder-test} is not imposed in the six-variable formulation.

\subsection{Numerical Boundary Conditions}
\label{app:numerical-boundary-conditions}

The leading central expansions give four inner conditions at $r=\epsilon>0$ for the six-variable formulation,
\begin{align}
F(\epsilon)&=A\epsilon^p,\nonumber\\
G(\epsilon)&=\frac{\epsilon}{2p+3}
[(m_\star-\bar\omega)F+\mathcal E_G]_{r=\epsilon},\nonumber\\
\mathcal E_F(\epsilon)&=\frac{\epsilon}{2p+3}
[-(\bar\omega+m_\star)\mathcal E_G+\Lambda XF]_{r=\epsilon},\nonumber\\
M(\epsilon)&=\frac{\kappa\epsilon^3\rho(\epsilon)}{2(2p+3)},
\label{eq:app-central-residual-bc}
\end{align}
where $\rho$ is given by Eq.~\eqref{eq:rho_reduzida_nl} and the respective truncation orders are $O(\epsilon^{p+2})$, $O(\epsilon^{p+3})$, $O(\epsilon^{p+3})$ and $O(\epsilon^{2p+5})$. At folds of $A$ (Appendix~\ref{app:numerica}), only the first condition changes, being replaced by the frequency condition at fixed frequency or omitted if $\omega$ is fixed in the differential equations, while the inner conditions of the earlier seven-variable formulation are given in Section~S6.2.

From the flat-space decaying solutions with $\Phi(\infty)=0$ and $q=\sqrt{\alpha-\omega^2}>0$, the outer Robin conditions at $R=r_{\max}$ are
\begin{align}
F'(R)&=\gamma_{\ell_F}(q,R)F(R),\\
G'(R)&=\gamma_{\ell_G}(q,R)G(R),\\
\gamma_\ell(q,R)&=q\frac{k_\ell'(qR)}{k_\ell(qR)},
\label{eq:app-robin-tail}
\end{align}
where $k_\ell$ is the modified spherical Bessel function of the second kind, $\ell_F=p$ and $\ell_G=p+1$, with the field derivatives obtained from Eq.~\eqref{eq:residuos_fatorizacao} and $\gamma_\ell=-q-1/R-\ell(\ell+1)/(2qR^2)+O(R^{-3})$ at fixed $q>0$ and $\ell$.

To examine the gravitational correction to these conditions, consider the asymptotic behavior $B,e^{2\Phi}=1-2M_\infty/r+O(r^{-2})$ and the corresponding differentiable expansions, for which the operator in Eqs.~\eqref{eq:radial_F} and \eqref{eq:radial_G} divided by $B$ becomes $\partial_r^2+(2/r)\partial_r-q^2+2M_\infty(2\omega^2-\alpha)/r$ up to $O(r^{-2})$, including the coupling terms, so that a solution of the form $u\propto e^{-qr}r^a$ requires $a=-1+M_\infty(2\omega^2-\alpha)/q$ and, for amplitudes with a nonzero leading coefficient,
\begin{align}
\frac{u'}{u}&=-q+\frac1r\left[-1+\frac{M_\infty(2\omega^2-\alpha)}q\right]+O(r^{-2}),
\label{eq:app-gravitational-tail}
\end{align}
with \(u=F,G\). Although these expansions hold at fixed $j$ and $q>0$, our Robin conditions use exact flat-space Bessel functions and therefore omit the term proportional to $M_\infty$, while the outer condition for the lapse follows from matching it to Schwarzschild,
\begin{equation}
\Phi(R)=\frac12\ln\!\left[1-\frac{2M(R)}R\right],
\label{eq:app-outer-lapse}
\end{equation}
with the sensitivity of the numerical solutions to the radial cutoffs examined in Appendix~\ref{app:numerica}.

\subsection{Central Behavior of Curvature Invariants}
\label{app:central-curvature}

For our metric, the Kretschmann scalar is
\begin{align}
K={}&4\left[B(\Phi''+(\Phi')^2)+\frac{B'\Phi'}2\right]^2
+\frac{8B^2}{r^2}(\Phi')^2\nonumber\\
&+\frac{2(B')^2}{r^2}+\frac{4(1-B)^2}{r^4},
\label{eq:kretschmann}
\end{align}
and since Eq.~\eqref{eq:app-central-metric} gives $1-B=O(r^{2p+2})$, $B',\Phi'=O(r^{2p+1})$ and $\Phi''=O(r^{2p})$, the Kretschmann scalar behaves as $K=O(r^{4p})$ near the origin, with central value for $p=0$
\begin{align}
K_c&=48(\Phi_2^2+M_3^2)\nonumber\\
&=\kappa^2\left(\frac53\rho_c^2+2\rho_cP_c+3P_c^2\right),
\label{eq:kretschmann_central_sources}
\end{align}
which can remain finite as $F_c\to1/\sqrt\kappa$ if $\bar\omega_c$ and $G_1$ remain finite at fixed $\Lambda$. As for the remaining curvature invariants, Eqs.~\eqref{eq:weyl_decomposicao}, \eqref{eq:ricci_escalar_materia} and \eqref{eq:ricci_quadrado_materia} give $W(0)=0$ for $P_r(0)=P_\perp(0)$, while Eq.~\eqref{eq:app-central-source-orders} gives $R=O(r^{2p})$ and $R_{\mu\nu}R^{\mu\nu},W=O(r^{4p})$ for $p\geq1$.




\section{Numerical Methods and Tests}
\label{app:numerica}

\subsection{Numerical Formulation and Continuation}
\label{app:numerical-formulation-continuation}

For $\Lambda=0$, we tested the formulation with eleven variables, $\bm y_{11}=(F,F',G,G',\widehat F,\widehat F',\widehat G,\widehat G',\Phi,\Phi',M)^{\mathsf T}$, on one solution for each of the angular sectors $j=1/2$, $3/2$ and $5/2$, with initial guesses approximately satisfying Eq.~\eqref{eq:subespaco_fisico}. The resulting relative differences $\max_i|\widehat F(r_i)-F(r_i)|/\max_i|F(r_i)|$ and $\max_i|\widehat G(r_i)+G(r_i)|/\max_i|G(r_i)|$ are below $5\times10^{-8}$, consistent with Appendix~\ref{app:fatorizacao-radial}.

The local linear system of the seven-variable formulation, $\bm y_7=(F,F',G,G',\Phi,\Phi',M)^{\mathsf T}$, is given in Eq.~\textup{(S7)}, with the radial Einstein equation checked independently and continuation at $\Lambda=0$ performed by pseudo-arclength~\cite{Dickson2007}. The main analysis is based on the formulation of Section~\ref{subsec:fontes_gravitacionais}, in which the six equations for $\bm y_{6}=(F,G,\mathcal E_F,\mathcal E_G,\Phi,M)^{\mathsf T}$ follow from Eqs.~\eqref{eq:residuos_fatorizacao}, \eqref{eq:eom_residuos_fatorizacao}, \eqref{eq:einstein_M} and \eqref{eq:einstein_Phi} without division by $\mathcal F$ or imposing $\mathcal E_F=\mathcal E_G=0$, and comparison with the seven-variable formulation for four solutions with $j=1/2$ at $\Lambda=0,4$ and $j=3/2,5/2$ at $\Lambda=4$ gives relative mass differences below $1.4\times10^{-8}$ and source differences below $7\times10^{-8}\max|\rho|$ for $r\geq0.01$.

At fixed $A=F(\epsilon)/\epsilon^p=F_p+O(\epsilon^2)$, the boundary conditions are Eqs.~\eqref{eq:app-central-residual-bc}, \eqref{eq:app-robin-tail} and \eqref{eq:app-outer-lapse}, with $\omega=(1-10^{-10})m_\star/(1+e^{-\vartheta})$ and $\vartheta\in\mathbb R$, and the six-variable boundary-value problems (BVPs) are solved with SciPy's \texttt{solve\_bvp}~\cite{KierzenkaShampine2001,Virtanen2020}, starting at $\epsilon=10^{-3}$ with $R$ adjusted to the decay length and rescaled collocation and boundary tolerances of $3\times10^{-8}$ and $10^{-7}$. The retained main solutions satisfy $B>0$, $\mathcal F>0$ and the nodelessness criterion on the numerical domain, with no radial nodes detected above a relative amplitude threshold of $10^{-5}$ and the details of the mesh, rescaling and acceptance tests given in Sections~S6.3 and S6.4.

Continuation at prescribed $A$ uses nearby solutions, with the first inner condition replaced by $\mathcal E_G(\epsilon)=E_{\mathrm{tar}}$ or $\omega(\vartheta)/m_\star=\nu_{\mathrm{tar}}$ at folds of $A$ for $j=1/2$. The 67, 124 and 144 solutions are connected in continuation order in Fig.~\ref{fig:observaveis_globais_multicanal}, with $F_c\simeq0.1764$ the largest central amplitude of the main $j=1/2$ sequence at $\Lambda=4$, while extrema are located by bounded optimization in $F_p$, or in $\nu$ at folds of $F_p$. Refinement of the first mass maxima changes the masses relatively by less than $2\times10^{-10}$, and for $j=1/2$ the refinements reproduce the frequency reversal discussed in Section~\ref{subsec:massa_carga_compactacao_familias}, where the limitations of the continuation are also stated.

The figures were produced with Python and Matplotlib, while generative AI tools were used to assist with language editing, the development and debugging of numerical scripts, and minor checks of selected analytical calculations. The authors reviewed the AI-assisted work and take responsibility for the scientific results and the final manuscript.


\subsection{Numerical Consistency and Global Identities}

To verify the expressions for the energy density and pressures in Eqs.~\eqref{eq:rho_reduzida_nl}--\eqref{eq:Pperp_reduzida_nl}, let $(T_1,T_2,T_3)=(\rho,P_r,P_\perp)$ and denote by $(T_{1,\mathrm{rec}},T_{2,\mathrm{rec}},T_{3,\mathrm{rec}})=(\widetilde\rho,\widetilde P_r,\widetilde P_\perp)/\mathcal F$, for $\mathcal F\neq0$, the corresponding quantities reconstructed from Eqs.~\eqref{eq:app-rho-source}--\eqref{eq:app-Pperp-source} through Eq.~\eqref{eq:fontes_efetivas}, with the derivatives obtained from the numerical interpolants and $\Phi'$ from Eq.~\eqref{eq:einstein_Phi}, without imposing the angular Einstein equation. The angular Einstein residual $\mathcal E_\Omega$, the reconstruction errors $\varepsilon_T$ and $\varepsilon_{\mathrm E}$ and the integrated conservation residual $\varepsilon_{\mathrm{TOV}}$ are defined in Section~S6.5, with $\rho_*=\max_i|\rho(r_i)|$ and the reconstruction errors evaluated at $r_i\geq0.01$ to avoid numerical cancellation near the origin.

For the mass tests, the integrals of Eqs.~\eqref{eq:einstein_M} and \eqref{eq:massa_komar_volume} over $[\epsilon,R]$ are compared with $M(R)-M(\epsilon)$ and $M_{\mathrm K}(R)-M_{\mathrm K}(\epsilon)$, respectively, with the corresponding discrepancies in Table~\ref{tab:app-global-consistency-checks} normalized by $|M(R)|$ and $|M_{\mathrm K}(R)-M_{\mathrm K}(\epsilon)|$. The table also reports the reconstruction and conservation tests and the discrepancies for the Ricci invariants, obtained by comparing derivatives of Hermite interpolants of $\Phi,M$ with Eqs.~\eqref{eq:ricci_escalar_materia} and \eqref{eq:ricci_quadrado_materia} through $[2\int(a-b)^2dr/\int(a^2+b^2)dr]^{1/2}$, while the Kretschmann scalar follows from Eq.~\eqref{eq:kretschmann} with the Einstein equations.

\begin{table}[!t]
\centering
\scriptsize
\setlength{\tabcolsep}{2.5pt}
\caption{Maximum numerical discrepancies for the 67, 124 and 144 solutions obtained for $j=1/2$, $3/2$ and $5/2$, respectively, with $\Lambda=4$, with the residual definitions given in Section~S6.5.}
\label{tab:app-global-consistency-checks}
\begin{tabular}{@{}lccc@{}}
\toprule
Check & $j=1/2$ & $j=3/2$ & $j=5/2$ \\
\midrule
$R$
& $1.27\times10^{-5}$ & $1.14\times10^{-4}$ & $7.57\times10^{-5}$ \\
$R_{\mu\nu}R^{\mu\nu}$
& $1.53\times10^{-6}$ & $1.73\times10^{-6}$ & $2.50\times10^{-6}$ \\
Mass
& $8.55\times10^{-11}$ & $1.65\times10^{-10}$ & $2.43\times10^{-10}$ \\
Komar
& $7.76\times10^{-10}$ & $7.00\times10^{-10}$ & $8.34\times10^{-10}$ \\
$\varepsilon_T$
& $9.10\times10^{-6}$ & $5.49\times10^{-9}$ & $3.73\times10^{-9}$ \\
$\varepsilon_{\mathrm E}$
& $9.96\times10^{-6}$ & $7.82\times10^{-7}$ & $1.49\times10^{-7}$ \\
$\varepsilon_{\mathrm{TOV}}$
& $3.29\times10^{-10}$ & $2.68\times10^{-9}$ & $4.36\times10^{-10}$ \\
\bottomrule
\end{tabular}
\end{table}

From the definitions of $P_\pm$ and the auxiliary amplitudes, the charge integrands in Eqs.~\eqref{eq:carga_noether_fase} and \eqref{eq:carga_auxiliar} are related by
\begin{align}
\frac{m_\star(S_+-S_-)}{\sqrt B}
={}&\frac{\bar\omega(F^2-G^2)}{\sqrt B}
+\Phi'FG
\nonumber\\
&+\frac{1}{r^2}(r^2FG)',
\label{eq:app-charge-integrand-identity}
\end{align}
which upon integration over the numerical domain gives $Q^{[\epsilon,R]}=Q_{\mathrm{aux}}^{[\epsilon,R]}-16\pi[r^2FG]_\epsilon^R$, with the charges agreeing to within a relative difference of $8.4\times10^{-11}$ throughout the main sample when the boundary term is included.

Independent optimization of the first mass and charge maxima gives relative differences in $F_p$ below $6\times10^{-8}$ for the three families, while the differential and integrated tests of Eq.~\eqref{eq:relacao_diferencial_massa_carga} give median relative errors below $3\times10^{-7}$ and $1.2\times10^{-4}$, respectively. The quadratures for $I_\omega$ and $I_\Gamma$ reproduce $Q$ within $3.5\times10^{-10}$ relatively, and Table~S4 illustrates the importance of retaining $I_\Gamma$ in the integrated relation, with the interpolation procedures for the radial observables described in Section~S6.6.

The maximum collocation and boundary residuals are below $3\times10^{-8}$ and $4\times10^{-13}$, with relative outer amplitudes below $4.1\times10^{-7}$. Of the 335 main solutions, all have nonnegative density on the tested grid and 334 satisfy all energy conditions within the adopted tolerance, with the refinement of the $j=1/2$ solutions by Brent's method in $\nu$ locating the onset of radial DEC violation at $\nu\simeq0.6334$ and the tangential NEC and DEC violations at $\nu\simeq0.6298$, with normalized margins at the thresholds below $3.3\times10^{-10}$ in absolute value according to the numerical criteria given in Section~S6.8.	


\subsection{Optical Thresholds and Factorization Residuals}
\label{app:light-ring-numerical-data}

The maximum of $\mathcal Z=r\Phi'-1$ is determined by local cubic Hermite interpolation, with the zeros of the function $g(F_p)$ defined in Eq.~\eqref{eq:lr-onset-g} located by Brent's method applied to the BVP at fixed $F_p$, giving the thresholds for $\Lambda=4$ at $F_{p,c}\simeq0.032064$ and $0.00204594$ for $j=3/2$ and $5/2$, respectively. Refinement of the solutions in Table~S6 changes the value of $g(F_p)$ by less than $3\times10^{-9}$ and the radii $r_c$ of the degenerate light rings, determined by Eq.~\eqref{LLlinha}, by relative differences below $6\times10^{-9}$, with $1+r_*^2\Phi''(r_*)=-g(F_p)$ at the radius $r_*$ where $\mathcal Z$ attains its maximum.

The light-ring radii satisfy Eq.~\eqref{relcp} to within $10^{-12}$, with $r_c\simeq6.246$ and $10.847$ at the degenerate orbits for $j=3/2$ and $5/2$ at $\Lambda=4$, respectively, while the radii beyond the threshold are also located by Brent's method, with the independent optical check obtained from the angular Einstein equation given by Eq.~\textup{(S16)}.

With a smooth local parametrization by $F_p$ and the definitions $\delta F_p=F_p-F_{p,c}$ and $\delta r=r-r_c$, Eq.~\eqref{LLlinha} allows us to expand $\mathcal Z$ around the degenerate light ring as
\begin{align}
\mathcal Z(r;F_p)
&=\gamma\,\delta F_p
-\frac{\beta}{2}(\delta r)^2
\nonumber\\
&\quad
+O\!\left(
(\delta F_p)^2
+|\delta F_p\,\delta r|
+|\delta r|^3
\right),
\label{eq:lr-pair-taylor}
\end{align}
where
\begin{align}
\gamma
&=
\left.
\frac{\partial\mathcal Z}
{\partial F_p}
\right|_{(r_c,F_{p,c})},
\\
\beta
&=
-\left.
\frac{\partial^2\mathcal Z}
{\partial r^2}
\right|_{(r_c,F_{p,c})},
\label{eq:lr-pair-coefficients}
\end{align}
and since both coefficients are numerically positive, the expansion gives $r_\pm=r_c\pm\sqrt{2\gamma\delta F_p/\beta}+O(\delta F_p)$ for small $\delta F_p>0$, from which Eq.~\eqref{eq:lr-pair-sqrt-separation} follows.

The predicted radial separation near the optical threshold is verified with seven additional solutions for each shell family over $10^{-5}\leq\delta F_p/F_{p,c}\leq10^{-2}$, for which the fitted power-law exponents of $\Delta r$ are $0.49897$ and $0.49922$ for $j=3/2$ and $5/2$, respectively, with deviations from Eq.~\eqref{eq:lr-pair-sqrt-separation} within $0.90\%$ and $0.69\%$.

For $\Lambda=0$, monotonicity-preserving cubic Hermite interpolation gives $F_{p,c}\simeq0.030565,0.00199489$ and $C_{\max}\simeq0.65601,0.65747$ for $j=3/2,5/2$, respectively, and comparison with the values in Table~S6 gives increases of approximately $4.9\%$ and $2.6\%$ in the threshold amplitudes from $\Lambda=0$ to $4$.

The residuals of the first-order radial equations for $\Lambda=0$ are quantified by evaluating $\eta_{\mathrm{f}}$ with Simpson's rule without an amplitude cutoff, giving maximum values of $5.85\times10^{-16}$, $1.64\times10^{-10}$ and $1.16\times10^{-7}$ over the 13, 44 and 55 solutions, respectively, while for $\Lambda\neq0$ the residual sources are given by Eq.~\eqref{eq:eom_residuos_fatorizacao}.

The extension of the $j=1/2$ family in Section~\ref{sec:ultracompacidade} employs a secant hyperplane to pass through folds in $F_c$ without imposing $\mathcal F>0$, with $\Xi$ maximized at fixed $\Lambda$ and $\mathcal E_G(\epsilon)$ serving as a local parameter. The refined solutions give $\Xi-1\simeq\pm3.30\times10^{-5}$ at $\Lambda_c\mp10^{-4}$, while the reconstructed sources of the original Einstein equations vanish within numerical precision at the zero of $\mathcal F$, with the details of the continuation, the refinements and the checks without division by $\mathcal F$ given in Section~S6.12.


\subsection{Weak-Field Expansions and Numerical Tests}
\label{app:weak_field_numerics}

From $f(x)\sim f_p x^p$ near the origin and Eqs.~\eqref{eq:weak_field_rescalings} and \eqref{eq:weak_field_radial_coordinate}, the central coefficient scales as
\begin{align}
F_p
&\simeq
f_p(2\alpha)^{p/2}\delta^{1+p/2}
\nonumber\\
&\propto
(1-\nu)^{(2j+3)/4},
\label{eq:weak_field_frobenius_scaling}
\end{align}
which provides a frequency predictor for continuation towards $\nu=1$ without imposing scaling laws on the BVP. The Schr\"odinger--Poisson system in Eqs.~\eqref{eq:weak_field_schrodinger} and \eqref{eq:weak_field_poisson} is solved in first-order form with $f=x^ph$ and $v=h'$, subject to the inner and outer conditions in Eqs.~\textup{(S3)} and \textup{(S4)}, with the frequency predictor and the weighted discrepancies between the rescaled radial profiles and their weak-field counterparts defined in Section~S1.2, the latter evaluated for solutions with $\delta<0.03$, while Table~S1 gives the exponents fitted to the six most dilute solutions of each family.

To derive Eq.~\eqref{eq:weak_field_residual_scaling}, consider the expansion of Eqs.~\eqref{eq:eom_residuos_fatorizacao} with the coordinate and rescalings in Eqs.~\eqref{eq:weak_field_radial_coordinate} and \eqref{eq:weak_field_rescalings}, for which the leading-order balance at fixed nonzero $\Lambda$ suggests
\begin{align}
\mathcal E_F(r)&=\delta^{5/2}e_F(x),&
\mathcal E_G(r)&=\delta^3e_G(x),
\label{eq:weak_field_residual_rescalings}
\end{align}
where $e_F$ and $e_G$ denote the leading terms of the rescaled residuals, and with $X=2\delta^2f^2+O(\delta^3)$ and $\bar\omega=m_\star[1-\delta(1+\varphi)]+O(\delta^2)$, Eqs.~\eqref{eq:eom_residuos_fatorizacao} give
\begin{align}
e_F'+\frac{p+2}{x}e_F
&=-\sqrt{2}e_G+\frac{\sqrt{2}\Lambda}{m_\star}f^3,
\nonumber\\
e_G'-\frac{p}{x}e_G
&=-\frac{1+\varphi}{\sqrt{2}}e_F
+\frac{\sqrt{2}\Lambda}{m_\star}f^2g,
\label{eq:app-weak-residual-system}
\end{align}
where primes denote derivatives with respect to $x$, and $e_G$ can be eliminated from this system through the relation between $f$ and $g$ in Eq.~\eqref{eq:weak_field_relation_FG}, giving
\begin{align}
e_F''+\frac{2}{x}e_F'
&-\frac{(p+1)(p+2)}{x^2}e_F
\nonumber\\
&-(1+\varphi)e_F
=\frac{2\sqrt{2}\Lambda}{m_\star}f^2f',
\label{eq:weak_field_residual_equation}
\end{align}
with $e_G=\Lambda f^3/m_\star-[e_F'+(p+2)e_F/x]/\sqrt{2}$, and since the homogeneous equation associated with Eq.~\eqref{eq:weak_field_residual_equation} coincides with that of Eq.~\eqref{eq:weak_field_equation_G}, regularity and localization determine $e_F$ uniquely for a given nodeless solution $(f,\varphi)$ of the Schr\"odinger--Poisson system.

The definition of $\eta_{\mathrm{f}}$ in Eq.~\eqref{eq:diagnostico_fatorizacao}, together with the rescalings in Eqs.~\eqref{eq:weak_field_rescalings} and \eqref{eq:weak_field_residual_rescalings}, gives the scaling law~\eqref{eq:weak_field_residual_scaling}, with
\begin{equation}
K_j=
\frac{1}{2m_\star}
\left[
\frac{\displaystyle\int_0^\infty x^2e_F^2\,\mathrm dx}
{\displaystyle\int_0^\infty x^2f^2\,\mathrm dx}
\right]^{1/2},
\label{eq:app-weak-residual-coefficient}
\end{equation}
whose proportionality to $|\Lambda|$ follows from the linear dependence of the source in Eq.~\eqref{eq:weak_field_residual_equation} on $\Lambda$, since $f$ and $\varphi$ are independent of $\Lambda$ at leading order.

For the numerical calculation of $K_j$, Eq.~\eqref{eq:weak_field_residual_equation} is regularized by writing $e_F=x^{p+1}u$, with $u'(\epsilon_x)=u(x_{\max})=0$, and the resulting equation and numerical procedure are given in Eq.~\textup{(S6)} and Section~S1.3, respectively, while Table~S1 compares the coefficients with $\eta_{\mathrm{f}}/\delta^{3/2}$ at the most dilute solutions.

Since $\omega$ and $Q$ are monotonic in the weak-field regime, Eq.~\eqref{eq:relacao_diferencial_massa_carga} implies that $\Delta M_\infty/\Delta Q$ lies between the frequencies of consecutive solutions, as verified in all 54 intervals of the 57 solutions. Integration of Eq.~\eqref{eq:mass_charge_binding_derivative} by parts with $\mathcal B(0)=0$ gives
\begin{align}
\mathcal B(\delta)
&=-m_\star\left[\delta Q(\delta)-\int_0^\delta Q(\tilde\delta)\,\mathrm d\tilde\delta\right],
\label{eq:weak_field_binding_integral}
\end{align}
which, together with Eq.~\eqref{eq:weak_field_noether_charge}, gives Eq.~\eqref{eq:weak_field_binding_ratio}, in agreement with the values of $-\mathcal B/(m_\star Q\delta)$ at the most dilute solutions of the three families.


\subsection{Additional Angular Sectors}
\label{app:large-angular-momentum}

For the additional angular sectors, $\mu$ is increased in unit steps from $\mu=3$ at $\nu=0.81$ with the six-variable formulation at fixed frequency and the six boundary conditions of Appendix~\ref{app:expansoes}, and the local mass maxima are located by bounded optimization over $0.796\leq\nu\leq0.819$, with the domains and rescaling of the 16 final solutions detailed in Section~S6.13.

Recalculation of the eight maxima at fixed frequencies with different radial cutoffs changes the masses relatively by less than $7.4\times10^{-12}$, with the mass and Komar discrepancies remaining below $4.8\times10^{-12}$ and $5.3\times10^{-11}$, respectively, and $\max|\mathcal E_\Omega|/(\kappa\rho_*)<3.9\times10^{-6}$ for $8\epsilon\leq r\leq0.985R$. For the six local mass maxima with $\Lambda=0$ and $\mu=1,\ldots,6$, the quantities $m_\star M_\infty$, $\nu$ and $\alpha Q$ agree with the corresponding masses, frequencies and charges in Table~1 of Ref.~\cite{SunEtAl2024KappaDirac} to the three decimal places reported there.	




\section{Phase Symmetries and Variational Identity}
\label{app:fases_variacional}

\subsection{Phase Symmetries and Conserved Charges}

For fixed $j$, the action admits a global $U(1)^{2j+1}$ subgroup of phase transformations, one for each magnetic projection $m=-j,\ldots,j$,
\begin{equation}
\lambda_{\epsilon m}\longrightarrow e^{-i\varepsilon_m}\lambda_{\epsilon m},
\qquad
\chi_{\epsilon m}\longrightarrow e^{i\varepsilon_m}\chi_{\epsilon m},
\label{eq:app-fases-individuais}
\end{equation}
where $\varepsilon_m\in\mathbb R$ is common to both values of $\epsilon$, so that these transformations preserve $X$ and the kinetic terms for any $\Lambda$ and reduce to Eq.~\eqref{eq:simetria_global_fase} when $\varepsilon_m=\varepsilon$ for all $m$. The associated Noether currents and their conservation equations are
\begin{align}
j_m^\mu={}&\operatorname{Re}\!\left\{i\sum_{\epsilon\in\{S,A\}}
\left[(\nabla^\mu\widetilde\lambda_{\epsilon m})\lambda_{\epsilon m}
\right.\right.\nonumber\\
&\left.\left.-\widetilde\lambda_{\epsilon m}
\nabla^\mu\lambda_{\epsilon m}\right]\right\},
\label{eq:app-corrente-individual}\\
\nabla_\mu j_m^\mu={}&0,
\label{eq:app-conservacao-individual}
\end{align}
with current conservation following directly from Eqs.~\eqref{eq:eom_lambda} and \eqref{eq:eom_dual}, since both field equations contain the same scalar $V_X+\xi R/2$ before imposing Eq.~\eqref{eq:subespaco_fisico}.

For $\Gamma_r=0$ and real radial amplitudes, the diagonal angular products in $j_m^r$ give no real contribution, whereas the mixed products cancel upon summing over $m$ by Eq.~\eqref{eq:contracao_cruzada_zero}, so that the total current $j_{\mathrm N}^\mu=\sum_m j_m^\mu$ has $j_{\mathrm N}^r=0$ even before imposing Eq.~\eqref{eq:subespaco_fisico}, with its angular components vanishing by spherical symmetry. For each individual current, orthogonality of the spinor harmonics also gives a vanishing angular integral of $j_m^r$, and the absence of boundary fluxes for regular and localized solutions ensures the conservation of each charge
\begin{equation}
Q_m=-\int_{\Sigma_t}\!\sqrt h\,n_\mu j_m^\mu\,d^3x,
\qquad Q=\sum_{m=-j}^{j}Q_m.
\label{eq:app-cargas-individuais}
\end{equation}
Given the common radial amplitudes in Eqs.~\eqref{eq:ansatz_lambda} and \eqref{eq:ansatz_chi}, the orthonormality of the spinor harmonics and the action of $\mathcal J$ in Eq.~\eqref{eq:fechamento_J_parceiros} ensure that the angular integral of $j_m^t$ is the same for all $m$, giving
\begin{equation}
Q_m=\frac{Q}{2j+1},
\qquad m=-j,\ldots,j,
\label{eq:app-cargas-equiparticao}
\end{equation}
from which $\delta Q_m=\delta Q/(2j+1)$ follows for variations tangent to these families at fixed $j$.

\subsection{Variational Mass--Charge Relation}

In the formalism of Iyer and Wald~\cite{IyerWald1994}, let $\Omega_\Sigma$ denote the presymplectic form of the covariant action, with $\Psi=(e^{\hat a}{}_{\mu},\lambda_{\epsilon m},\chi_{\epsilon m})$ and the common phase generator $\delta_{\mathrm{ph}}=\sum_m\delta_m$ acting on the independent spinor fields as in Eq.~\eqref{eq:app-fases-individuais}, leaving the tetrad unchanged. The variation of Eq.~\eqref{eq:acao_einstein_mdo} at fixed tetrad gives the spinor contribution to the presymplectic potential
\begin{align*}
\theta^\mu_{\lambda,\chi}(\delta\Psi)
={}&-\operatorname{Re}\sum_{\epsilon,m}\Big[
(\nabla^\mu\widetilde\lambda_{\epsilon m})
\delta\lambda_{\epsilon m}\\
&\qquad+\delta\widetilde\lambda_{\epsilon m}
\nabla^\mu\lambda_{\epsilon m}\Big],
\end{align*}
which for $\delta\lambda_{\epsilon m}=-i\lambda_{\epsilon m}$ and $\delta\widetilde\lambda_{\epsilon m}=i\widetilde\lambda_{\epsilon m}$ recovers $j_{\mathrm N}^\mu$ in Eq.~\eqref{eq:corrente_noether_cov}, while the tetrad contributions vanish on $\delta_{\mathrm{ph}}\Psi$.

The full presymplectic potential can be chosen invariant under constant phase transformations because the spinor factors occur in products of opposite phase, and in terms of its three-form $\boldsymbol\Theta$, with pullback $-\sqrt h\,n_\mu\theta^\mu\,d^3x$, the presymplectic form is defined by
\[
\Omega_\Sigma(\delta_1\Psi,\delta_2\Psi)
=\int_{\Sigma_t}\!\left[\delta_1\boldsymbol\Theta(\delta_2\Psi)
-\delta_2\boldsymbol\Theta(\delta_1\Psi)\right]
\]
for commuting variations, with $\delta H=\Omega_\Sigma(\delta\Psi,\delta_H\Psi)$, so that phase invariance and Eq.~\eqref{eq:app-cargas-individuais} give
\[
\Omega_\Sigma(\delta\Psi,\delta_{\mathrm{ph}}\Psi)
=\delta Q.
\]
In obtaining this relation, the fields remain independent before imposing Eq.~\eqref{eq:subespaco_fisico}, and the self-interaction potential $V(X)$ adds no derivative terms to $\boldsymbol\Theta$.

For our stationary ansatz, the lift of $\partial_t$ preserving the static tetrad acts on the spinor components by ordinary time derivatives, giving $\delta_{\partial_t}\Psi=\omega\delta_{\mathrm{ph}}\Psi$, so that the combined generator
\begin{equation}
\delta_{\mathfrak g}=\delta_{\partial_t}-\omega\delta_{\mathrm{ph}}
\label{eq:app-gerador-combinado}
\end{equation}
satisfies $\delta_{\mathfrak g}\Psi=0$.

For variations satisfying the linearized field equations and preserving the boundary conditions, the smoothness of the fields and their variations in a regular frame ensures that the surface terms vanish at the origin, with no horizon or inner boundary. At infinity, the spin connection terms (Appendix~\ref{spinconn}) involve products of spinors and their derivatives, while the nonminimal coupling adds terms involving $X$, $\nabla X$ and their variations to the Einstein--Hilbert surface term, with all these spinor-dependent contributions vanishing exponentially for the asymptotically flat metric falloff and $k_\infty>0$ (Sec.~\ref{subsec:localizacao_assintotica}), even for variations of $\omega$ introducing additional powers of $r$.

Assuming that the Hamiltonian generator of time translations with the ADM boundary term is differentiable and integrable, we have $\Omega_\Sigma(\delta\Psi,\delta_{\partial_t}\Psi)=\delta E_{\mathrm{ADM}}$, so that Eq.~\eqref{eq:app-gerador-combinado} gives
\begin{equation}
\delta E_{\mathrm{ADM}}-\omega\,\delta Q
=\Omega_\Sigma(\delta\Psi,\delta_{\mathfrak g}\Psi)=0,
\label{eq:app-identidade-variacional}
\end{equation}
where $\omega$ in Eq.~\eqref{eq:app-gerador-combinado} is held fixed in this variation, and the identification $E_{\mathrm{ADM}}=M_\infty$ for $\Phi(\infty)=0$ and $G=1$ then gives
\begin{align}
\delta M_\infty&=\omega\,\delta Q,
\label{eq:app-primeira-lei-condicional}\\
\frac{dM_\infty}{ds}&=\omega(s)\frac{dQ}{ds},
\label{eq:app-massa-carga-familia}
\end{align}
with the second relation holding along a differentiable family of exact solutions parametrized by $s$ at fixed $j$, $\alpha$, $\Lambda$, $\xi$ and $\kappa$, from which the coincidence of the extrema of mass and charge follows for $\omega>0$ (Eq.~\eqref{eq:coincidencia_extremos_massa_carga}). Throughout this derivation, the restriction $\widehat F=F$, $\widehat G=-G$ is imposed after varying the action, without introducing a new presymplectic form.

\end{appendices}


\begin{thebibliography}{99}
\bibitem{Wheeler1955}
J.A. Wheeler, Geons. Phys. Rev. \textbf{97}, 511--536 (1955).
\url{https://doi.org/10.1103/PhysRev.97.511}

\bibitem{Kaup1968}
D.J. Kaup, Klein-Gordon Geon. Phys. Rev. \textbf{172}, 1331--1342 (1968).
\url{https://doi.org/10.1103/PhysRev.172.1331}

\bibitem{RuffiniBonazzola1969}
R. Ruffini, S. Bonazzola, Systems of Self-Gravitating Particles in General Relativity and the Concept of an Equation of State. Phys. Rev. \textbf{187}, 1767--1783 (1969).
\url{https://doi.org/10.1103/PhysRev.187.1767}

\bibitem{LieblingPalenzuela2023}
S.L. Liebling, C. Palenzuela, Dynamical boson stars. Living Rev. Relativ. \textbf{26}, 1 (2023).
\url{https://doi.org/10.1007/s41114-023-00043-4}

\bibitem{Finster1999}
F. Finster, J. Smoller, S.-T. Yau, Particlelike solutions of the Einstein-Dirac equations. Phys. Rev. D \textbf{59}, 104020 (1999).
\url{https://doi.org/10.1103/PhysRevD.59.104020}

\bibitem{Brito2016}
R. Brito, V. Cardoso, C.A.R. Herdeiro, E. Radu, Proca stars: Gravitating Bose--Einstein condensates of massive spin 1 particles. Phys. Lett. B \textbf{752}, 291--295 (2016).
\url{https://doi.org/10.1016/j.physletb.2015.11.051}

\bibitem{HerdeiroRadu2020}
C.A.R. Herdeiro, E. Radu,
Asymptotically flat, spherical, self-interacting scalar, Dirac and Proca stars.
Symmetry \textbf{12}, 2032 (2020).
\url{https://doi.org/10.3390/sym12122032}

\bibitem{HerdeiroPomboRadu2017}
C.A.R. Herdeiro, A.M. Pombo, E. Radu, Asymptotically flat scalar, Dirac and Proca stars: Discrete vs. continuous families of solutions. Phys. Lett. B \textbf{773}, 654--662 (2017).
\url{https://doi.org/10.1016/j.physletb.2017.09.036}

\bibitem{Alcubierre2018}
M. Alcubierre, J. Barranco, A. Bernal, J.C. Degollado, A. Diez-Tejedor, M. Megevand, D. Núñez, O. Sarbach, \(\ell\)-boson stars. Class. Quantum Grav. \textbf{35}, 19LT01 (2018).
\url{https://doi.org/10.1088/1361-6382/aadcb6}

\bibitem{SunEtAl2024KappaDirac}
S.-X. Sun, S.-Y. Cui, L.-X. Huang, T.-F. Fang, Y.-Q. Wang,
\(\kappa\)-Dirac stars.
Eur. Phys. J. C \textbf{84}, 699 (2024).
\url{https://doi.org/10.1140/epjc/s10052-024-12942-z}

\bibitem{LeithEtAl2020}
P.E.D. Leith, C.A. Hooley, K. Horne, D.G. Dritschel,
Fermion self-trapping in the optical geometry of Einstein--Dirac solitons.
Phys. Rev. D \textbf{101}, 106012 (2020).
\url{https://doi.org/10.1103/PhysRevD.101.106012}

\bibitem{DzhunushalievFolomeev2019}
V. Dzhunushaliev, V. Folomeev,
Dirac stars supported by nonlinear spinor fields.
Phys. Rev. D \textbf{99}, 084030 (2019).
\url{https://doi.org/10.1103/PhysRevD.99.084030}

\bibitem{ZhangHe2025}
H. Zhang, J. He,
Self-gravitating nonlinear Dirac fields.
Eur. Phys. J. C \textbf{85}, 872 (2025).
\url{https://doi.org/10.1140/epjc/s10052-025-14609-9}

\bibitem{AndreassonBlomquist2025}
H. Andr\'easson, J. Blomqvist,
The transition to phenomenological behaviour of static solutions of the Einstein--Dirac system for an increasing number of fermions.
Class. Quantum Grav. \textbf{42}, 165009 (2025).
\url{https://doi.org/10.1088/1361-6382/adf792}

\bibitem{AhluwaliaGrumiller2005}
D.V. Ahluwalia-Khalilova, D. Grumiller, Dark matter: A spin one-half fermion field with mass dimension one? Phys. Rev. D \textbf{72}, 067701 (2005).
\url{https://doi.org/10.1103/PhysRevD.72.067701}

\bibitem{AhluwaliaEtAl2022}
D.V. Ahluwalia, J.M. Hoff da Silva, C.-Y. Lee, Y.-X. Liu, S.H. Pereira, M. Moazzen Sorkhi,
Mass dimension one fermions: Constructing darkness.
Phys. Rep. \textbf{967}, 1--43 (2022).
\url{https://doi.org/10.1016/j.physrep.2022.04.003}

\bibitem{AhluwaliaHoffLee2023}
D.V. Ahluwalia, J.M. Hoff da Silva, C.-Y. Lee, Mass dimension one fields with Wigner degeneracy: A theory of dark matter. Nucl. Phys. B \textbf{987}, 116092 (2023).
\url{https://doi.org/10.1016/j.nuclphysb.2023.116092}

\bibitem{BuenoRogerioVillalobos2024}
R.J. Bueno Rogerio, C.H. Coronado Villalobos, Singular spinors as expansion coefficients of local spin-half fermionic and bosonic fields: On the two-fold Wigner degeneracy. Phys. Lett. A \textbf{498}, 129348 (2024).
\url{https://doi.org/10.1016/j.physleta.2024.129348}

\bibitem{Lounesto2001}
P. Lounesto, \textit{Clifford Algebras and Spinors}, 2nd edn. (Cambridge University Press, Cambridge, 2001).
\url{https://doi.org/10.1017/CBO9780511526022}

\bibitem{Cavalcanti2014}
R.T. Cavalcanti, Classification of singular spinor fields and other mass dimension one fermions. Int. J. Mod. Phys. D \textbf{23}, 1444002 (2014).
\url{https://doi.org/10.1142/S0218271814440027}

\bibitem{ChenEtAl2025}
X. Chen, C.-Y. Lee, Y. Ma, H. Rao, W. Yu, S. Zhou,
Elko as an inflaton candidate.
Eur. Phys. J. C \textbf{85}, 620 (2025).
arXiv:2406.17269 [hep-th].
\url{https://doi.org/10.1140/epjc/s10052-025-14361-0}

\bibitem{LeeRaoYuZhou2025}
C.-Y. Lee, H. Rao, W. Yu, S. Zhou,
Mass dimension one fermions in FLRW space-time.
Eur. Phys. J. C \textbf{85}, 267 (2025).
arXiv:2402.05623 [hep-th].
\url{https://doi.org/10.1140/epjc/s10052-025-14003-5}

\bibitem{GraciaRogerio2025}
G.B. de Gracia, R.J. Bueno Rogerio,
Hermitian formulation for mass dimension one fermions:
Flat and curved spacetimes.
Mod. Phys. Lett. A \textbf{41} (2026).
arXiv:2511.13951 [gr-qc].
\url{https://doi.org/10.1142/S0217732325400024}

\bibitem{MisnerSharp1964}
C.W. Misner, D.H. Sharp,
Relativistic Equations for Adiabatic, Spherically Symmetric
Gravitational Collapse.
Phys. Rev. \textbf{136}, B571--B576 (1964).
\url{https://doi.org/10.1103/PhysRev.136.B571}

\bibitem{Komar1959}
A. Komar,
Covariant Conservation Laws in General Relativity.
Phys. Rev. \textbf{113}, 934--936 (1959).
\url{https://doi.org/10.1103/PhysRev.113.934}

\bibitem{MartinMorunoVisser2017}
P. Mart\'in-Moruno, M. Visser,
Classical and Semi-classical Energy Conditions.
In: F.S.N. Lobo (ed.),
\textit{Wormholes, Warp Drives and Energy Conditions}.
Fundamental Theories of Physics \textbf{189},
193--213 (Springer, Cham, 2017).
\url{https://doi.org/10.1007/978-3-319-55182-1_9}

\bibitem{Alcubierre2019}
M. Alcubierre, J. Barranco, A. Bernal, J.C. Degollado,
A. Diez-Tejedor, M. Megevand, D. Núñez, O. Sarbach,
Dynamical evolutions of \(\ell\)-boson stars in spherical symmetry.
Class. Quantum Grav. \textbf{36}, 215013 (2019).
\url{https://doi.org/10.1088/1361-6382/ab4726}

\bibitem{SchiffrinWald2014}
J.S. Schiffrin, R.M. Wald, Turning point instabilities for relativistic stars and black holes. Class. Quantum Grav. \textbf{31}, 035024 (2014).
\url{https://doi.org/10.1088/0264-9381/31/3/035024}

\bibitem{DakaPhanKain2019}
E. Daka, N.N. Phan, B. Kain,
Perturbing the ground state of Dirac stars.
Phys. Rev. D \textbf{100}, 084042 (2019).
\url{https://doi.org/10.1103/PhysRevD.100.084042}

\bibitem{CunhaBertiHerdeiro2017}
P.V.P. Cunha, E. Berti, C.A.R. Herdeiro, Light-Ring Stability for Ultracompact Objects. Phys. Rev. Lett. \textbf{119}, 251102 (2017).
\url{https://doi.org/10.1103/PhysRevLett.119.251102}

\bibitem{Cardoso2009}
V. Cardoso, A.S. Miranda, E. Berti, H. Witek, V.T. Zanchin,
Geodesic stability, Lyapunov exponents, and quasinormal modes.
Phys. Rev. D \textbf{79}, 064016 (2009).
\url{https://doi.org/10.1103/PhysRevD.79.064016}

\bibitem{Dickson2007}
K.I. Dickson, C.T. Kelley, I.C.F. Ipsen, I.G. Kevrekidis,
Condition estimates for pseudo-arclength continuation.
SIAM J. Numer. Anal. \textbf{45}, 263--276 (2007).
\url{https://doi.org/10.1137/060654384}

\bibitem{KierzenkaShampine2001}
J. Kierzenka, L.F. Shampine,
A BVP solver based on residual control and the MATLAB PSE.
ACM Trans. Math. Softw. \textbf{27}, 299--316 (2001).
\url{https://doi.org/10.1145/502800.502801}

\bibitem{Virtanen2020}
P. Virtanen et al.,
SciPy 1.0: fundamental algorithms for scientific computing in Python.
Nat. Methods \textbf{17}, 261--272 (2020).
\url{https://doi.org/10.1038/s41592-019-0686-2}

\bibitem{IyerWald1994}
V. Iyer, R.M. Wald,
Some properties of the Noether charge and a proposal for dynamical black hole entropy.
Phys. Rev. D \textbf{50}, 846--864 (1994).
\url{https://doi.org/10.1103/PhysRevD.50.846}
\end{thebibliography}
\end{document}